\documentclass[trackchanges, twocolumn]{aastex701}

\newcommand*{\arcminute}{\si{\arcminute}}
\newcommand*{\arcsecond}{\si{\arcsecond}}

\usepackage{multirow}
\usepackage[T1]{fontenc}

\begin{document}
\title{New Backyard Worlds: Planet 9 Discoveries and Roman Space Telescope Substellar Object Colors}

    \author[orcid=0000-0003-1202-3683,sname='Honaker']{Easton J. Honaker}
    \altaffiliation{Delaware Space Grant Graduate Fellow}
    \affiliation{University of Delaware, Department of Physics \& Astronomy, Newark, DE 19716, USA}
    \email[show]{ehonaker@udel.edu}  
    \correspondingauthor{Easton J.\ Honaker}
    
    \author[orcid=0000-0002-8916-1972]{John E. Gizis}
    \affiliation{University of Delaware, Department of Physics \& Astronomy, Newark, DE 19716, USA}
    \email{gizis@udel.edu}
    
    \author[orcid=0000-0003-4083-9962]{Austin Rothermich}
    \affiliation{Department of Astrophysics, American Museum of Natural History, Central Park West at 79th St., New York, NY 10024, USA}
    \affiliation{Department of Physics, Graduate Center, City University of New York, 365 Fifth Avenue, New York, NY 10016, USA}
    \affiliation{Department of Physics and Astronomy, Hunter College, City University of New York, 695 Park Avenue, New York, NY 10065, USA}
    \email{arothermich@gradcenter.cuny.edu}

    \author[orcid=0000-0002-6294-5937]{Adam C. Schneider}
    \affil{United States Naval Observatory, Flagstaff Station, 10391 West Naval Observatory Rd., Flagstaff, AZ 86005, USA}
    \email{adam.c.schneider4.civ@us.navy.mil}
    
    \author[orcid=0000-0001-6251-0573]{Jacqueline K. Faherty}
    \affil{Department of Astrophysics, American Museum of Natural History, Central Park West at 79th St., New York, NY 10024, USA}
    \email{jfaherty@amnh.org}
    
    \author[orcid=0000-0002-2387-5489]{Marc J. Kuchner}
    \affil{Exoplanets and Stellar Astrophysics Laboratory, NASA Goddard Space Flight Center, 8800 Greenbelt Road, Greenbelt, MD 20771, USA}
    \email{marc.j.kuchner@nasa.gov}
    
    \author[orcid=0000-0003-4269-260X]{J. Davy Kirkpatrick}
    \affil{IPAC, Mail Code 100-22, Caltech, 1200 E. California Blvd., Pasadena, CA 91125, USA}
    \email{davy@ipac.caltech.edu}
    
    \author[orcid=0000-0002-1125-7384]{Aaron M. Meisner}
    \affil{NSF National Optical-Infrared Astronomy Research Laboratory, 950 N. Cherry Ave., Tucson, AZ 85719, USA}
    \email{aaron.meisner@noirlab.edu}

    \author[orcid=0000-0002-1821-0650]{Kelle L. Cruz}
    \affil{Department of Astrophysics, American Museum of Natural History, Central Park West at 79th St., New York, NY 10024, USA}
    \affil{Department of Physics, Graduate Center, City University of New York, 365 Fifth Avenue, New York, NY 10016, USA}
    \affil{Department of Physics and Astronomy, Hunter College, City University of New York, 695 Park Avenue, New York, NY 10065, USA}
    \email{kellecruz@gmail.com}
    
    \newcommand{\planetarium}{Plan\'etarium de Montr\'eal, Espace pour la Vie, 4801 av. Pierre-de Coubertin, Montr\'eal, Qu\'ebec, Canada}
    \newcommand{\irex}{Trottier Institute for Research on Exoplanets, Universit\'e de Montr\'eal, D\'epartement de Physique, C.P.~6128 Succ. Centre-ville, Montr\'eal, QC H3C~3J7, Canada}
    \author[0000-0002-2592-9612]{Jonathan Gagn\'e}
    \affiliation{\planetarium}
    \affiliation{\irex}
    \email{gagne@astro.umontreal.ca}

    \author[0000-0002-6523-9536]{Adam J. Burgasser}
    \affil{Department of Astronomy \& Astrophysics, University of California San Diego, La Jolla, CA, 92093, USA}
    \email{aburgasser@ucsd.edu}
    
    \author[0000-0001-8170-7072]{Daniella C. Bardalez Gagliuffi}
    \affiliation{Amherst College, Physics \& Astronomy Department, Amherst, MA 01002, USA}
    \email{dbardalezgagliuffi@amherst.edu}

    \author[0000-0003-2094-9128]{Christian Aganze}
    \affiliation{Kavli Institute for Particle Astrophysics \& Cosmology, Stanford University, Stanford, CA 94305, USA}
    \email{caganze@stanford.edu}
    
    \author[0000-0002-5956-3620]{Michaela B. Allen}
    \affiliation{Department of Physics and Astronomy, Colby College, Waterville, ME 04901, USA}
    \email{michaela.allen221@gmail.com}
    
    \author[0000-0003-0580-7244]{Katelyn Allers}
    \affiliation{Physics and Astronomy Department, Bucknell University, 701 Moore Avenue, Lewisburg, PA 17837, USA}
    \email{katelynallers@gmail.com}
    
    \author[0000-0002-8409-6534]{Juan Carlos Beam\'{i}n}
    \affiliation{Instituto de Astrof\'{i}sica, Departamento de F\'{i}sica y Astronom\'{i}a, Facultad de Ciencias Exactas, Universidad Andres Bello, Av. Fern\'{a}ndez Concha 700, Santiago, Chile}
    \email{juancarlos.beamin@ifa.uv.cl}

    \author[orcid=0000-0003-2235-761X]{Thomas P. Bickle}
    \affiliation{Centre for Astrophysics Research, University of Hertfordshire, Hatfield, Hertfordshire, AL10 9AB, UK}
    \email{t.bickle@herts.ac.uk}
    
    \author[0000-0002-2682-0790]{Emily Calamari}
    \affiliation{Department of Astrophysics, American Museum of Natural History, Central Park West at 79th St., New York, NY 10024, USA}
    \affiliation{Department of Physics, Graduate Center, City University of New York, 365 Fifth Avenue, New York, NY 10016, USA}
    \email{ecalamari@amnh.org}

    \author[orcid=0000-0001-7896-5791]{Dan Caselden}
    \affiliation{Backyard Worlds: Planet 9 Collaboration}
    \email{dancaselden@gmail.com}
    
    \author[0000-0003-0398-639X]{Roman Gerasimov}
    \affiliation{Department of Physics and Astronomy, University of Notre Dame, Nieuwland Science Hall, Notre Dame, 46556, Indiana, USA}
    \email{rgerasim@nd.edu}
    
    \author[0000-0003-4636-6676]{Eileen C. Gonzales}
    \affiliation{Department of Physics and Astronomy, San Francisco State University, 1600 Holloway Avenue, San Francisco, CA 94132, USA}
    \email{egonzales@sfsu.edu}
    
    \author[0000-0002-5370-7494]{Chih-Chun Hsu}
    \affiliation{Center for Interdisciplinary Exploration and Research in Astrophysics (CIERA), Northwestern University, 1800 Sherman Ave,
    Evanston, IL, 60201, USA}
    \email{chsu@northwestern.edu}
    
    \author[0000-0002-8142-6948]{Austin Humphreys}
    \affiliation{Department of Astronomy, University of Maryland, College Park, MD 20742, USA}
    \email{austinh2001@gmail.com}
    
   \author[0000-0002-1480-9041]{Preethi Karpoor}
    \affil{Department of Astronomy \& Astrophysics, University of California San Diego, La Jolla, CA, 92093, USA}
    \email{pkarpoor@ucsd.edu}
    
    \author[0000-0003-2102-3159]{Rocio Kiman}
    \affiliation{Department of Physics, University of California Santa Barbara, Santa Barbara, CA, 93106, USA}
    \email{rociokiman@gmail.com}
    
    \author[0000-0001-9482-7794]{Mark Popinchalk}
    \affiliation{Department of Astrophysics, American Museum of Natural History, Central Park West at 79th St., New York, NY 10024, USA}
    \affiliation{Department of Physics and Astronomy, Hunter College, City University of New York, 695 Park Avenue, New York, NY 10065, USA}
    \affiliation{Department of Physics, Graduate Center, City University of New York, 365 5th Ave., New York, NY 10016, USA}
    \email{popinchalkmark@gmail.com}
    
    \author[0009-0000-0638-6520]{Grady Robbins}
    \affiliation{School of Earth and Space Exploration, Arizona State University, Tempe, AZ, USA}
    \email{gradyrobbins@asu.edu}
    
    \author[0000-0002-1420-1837]{Emma Softich}
    \affiliation{Department of Astronomy \& Astrophysics, University of California San Diego, La Jolla, CA, 92093, USA}
    \email{esoftich@ucsd.edu}
    
    \author[0000-0002-2011-4924]{Genaro Su\'arez}
    \affiliation{Department of Astrophysics, American Museum of Natural History, Central Park West at 79th St., New York, NY 10024, USA}
    \email{gsuarez@amnh.org}
    
    \author[0000-0002-9807-5435]{Christopher A. Theissen}
    \affiliation{Department of Astronomy \& Astrophysics, University of California San Diego, La Jolla, CA, 92093, USA}
    \email{ctheissen@ucsd.edu}
    
    \author[0000-0003-0489-1528]{Johanna M. Vos}
    \affiliation{School of Physics, Trinity College Dublin, The University of Dublin, Dublin 2, Ireland}
    \email{Johanna.Vos@tcd.ie}
    \author[orcid=0000-0003-4714-3829]{Nikolaj Stevnbak Andersen}
    \affiliation{Backyard Worlds: Planet 9 Collaboration}
    \email{stevnbak@yahoo.dk}

    \author{Paul Beaulieu}
    \affiliation{Backyard Worlds: Planet 9 Collaboration}
    \email{paul_beaulieu@hotmail.com}

    \author[0009-0000-5790-7488]{Martin Bilsing}
    \affiliation{Backyard Worlds: Planet 9 Collaboration}
    \email{hellfreak89@googlemail.com}

    \author[orcid=0000-0002-7630-1243]{Guillaume Colin}
    \affiliation{Backyard Worlds: Planet 9 Collaboration}
    \email{belguitou@gmail.com}

    \author{Tristan Leleux}
    \affiliation{Backyard Worlds: Planet 9 Collaboration}
    \email{tristan.leleux@outlook.fr}

    \author[orcid=0009-0004-6814-5449]{Sam Deen}
    \affiliation{Backyard Worlds: Planet 9 Collaboration}
    \email{lego55100@gmail.com}
    
    \author{Alexandru Dereveanco}
    \affiliation{Backyard Worlds: Planet 9 Collaboration}
    \email{megasanea@gmail.com}

    \author{Christoph Franck}
    \affiliation{Backyard Worlds: Planet 9 Collaboration}
    \email{christoph.franck514@gmail.com}

    \author[orcid=0000-0002-1044-1112]{Jean Marc Gantier}
    \affiliation{Backyard Worlds: Planet 9 Collaboration}
    \email{talguya@gmail.com}

    \author[orcid=0000-0003-2236-2320]{Sam Goodman}
    \affiliation{Backyard Worlds: Planet 9 Collaboration}
    \email{samuelgoodman501@gmail.com}

    \author[orcid=0000-0002-8960-4964]{Leopold Gramaize}
    \affiliation{Backyard Worlds: Planet 9 Collaboration}
    \email{gramaize@gmail.com}

    \author[orcid=0000-0002-7389-2092]{Les Hamlet}
    \affiliation{Backyard Worlds: Planet 9 Collaboration}
    \email{lesmore2222@gmail.com}

    \author[orcid=0000-0002-4733-4927]{Ken Hinckley}
    \affiliation{Backyard Worlds: Planet 9 Collaboration}
    \email{kenneth.p.hinckley@gmail.com}

    \author[orcid=0000-0002-4175-295X]{Peter Ja\l{}owiczor}
    \affiliation{Backyard Worlds: Planet 9 Collaboration}
    \email{planetarypete@gmail.com}

    \author[orcid=0000-0003-4905-1370]{Martin Kabatnik}
    \affiliation{Backyard Worlds: Planet 9 Collaboration}
    \email{mrtn.kk@gmail.com}

    \author[orcid=0000-0001-8662-1622]{Frank Kiwy}
    \affiliation{Backyard Worlds: Planet 9 Collaboration}
    \email{frank.kiwy@outlook.com}

    \author[orcid=0000-0001-8764-7648]{Tarun Kota}
    \affiliation{Backyard Worlds: Planet 9 Collaboration}
    \email{tkota0910@gmail.com}

    \author[orcid=0000-0002-4143-2550]{Hugo A. Durantini Luca}
    \affiliation{UNC-Famaf, Av. Medina Allende s/n, Ciudad Universitaria, X5000 HUA, Cordoba, Argentina}
    \affiliation{Backyard Worlds: Planet 9 Collaboration}
    \email{dclaymore@gmail.com}

    \author{David W. Martin}
    \affiliation{Backyard Worlds: Planet 9 Collaboration}
    \email{gibsonfalcon44@gmail.com}

    \author{William Pendrill}
    \affiliation{Backyard Worlds: Planet 9 Collaboration}
    \email{wpendrill@yahoo.com}

    \author{Tapani Plathan}
    \affiliation{Department of Computer Science, University of Helsinki, PL68 00014 Helsinki, Finland}
    \email{tapani.plathan@gmail.com}
    
    \author[orcid=0000-0001-9692-7908]{Benjamin Pumphrey}
    \affiliation{Backyard Worlds: Planet 9 Collaboration}
    \email{ben.pumphrey@icloud.com}

    \author[orcid=0000-0003-4864-5484]{Arttu Sainio}
    \affiliation{Backyard Worlds: Planet 9 Collaboration}
    \email{arttu.sainio@elisanet.fi}

    \author[orcid=0000-0002-7587-7195]{J\"{o}rg Sch\"{u}mann}
    \affiliation{Backyard Worlds: Planet 9 Collaboration}
    \email{Vinculum@gmx.de}
    
    \author{Karl Selg-Mann}
    \affiliation{Backyard Worlds: Planet 9 Collaboration}
    \email{karlselgmann@gmail.com}
    
    \author{Andres G.\ Stenner}
    \affiliation{Backyard Worlds: Planet 9 Collaboration}
    \email{andres.stenner@gmail.com}
    
    \author[orcid=0000-0003-3162-3350]{Guoyou Sun}
    \affiliation{Xingming Observatory}
    \email{dofur@hotmail.com}
    
    \author{Christopher Tanner}
    \affiliation{Backyard Worlds: Planet 9 Collaboration}
    \email{c.tanner@outlook.de}

    \author{Vinod Thakur}
    \affiliation{Backyard Worlds: Planet 9 Collaboration}
    \email{vthakur303@gmail.com}

    \author[orcid=0000-0001-5284-9231]{Melina Thevenot}
    \affiliation{Backyard Worlds: Planet 9 Collaboration}
    \email{melina.t@web.de}
    
    \author{Nikita V. Voloshin}
    \affiliation{Backyard Worlds: Planet 9 Collaboration}
    \email{nowonder@list.ru}
        
    \author{Zbigniew W\k{e}dracki}
    \affiliation{Backyard Worlds: Planet 9 Collaboration}
    \email{zb20_01@yahoo.com.au}
    
    \author{The Backyard Worlds: Planet 9 Collaboration}
    \affiliation{Backyard Worlds: Planet 9 Collaboration}
    \email{--}
\begin{abstract} 
    We present the spectroscopic follow-up of 200 ultracool and brown dwarf candidates identified by citizen scientists in the Backyard Worlds: Planet 9 collaboration, 81 of which are new discoveries. We individually discuss 25 objects showing signs of youth, 23 with indicators of low metallicity, and 5 with blended spectral binarity signatures. For the young objects, we assess their young moving group membership probabilities using BANYAN~$\Sigma$ and estimate masses for 11 of them between $13 - 46$ M$_{\rm Jup}$. We also present metallicity estimates for T subdwarfs. We highlight the discovery of an extreme L subdwarf, CWISE J225146.07$-$460704.9, which we type as an esdL$5\pm2$ and is likely a member of the Galactic halo with $\text{[M/H]}=-1.63^{+0.21}_{-0.20}$ dex and $v_\mathrm{tan}=503^{+87}_{-67}$ km/s. We supplement our spectroscopic sample with archival near infrared spectra from the SIMPLE archive and compute Roman Space Telescope synthetic colors in the F106, F129, F158, and F213 bandpasses. From the synthetic colors, we fit color-spectral type polynomial relations for the young, field, and subdwarf objects separately. The resulting polynomials are a useful tool in characterizing and interpreting known and new brown dwarfs in early Roman observations.
    
\end{abstract}


\section{Introduction}
\label{sec:intro}
The substellar astronomy community, including both professional and citizen scientists, is in an exciting epoch of big data with a plethora of new brown dwarfs actively being discovered \citep{zhang_lsst, zerjal_euclid, kiwy26, hainline26_jades, honaker_lsst} and major observatories like the Nancy Grace Roman Space Telescope \citep{Roman_akeson} immediately on the horizon promising to reveal thousands more. Recent discoveries have drastically increased our census of ultracool and brown dwarfs from $\sim4000$ \citep{UCS,simplearchive} to over 10,000 (\citealt{Schneider26, gagne26_spherex}, Raghu et al. 2026, in preparation, and references therein), an increase in no small part driven by the efforts of citizen scientists. In the next five years, with instruments and surveys such as the Spectro-Photometer for the History of the Universe, Epoch of Reionization, and Ices Explorer (SPHEREx, \citealt{spherex_bock}), the Rubin Observatory's Legacy Survey of Space and Time (LSST, \citealt{lsst_scibook}), NASA's Nancy Grace Roman Space Telescope (Roman, \citealt{Roman_akeson}), and NASA's Near Earth Object Surveyor (NEOS, \citealt{NEOS_mainzer}), the census of brown dwarfs will rapidly expand and enable both large-scale population level studies as well as detailed, in-depth investigations of individual objects.

Ultracool dwarfs are the coldest star-like objects (T$_\mathrm{eff}\leq 3000$ K, \citealt{Kirkpatrick05}) and can be divided into very low mass stars and even cooler brown dwarfs. Brown dwarfs, substellar objects bridging the regime between the lowest mass stars ($\sim0.08$ M$_\odot$) and largest planets ($\sim$12 M$_{\rm Jup}$), are cool, faint objects that lack the ability to fuse hydrogen in their core \citep{Kumar}. Their inherent faintness ($<10^{-4}$ L$_\odot$, \citealt{Burrows01}) largely limits our ability to detect them outside of the immediate Solar Neighborhood ($d\lesssim100$ pc). Volume-limited completeness studies to-date only reach the nearest 20-25 pc \citep{BG19_LF, Best21, Kirkpatrick2024}, but larger samples of more distant objects are currently being discovered.

Without sustained fusion, brown dwarfs perpetually cool and dim, evolving through three spectral types as they cool. The warmest, L dwarfs (T$_{\mathrm{eff}}\approx1200-2400$ K, \citealt{kirkpatrick99}), are characterized by heavy cloud presence leading to exceptionally red photometric appearances. For L dwarfs, at temperatures between T$\approx1300-2000$ K, the clouds are dominated by silicates \citep{Suarez22} that observationally are inclination-dependent \citep{Suarez23}. At temperatures $\sim1200-1400$ K, the mineral clouds (e.g. forsterite, metal hydrides \citealt{burrows06}) rain out of the atmosphere, resulting in clearing and observations can reach deeper into the atmosphere, revealing bluer colors \citep{SM08}. This marks the transition from L to T spectral types; the exact mechanisms and timescales associated with the transition are an active area of research \citep{atmo2020, bobcat, diamondback} that a larger sample of brown dwarf observations may help illuminate. T dwarfs, objects with effective temperatures from T$_{\mathrm{eff}}\approx600-1200$ K are marked by the onset of methane and strong molecular spectral features and have clear atmospheres \citep{burgasser06}. Finally, as brown dwarfs cool even further, they reach the T to Y dwarf (T$_{\mathrm{eff}}<600$ K, \citealt{Cushing11}) transition, a regime recently unlocked by missions like JWST and undergoing constant discovery \citep{Meisner20a_cwiseY,kirkpatrick21_accident,Beiler23, Faherty25, Meisner26}.

NASA's next flagship mission, the Nancy Grace Roman Space Telescope, is an infrared telescope with both wide field imaging and slitless spectroscopic capabilities that will continue to push the T to Y dwarf boundary while significantly enhancing our understanding of warmer spectral types as well. Launched 2026 August 30, the observatory is scheduled to survey both the Galactic Bulge and High Latitude regions to depths of $\sim$27 AB mag in filters spanning from $0.48 - 2.3$ $\mu$m with the Wide Field Instrument (WFI; \citealt{spergel_wfirst}).\footnote{The specific depths and filters used in particular Roman Core Community Surveys varies and is detailed in \citep{roman_rotac}.} Roman is expected to discover hundreds of thousands of brown dwarfs out to hundreds of parsecs for cold T and Y dwarfs and even several kiloparsecs for L dwarfs, distances well into the Galactic thick disk and halo \citep{ryan22,tamburo23}. These anticipated limiting distances present both an incredible opportunity for discovery but also a significant challenge in analyzing and characterizing such a large, new sample. 

One approach to effectively using the oncoming datasets is through crowd-sourcing and citizen science. The Backyard Worlds: Planet 9 collaboration (BYW) is a NASA citizen science project responsible for the discovery of over 3500 ultracool dwarfs \citep{Meisner20_byw,kirkpatrick21,rothermich24,brooks24,Kirkpatrick2024,burgasser25_sdT,Schneider26}. The BYW project aims to identify high proper motion objects that may have been overlooked in previous searches as well as nearby, solar system objects like the hypothesized Planet 9 \citep{kuchner17}. To do so, volunteer citizen scientists examine coadded Wide-field Infrared Survey Explorer (WISE; \citealt{WISE_wright}) image flipbooks \citep{meisner18} to search for objects with significant proper motion. The collaboration, as of 2026 August, has had over 91,000 registered volunteers make nearly 10 million classifications since the project's inception in 2017 February. The project has produced many advances across a wide range of brown dwarf science cases (e.g. \citealt{faherty20, bardalez20, kiwy22, bravo23, robbins23, burgasser24_hyp, marocco24, bickle24}), including several citizen scientist-led publications  (e.g. \citealt{Theveno19, Jalowiczor21a, Jalowiczor21b, Bickle22, bickle24, Caselden26, Jalowiczor26, Hyogo26}).

In this article, we first present a Backyard Worlds: Planet 9 citizen scientist-discovered sample of brown dwarf candidates and the sample's archival photometry and astrometry in Section \ref{sec:bywdisc}. In Section \ref{sec:specobs}, we detail the spectroscopic observations used to follow-up the sample. Then, in Section \ref{sec:sptying} we describe our spectral typing approach before individually discussing objects that show signs of youth (Section \ref{sec:youngcomments}), low metallicity (Section \ref{sec:subdwarfcomments}), and binarity (Section \ref{sec:binarycomments}). We supplement the sample with archival ground-based NIR spectra from the SIMPLE archive \citep{simplearchive} and compute synthetic Roman colors in Section \ref{sec:romancolors}. From the synthetic colors, we compute color-spectral type relations for the young, field, and subdwarf objects separately and discuss trends by color and how to leverage such relations for brown dwarf discovery and characterization in Section \ref{sec:cst comments}. Lastly, in Section \ref{sec:conclusions} we summarize our findings.

\section{BYW discoveries}\label{sec:bywdisc}
In this Section, we present the process Backyard Worlds (BYW) citizen scientists used to discover high proper motion brown dwarf candidates and the steps leading to their confirmation and spectral follow-up. The process is detailed in \citet{kuchner17} and \citet{Schneider26}, but we briefly summarize it here in Section \ref{sec:bywprocess}. We present the 81 new discoveries, their photometry and astrometry, as well as the same information for the additional 119 previously published objects for which new spectroscopic observations are presented for the first time in Section \ref{sec:distkin}.

\begin{figure*}[t]
    \includegraphics[width=\textwidth]{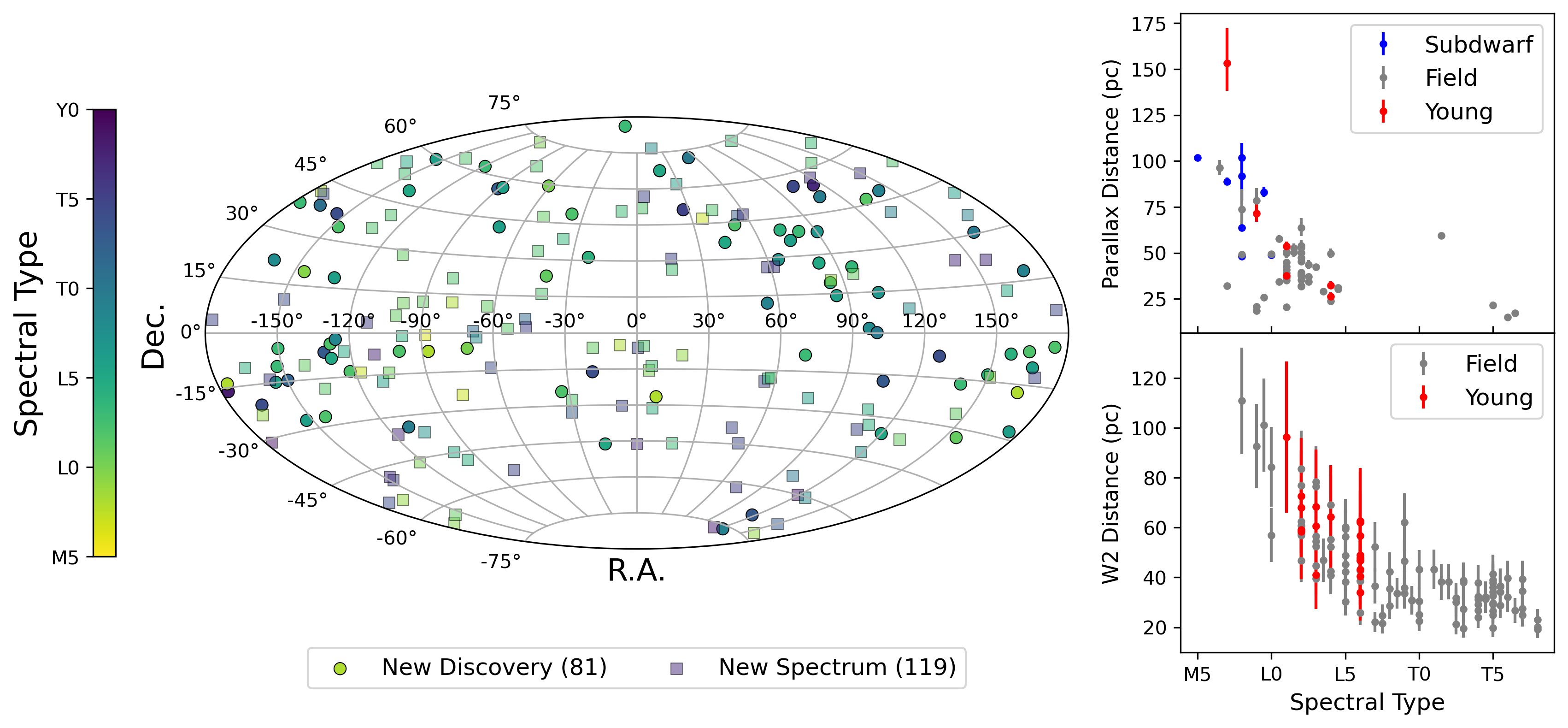}
    \caption{In the left panel, we show the CatWISE2020 positions of the 81 new discoveries (circles) and 119 additional follow-up spectra (squares), color coded by their final spectral type (see Section \ref{sec:sptying}).  In the right two panels, we show the distances of the sample as a function of spectral type. In the upper right panel, we show objects with parallax-derived distances while in the lower panel we show W2 magnitude-derived distances for young or field type objects lacking parallaxes.}
    \label{fig:samplemap}
\end{figure*}

\subsection{Candidate Selection \& Evaluation}\label{sec:bywprocess}
The BYW project relies on citizen scientists looking at individual flipbooks of coadded WISE images.\footnote{\url{backyardworlds.org}} Volunteers are asked to identify objects that move across the screen or show dipole-like patterns, both of which are signatures of high proper motion objects in the flipbook time baselines. The citizen scientists have the option to further investigate potential candidates through WiseView\footnote{\url{byw.tools/wiseview}} \citep{caselden_wiseview}, an online tool that allows users to perform different image stretching, color mapping, or blink speeds at the coordinates of their candidate. Avid citizen scientists also often use their own custom-built tools to evaluate high proper motion candidates (e.g. AstroToolBox; \citealt{Kiwy22_ATB}). This results in a substantial number of inhomogeneous discovery methods, but yields a robust sample of candidate objects. Once volunteers identify high proper motion candidates, they can submit an online form ("Think-You've-Got-One") to the project team to submit individual objects to be reviewed. At that point, members of the science team review the object for visible motion and determine the object's photometric spectral type (phototype), prioritizing objects that are L0 or later. To determine potential candidates' phototypes, archival optical and near-infrared (NIR) photometry is retrieved from various surveys including, but not limited to: PanSTARRS-1 (PS1, \citealt{chambers_ps1}), the UKIRT Hemisphere Survey (UHS, \citealt{dye_uhs, Schneider25}), UKIRT Infrared Deep Sky Survey (UKIDSS, \citealt{lawrence_ukirt, lucas_ukidss}), the VISTA Hemisphere Survey (VHS, \citealt{mcmahon_vhs}), the VISTA Kilo-degree Infrared Galaxy Survey (VIKING, \citealt{edge_viking}), VISTA Variables in the V\'{i}a L\'{a}ctea (VVV, \citealt{minniti_vvv,saito_vvv}), and the Two-Micron All Sky Survey (2MASS, \citealt{skrutskie_2mass}). All objects have CatWISE2020 \citep{marocco_catwise} W1 and W2 photometry and positions. Phototypes are then estimated as described in \citet{schneider16_neowise} through a k-Nearest Neighbors algorithm trained using known brown dwarf colors. 

Candidates that show significant motion and pass phototype criteria are kept as potential targets for follow-up observations. The project retrieves archival proper motion measurements for the objects. In some cases, as described in \citet{Schneider26}, more precise proper motions were calculated based on the availability of detections in various catalogs. Proper motions in this work are archival or self-computed from unTimely \citep{meisner23_untimely}, Gaia (Gaia DR3, \citealt{gaiadr3}), UKIDSS, VHS, VIKING, the VISTA Infrared Astrometric Catalogue 2 (VIRAC2, \citealt{smith25_virac2}), PS1, the NOIRLab Source Catalog (NSC, \citealt{Nidever21_NSC2}), and CatWISE2020. For some of the previously published objects, proper motions are available in their discovery references.

In this paper, we present the ground-based spectroscopic observations for 200 ultracool dwarfs identified by the BYW citizen science project from WISE images. These 200 objects include 81 new discoveries, 50 objects matching brown dwarf photometric candidates in the literature (e.g. \citealt{CR19_des,DP23_des,sarro23,karpov25,DM26}), 59 photometric candidates previously identified by the BYW project, and 10 objects that were recently discovered and confirmed as ultracool dwarfs using SPHEREx \citep{CAR26}. The identification and follow-up spectroscopy of the objects in our sample was done independently from the literature photometric candidates and our spectroscopic analysis confirms the objects' ultracool dwarf nature while updating their spectral type information. The positions, photometry, astrometry, and discovery credits for all objects in our sample are tabulated in Table \ref{tab:catalog}. The spectroscopic observations are detailed in Section \ref{sec:specobs} and Table \ref{tab:spectroscopy}. For simplicity, we assign all objects a shortname based on their CatWISE2020 J-designation by abbreviating the first four digits in RA and first four digits in Declination, including the sign on Declination. For example, the shortname for CWISE J$001832.79+565013.6$ would be $0018+5650$. We use these shortnames to discuss objects throughout this paper.

\subsection{Candidate Distances \& Kinematics}\label{sec:distkin}
The positions of all 200 objects are shown in Figure \ref{fig:samplemap} alongside their measured distances or distance estimates. Distances of subdwarfs and young objects are discussed individually in Sections \ref{sec:youngcomments} \& \ref{sec:subdwarfcomments}. 

In our sample of 200 objects, only 64 have measured parallaxes. Objects with parallaxes are primarily late-M through early-L type dwarfs and are exclusively within 160 pc, but there are four notable exceptions; these four, all T dwarfs, are $0018+5650$ (T5, parallax measured by \citealt{best20}), $0355+4743$ (T6, parallax measured by \citealt{kirkpatrick21}), $1411-4811$ (T6.5, parallax measured by \citealt{kirkpatrick21}), and $2052+0538$ (T1.5, known co-mover with LSPM J2052$+$0539 at a separation of $13\arcsec$   from \citealt{rothermich24}; the Gaia DR3 parallax is from LSPM J$2052+0539$). Only M dwarfs have parallaxes that yield distances beyond 100 pc; all L dwarfs and later types are within 65 pc. Parallax-based distances are shown in the upper right panel of Figure \ref{fig:samplemap}.

For the remaining field dwarfs and young objects, we estimate their distances using their apparent W2 magnitudes and absolute W2 magnitude relations from \citet{faherty16}. To compute these estimates, we use the spectral types derived in Section \ref{sec:sptying}. Uncertainties on both distance estimates were computed through Monte Carlo error propagation. All field dwarf photometric distance estimates fall within 120 pc with a mean value of $42\pm17$ pc while the young objects have a mean distance of $58\pm25$ pc, all within 75 pc. W2-based distances are shown in the lower right panel of Figure \ref{fig:samplemap}. The eight subdwarfs shown in the upper right panel have parallax-measured distances at a mean of $78\pm21$ pc.

\begin{figure}
    \centering
    \includegraphics[width=\columnwidth]{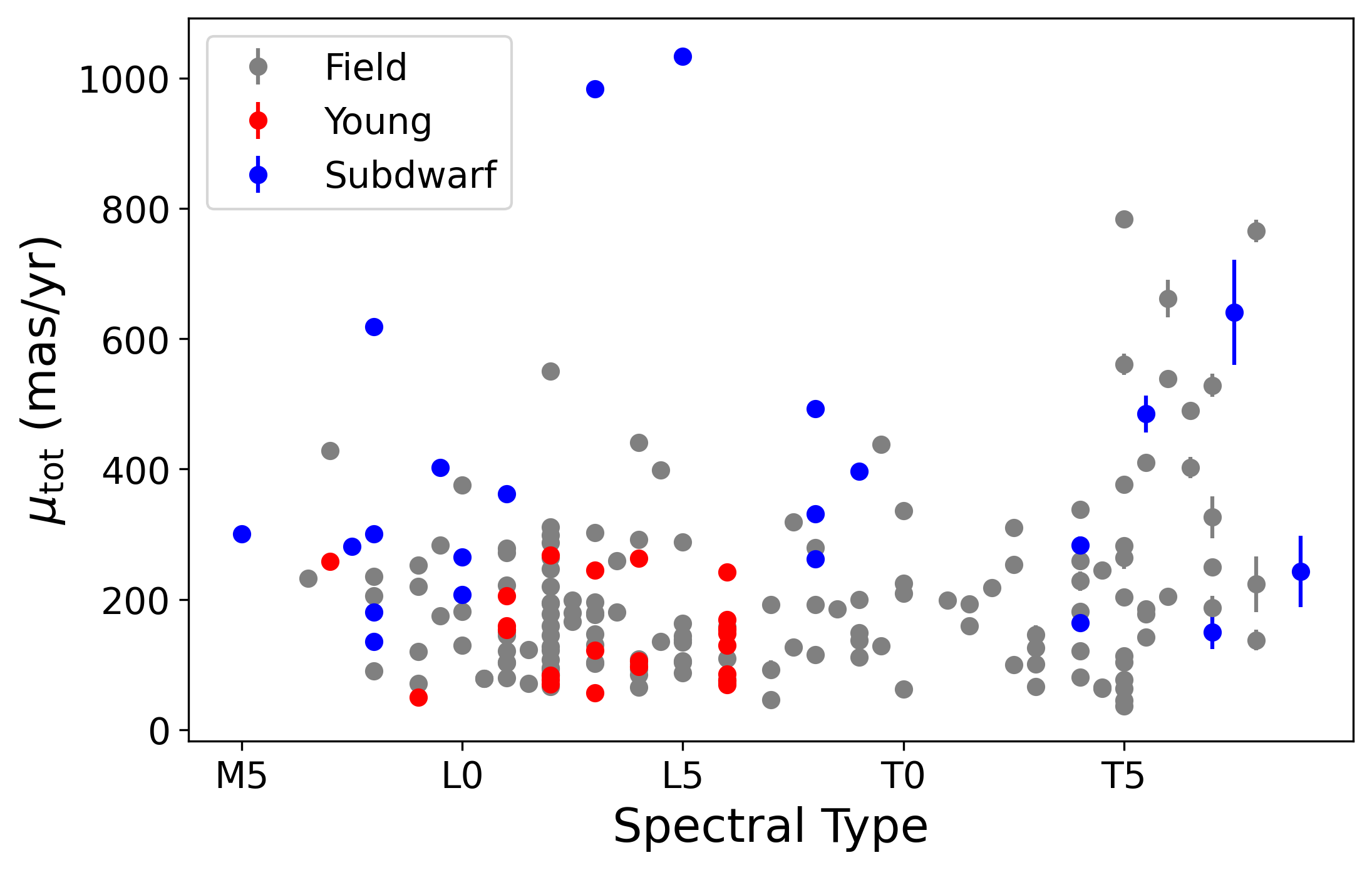}
    \caption{The total proper motion, $\mu_\mathrm{tot}$, of the sample is shown as a function of spectral type and color coded by object class. Subdwarfs are shown in blue, normal field objects in gray, and young objects in red. The three types of objects have different underlying age distributions, which can be seen in the object's total proper motion distributions: the youngest objects over all have the lowest total proper motions while the oldest (subdwarfs) have the highest total proper motions.}
    \label{fig:pmtots}
\end{figure}

The complete sample's total proper motions have a median of $216\pm158$ mas/yr and different sub-populations show kinematic differences. In Figure \ref{fig:pmtots}, we show the sample's total proper motion as a function of spectral type. We find that the field objects ($N=148$) have mean total proper motions of $\mu_{\mathrm{tot}}=201\pm135$ mas/yr, young objects ($N=25$) have $\mu_{\mathrm{tot}}=140\pm69$ mas/yr, and subdwarfs ($N=22$) have $\mu_{\mathrm{tot}}=387\pm238$ mas/yr. These differences are in line with previous findings by \citet{faherty09,dupuy17},  and reflect the dynamical heating of the Milky Way's disk and different age-velocity distributions \citep{Wielen74, Wielen77,Binney09, honaker25_LF}.

\begin{deluxetable}{llcc}
\tablecaption{New Discoveries and Objects with New Spectroscopy\label{tab:catalog}}
\tablehead{\colhead{Column Label} & \colhead{Description} & \colhead{Example} &\colhead{Units}}
\startdata
Shortname & Object shortname identifier &$2119+2315$ & \dots \\
CWISE\_J & CatWISE2020 J Coordinate Designation & J$211951.90+231558.7$ & \dots \\
RA & CatWISE2020 RA &$319.966289$ & deg \\
DEC & CatWISE2020 DEC & $23.2663228$ & deg \\
W1 & CatWISE2020 W1 magnitude & $13.627$ & mag \\
W1\_err & Uncertainty of CatWISE2020 magnitude & $0.014$ & mag \\
W2 & CatWISE2020 W2 magnitude & $13.448$ & mag \\
W2\_err & Uncertainty of CatWISE2020 W2 magnitude & $0.011$ & mag \\
Y & Y magnitude &$17.475$ & mag \\
Y\_err & Uncertainty of Y magnitude & $0.010$ & mag \\
Y\_source & Source of Y magnitude & PS1 & \dots \\
J & J magnitude & $15.409$ & mag \\
J\_err & Uncertainty of J magnitude & $0.007$& mag \\
J\_source & Source of J magnitude & UHS & \dots \\
H & H magnitude & $14.714$ & mag \\
H\_err & Uncertainty of H magnitude & $0.064$ & mag \\
H\_source & Source of H magnitude & 2MASS & \dots \\
K & K magnitude & $14.062$ & mag \\
K\_err & Uncertainty of K magnitude & $0.007$ & mag \\
K\_source & Source of K magnitude & UHS & \dots \\
PMRA & RA Proper Motion $\times \cos($DEC$)$ & $-38.6$ & mas/yr \\
PMRA\_err & Uncertainty in RA Proper Motion $\times \cos($DEC$)$ & $0.7$ & mas/yr \\
PMDE & DEC Proper Motion & $-95.2$ & mas/yr \\
PMDE\_err & Uncertainty in DEC Proper Motion & $0.6$ & mas/yr \\
PM\_source & Source of Proper Motions & GaiaDR3 & \dots \\
Plx & Parallax & $23.467$ & mas \\
Plx\_err & Uncertainty of Parallax & $0.690$ & mas \\
Plx\_source & Source of Parallax & GaiaDR3 & \dots \\
Discovery\tablenotemark{a} & Discovery credit  & PJ,MT,SG & \dots \\
Spt & Final Spectral Type (This Work) & L1 & \dots \\
Spt\_err & Uncertainty of Final Spectral Type (This Work) & $1$ & \dots \\
SptNum\tablenotemark{b} & Numerical Spectral Type & $11.0$ & \dots 
\enddata
\tablenotetext{a}{\footnotesize{Discoveries from this work give discovery credit to the citizen scientists through individual discovery codes listed below. Discovery references are citations to the discovery papers for known objects.}}
\tablenotetext{b}{\footnotesize{Numerical spectral types are assigned such that M0$=0$, L0$=10$, and T$0=20$.}}
\tablecomments{\footnotesize{The complete table is available in a machine-readable format in the online journal. Discovery Codes:
(AD): Alexandru Dereveanco,
(AGS): Andres Guillermo Stenner,
(AJ): Alexander Jonkeren,
(AR): Austin Rothermich,
(AS): Arttu Sainio,
(BP): Ben Pumphrey,
(BW): Breck Wilhite,
(CF): Christoph Franck,
(CT): Christopher Tanner,
(DC): Dan Caselden,
(DWM): David W. Martin,
(FK): Frank Kiwy,
(GC): Guillaume Colin,
(GS): Guoyou Sun,
(HDL): Hugo A. Durantini Luca,
(JMG): Jean Marc Gantier,
(JS): J\"{o}rg Sch\"{u}mann,
(KH): Ken Hinckley,
(KSM): Karl Selg-Mann,
(LG): Leopold Gramaize,
(LH): Les Hamlet,
(MB): Martin Bilsing,
(MK): Martin Kabatnik,
(MT): Melina Thevenot,
(NSA): Nikolaj Stevnbak Andersen,
(NVV): Nikita Valerievich Voloshin,
(PB): Paul Beaulieu,
(PJ): Peter Ja\l{}owiczor,
(SD): Sam Deen,
(SG): Sam Goodman,
(TB): Tom Bickle,
(TL): Tristan Leleux,
(TK): Tarun Kota,
(TP): Tapani Plathan,
(VT): Vinod Thakur,
(WP): Billy Pendrill,
(ZW): Zbigniew W\k{e}dracki,
(ACS16): \citet{schneider16_neowise},
(ACS17): \citet{Schneider17},
(ACS26): \citet{Schneider26},
(AM20a): \citet{Meisner20a_cwiseY},
(AR24): \citet{rothermich24},
(CAR26): \citet{CAR26},
(CC15): \citet{Cardoso15_methane},
(CR18): \citet{reyle18_ucd},
(CR19): \citet{CR19_des},
(DM26): \citet{DM26},
(DS21): \citet{Sebastian21_speculoos},
(DP23): \citet{DP23_des},
(GF18): \citet{gagne18_banyan8},
(JDK16): \citet{Kirkpatrick16},
(JDK21): \citet{kirkpatrick21},
(JDK24): \citet{Kirkpatrick2024},
(JG23): \citet{gagne23_ocn},
(JG26): \citet{gagne26_spherex},
(JR16): \citet{JR16},
(LS23): \citet{sarro23},
(NS16): \citet{skrzypek16},
(RG12): \cite{griffith12},
(SD21): \citet{Sebastian21_speculoos},
(SK25): \citet{karpov25},
(WB20): \citet{best20}}.}
\end{deluxetable}

\section{Spectroscopic Follow-up Observations}\label{sec:specobs}
Follow-up spectroscopic observations of all 81 new discoveries and 119 known objects are listed in Table \ref{tab:spectroscopy}. The 200 spectra presented in this work were observed between 2018 January and 2024 August across five different instruments by a multitude of observers. Each instrument and observational mode is described below. The individual observations are listed by object in Table \ref{tab:spectroscopy}.

\subsection{IRTF/SpeX}
127 objects were observed using NASA's Infrared Telescope Facility (IRTF) at Maunakea, Hawaii using the  SpeX instrument \citep{rayner03_spex} in prism mode with a 0\farcs8 wide slit. Observations were taken in AB pairs along the slit and cover the $0.8-2.5$ $\mu$m range at resolving powers of $R \equiv \lambda/\Delta\lambda\approx100$. Each observation was alternated with a standard A0 star for flux and telluric calibration. Resulting spectra were reduced through \texttt{Spextool} \citep{cushing04_spextool} and followed calibration procedures described in \citet{vacca03}. 

\subsection{Keck/NIRES}
31 objects were observed at the W. M. Keck II telescope with the Near Infrared Echellette Spectrometer (NIRES; \citealt{wilson04}) at Maunakea, Hawaii. The NIRES instrument covers the $0.90-2.45$ $\mu$m range with resolving powers of $R\approx2700$. Objects were first acquired using K-band imaging with NIRES and subsequently observed in an ABBA sequence with 10$\arcsec$ dithering. For each target, between $4-8$ exposures were obtained with the $0\farcs55 \times 18\arcsec$ slit aligned to parallactic. For telluric and flux calibration, an A0V star was observed before or after each target. Order tracing, pixel calibration, and initial wavelength calibration were done through dome-reflected flat field and arc lamp images. All resulting data was reduced using a modified version of \texttt{SpeXtool} \citep{vacca03, cushing04_spextool}.

\subsection{CTIO/ARCoIRIS}
The Astronomy Research with Cornell Infra Red Imaging Spectrograph (ARCoIRIS; \citealt{schlawin14_arco}) at the Cerro Tololo Interamerican Observatory (CTIO) was used to observe 24 of the objects. Observations were obtained through cross-dispersing six orders spanning $0.8-2.4$ $\mu$m simultaneously with a resolving power of $R\approx3500$. Science exposures were taken in AB nod positions along the fixed width 1\farcs1. Calibrations based on A0V stars were taken before or after each target and reductions were performed with a modified version of \texttt{SpeXtool} \citep{vacca03, cushing04_spextool}.

\subsection{Magellan/FIRE}
The Folded-port Infrared Echellette Spectrograph (FIRE; \citealt{simcoe13_fire}) on the Walter Baade (Magellan I) telescope at Las Campanas Observatory was used to observe 14 objects. Observations were made in prism mode, which covers $0.80-2.45$ $\mu$m. Standard A0V stars were observed after each target for calibration purposes, and the data was reduced with a modified version of the \texttt{SpeXtool} package \citep{vacca03, cushing04_spextool}. 

\subsection{APO/TripleSpec}
Four objects were observed with TripleSpec \citep{wilson04} at the Apache Point Observatory (APO), covering the $0.95-2.46$ $\mu$m region. Observations were taken with a standard ABBA nod sequence to subtract background and bias from exposures. Calibration frames were taken of A0V stars for telluric and flux calibrations and quartz lamps for flat-fielding corrections. The resulting spectra were reduced using \texttt{Tspectool}, a modified version of \texttt{Spextool} \citep{cushing04_spextool} specific to APO/TripleSpec.

\begin{figure}
    \centering
    \includegraphics[width=\columnwidth]{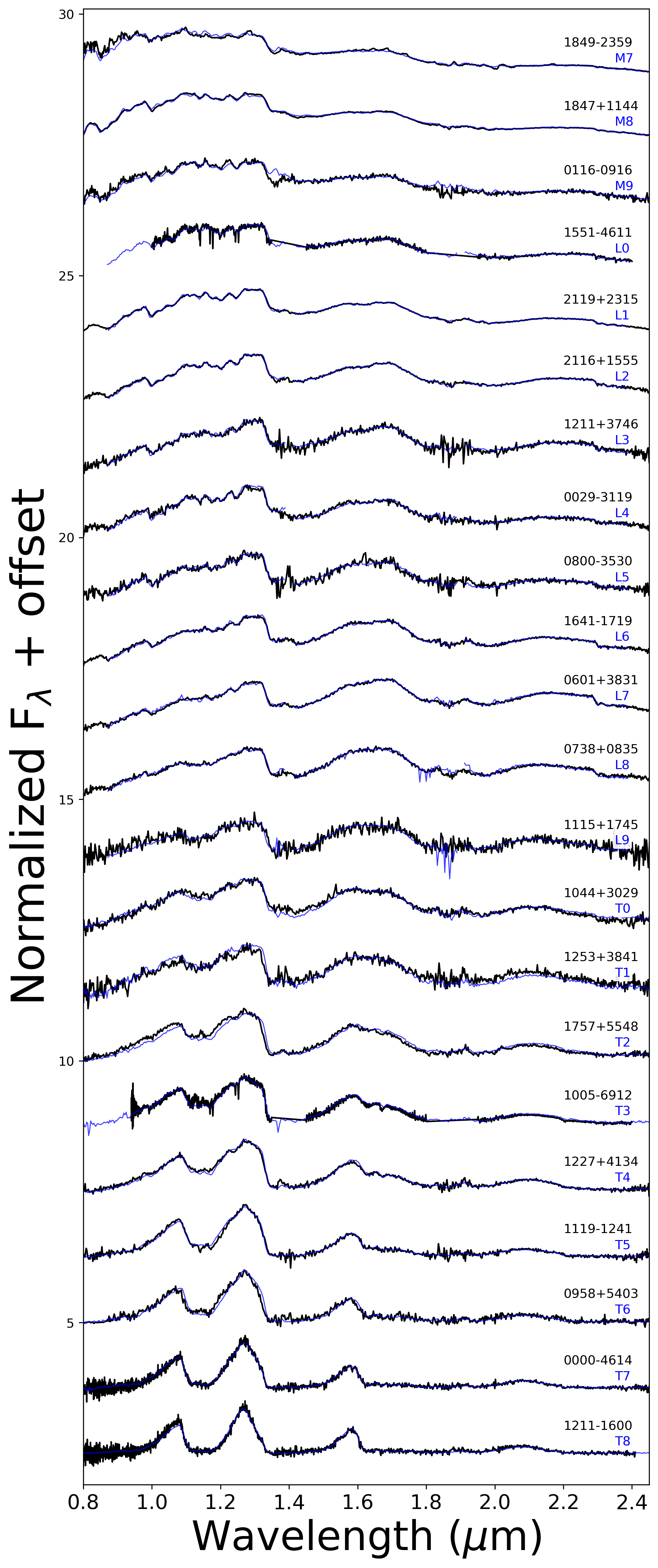}
    \caption{Spectral series with a representative spectrum of each spectral type found in our sample are shown in black. In blue, we show the closest NIR standard. We scale the standards as described in our spectral typing routines in Section \ref{sec:sptying}. Young and subdwarf objects are discussed and shown in Section \ref{sec:youngcomments} \& \ref{sec:subdwarfcomments}.}
    \label{fig:spectralseries}
\end{figure}

\begin{figure}
    \centering
    \includegraphics[width=\columnwidth]{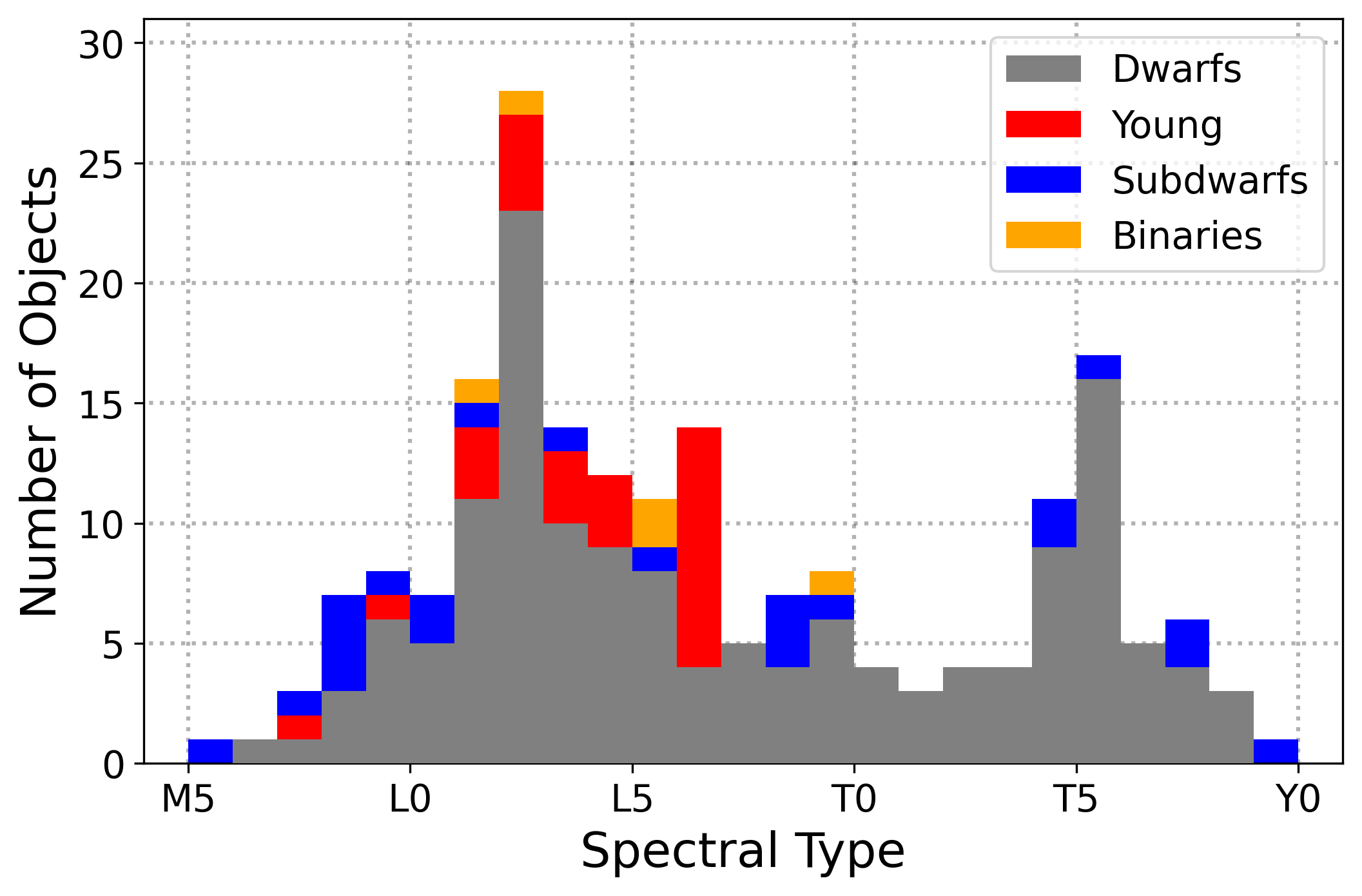}
    \caption{Distribution of final spectral types of the sample as a stacked histogram. Normal field dwarfs are shown in gray, young objects in red, and subdwarfs in blue, and potential binaries in orange. Counts by spectral type bin are vertically stacked in order of field dwarfs, then youth, subdwarfs, and lastly binaries (e.g. there is one L6 field dwarf and two young L6 objects in the New Spectra sample). Binary spectral types are their best single object type, see Section \ref{sec:binarycomments} for further commentary.}
    \label{fig:bywsptdist}
\end{figure}

\begin{deluxetable}{lcc}
\label{tab:spectroscopy}
\tablecolumns{3}
\tablecaption{Spectroscopic Observations}
\tablehead{\colhead{Column Label} & \colhead{Description} & \colhead{Example}}
\startdata
Shortname & Object shortname identifier & 0000-4614\\
Spt\tablenotemark{a} & Final spectral type & T7 \\
Instrument & Telescope/Instrument used & IRTF/SpeX \\
ObsDate & Observation date & 2023 Jul 10 \\
Observer\tablenotemark{b} & Observer credit & JF, AR \\
\enddata
\tablecomments{The complete table is available in a machine-readable format in the online journal.}
\tablenotetext{a}{All spectral types are NIR and from this work.}
\tablenotetext{b}{Observation credits are given using the codes listed below.}
\tablecomments{Observer reference codes:
(AB): Adam Burgasser,
(AR): Austin Rothermich,
(AS): Adam Schneider,
(CA): Christian Aganze,
(CT): Chris Theissen,
(DBG): Daniella Bardalez Gagliuffi ,
(DC): Dan Caselden,
(DH): Chih-Chun Hsu,
(EC): Emily Calamari,
(EG): Eileen Gonzales,
(ES): Emma Softich,
(GR): Grady Robbins,
(GS): Genaro Su\'{a}rez,
(JCB): JC Beam\'{i}n ,
(JF): Jackie Faherty,
(JG): Jonathan Gagn\'{e},
(JV): Johanna Vos,
(KA): Katelyn Allers,
(LG): Leopold Gramaize,
(LH): Les Hamlet,
(MA): Michaela Allen,
(MP): Mark Popinchalk,
(PK): Preethi Karpoor,
(RG): Roman Gerasimov,
(RK): Rocio Kiman,
(TB): Tom Bickle}
\end{deluxetable}

\section{Spectral Typing}\label{sec:sptying}
We spectral type all objects by comparing their spectrum to NIR spectral standards available through \texttt{SPLAT} \citep{splat} and additional low-metallicity standards introduced in \citet{burgasser25_sdT}. We determine each object's spectral type through $\chi^2$ minimization followed by visual inspection. Objects best matched to low gravity or low metallicity standards were validated through secondary indicators, described in Sections \ref{sec:youngcomments} - \ref{sec:subdwarfcomments}. Objects showing potential signs of binarity were evaluated separately and typed on a case-by-case basis (see Section \ref{sec:binarycomments}). 

For different spectral types, different approaches are appropriate: for M dwarfs and M-L transition objects, we spectral type objects by normalizing and fitting exclusively to the 0.9 to 1.4 $\mu$m region as described in \citet{kirkpatrick10}. For L dwarfs, \citet{cruz18_young} showed that fitting and scaling each band individually allows for better matching of feature shapes, especially for young objects with low surface gravity. We apply the Cruz fitting method to objects displaying L dwarf features. However, the drawback to the Cruz method is the loss of information from the relative band scalings, which can be an important additional diagnostic tool for young and subdwarf objects. For L dwarfs showing low gravity or low metallicity features, we also compare the spectrum to nearby field standards (within $\pm1$ spectral types) fitting the 0.9 to 1.4 $\mu$m region to confirm if the object appears red (for youth) or blue (for subdwarfs) compared to field dwarfs. Lastly, for the T dwarfs we fit the entire spectrum to spectral type standards as recommended in \citet{burgasser06}, masking telluric regions as necessary. Across the sample of 200 objects, we classify 20 as late-M dwarfs, 122 as L dwarfs, and 58 as T dwarfs. 

For each object, we used the reduced spectrum, smoothing or removing telluric regions in cases as necessary. The final spectral types were visually inspected and spectral type uncertainties were applied based on the quality of fit and availability of templates; we suggest uncertainties of $\pm1$ spectral type for most objects, $\pm2$ for objects with poorer fitting but still visually displaying the correct features, and lastly $\pm3$ for objects with exceptionally poor matches to standards or objects that are between gaps/beyond standards (this uniquely affects objects with young features, where intermediate and very low gravity standards are only defined through L6, or subdwarfs where few standards bridge the mid-L range). Final spectral types are listed in Table \ref{tab:spectroscopy}. An example for each spectral type within the sample is shown against its relevant standard in Figure \ref{fig:spectralseries} in each case using the relevant spectral typing method. The final distribution of spectral types is shown in Figure \ref{fig:bywsptdist}, separated by objects that are new discoveries in this work and follow-up observations of previously discovered objects.

\subsection{Comments on individual objects} \label{sec:objcomments}
In this subsection, we comment on individual objects that show signs of youth, low-metallicity, binarity, or other indicators that separate them from standard field objects. We also investigate the sample's potential membership in young moving groups through their positions and proper motions using BANYAN~$\Sigma$ \citep{gagne18_banyan, gagne26_moca} and the Montreal Open Clusters and Associations database (MOCA; \citealt{gagne26_moca}).

\subsubsection{BANYAN~$\Sigma$ Moving Group Membership}
We compute the sample's young moving group (YMG) association membership probabilities through BANYAN~$\Sigma$ using their proper motions and parallax (as available, best distance estimates from J or W2 magnitudes used in place as necessary) as well as their uncertainties. When radial velocities are not available, the probabilities are marginalized over all possible radial velocity values following \citet{gagne26_moca}. BANYAN~$\Sigma$ probabilities are calibrated such that 90\% of true members are recovered with a membership probability above 90\%, with rates of contamination that depend on the association, and are generally higher for inference using less observables and/or nearby associations which span a wider projected area on the sky. Of the 200 objects, 38 have cumulative young moving group membership probabilities of at least 90\% (this probability can be split among one or more moving groups). Of these 38 objects, only 11 show signs of youth in their spectrum. Nine are discussed in Section \ref{sec:youngcomments} and one is discussed in Section \ref{sec:reconfirms}. In the remaining 27 objects, none show signs of low gravity and, despite their membership likelihood being $\geq90\%$, may be contaminants and are listed in Table \ref{tab:ymgnosignatures}. We note that in some cases, objects may be associated with older young moving groups ($\gtrsim 500$ Myr) and not show strong youth indicators. We also note that membership probabilities with two moving groups should be considered with caution based on high contamination rates: the Octans-Near association (OCTN, \citealt{zuckerman13_octn}) appears to generate highly contaminated lists of candidates according to our internal testing, and we therefore recommend treating the OCTN candidates as highly tentative, and the Ursa Major corona (CUMA, \citealt{gagne20_ursa}) is still being vetted and likely has high contamination rates.

\begin{deluxetable}{c c c}
    \tablecolumns{3}
    \label{tab:ymgnosignatures}
    \tablecaption{Objects with BANYAN~$\Sigma$ moving group membership likelihoods $>90\%$ that lack youth signatures}
    \tablehead{\colhead{Shortname} & \colhead{Spectral Type} & \colhead{Moving Group}}
    \startdata
    $0000-4614$ & T$7\pm1$ & ABDMG \\
    $0018+5650$ & T$5\pm1$ & CARN \\
    $0335-4439$ & T$4.5\pm1$ & CARN \\
    $0536+1912$ & L$4\pm1$ & ARG \\
    $0601+3831$ & L$7\pm1$ & ABDMG \\
    $0649+5535$ & T$4.5\pm1$ & OCTN \\
    $0727-7633$ & T$8\pm1$ & CRIUS135 \\
    $0738+0835$ & L$8\pm1$ & OCTN \\
    $0757-4230$ & L$7.5\pm1$ & ARG \\
    $0758+5711$ & T$6.5\pm1$ & OCEMG \\
    $0942-2551$ & L$1\pm1$ & CARN \\
    $0958-1259$ & L$4\pm1$ & ARG \\
    $1005-6912$ & T$3\pm1$ & CUMA \\
    $1027-0618$ & L$4\pm1$ & CRIUS197 \\
    $1031-7323$ & M$9\pm1$ & CUMA \\
    $1210+0333$ & T$5\pm1$ & CUMA \\
    $1211-1600$ & T$8\pm1$ & VCAN \\
    $1351-1015$ & L$3\pm2$ & ARG \\
    $1457-1817$ & L$1.5\pm1$ & CRIUS209 \\
    $1515-0623$ & T$3\pm2$ & ARG \\
    $1523+4052$ & L$2\pm1$ & HSC453 \\
    $1551-4611$ & L$0\pm2$ & CRIUS209 \\
    $1641-1719$ & L$6\pm1$ & OCTN \\
    $1656-1422$ & L$0.5\pm1$ & CRIUS197 \\
    $1853-5406$ & T$5\pm1$ & CRIUS135 \\
    $2055+0216$ & T$5.5\pm1$ & ARG \\
    $2134+4853$ & L$2\pm1$ & ARG 
    \enddata
    \tablecomments{Moving Group abbreviations and references: 
    ABDMG: (AB Doradus moving group, \citealt{zuckerman04}), 
    ARG: (Argus association, \citealt{zuckerman19_arg}),
    CARN: (Carina-Near moving group, \citealt{zuckerman06_carn}),
    CRIUS135: (Crius 135, \citealt{moranta22}),
    CRIUS197: (Crius 197, \citealt{moranta22}),
    CRIUS209: (Crius 209, \citealt{moranta22}),
    CUMA: (Ursa Major corona, \citealt{gagne20_ursa}),
    HSC453: (HSC 453 moving group, \citealt{hunt23_ymgs}),
    OCEMG: (Oceanus moving group, \citealt{gagne23_ocn}),
    OCTN: (Octans-Near association, \citealt{zuckerman13_octn}),
    VCAN: (Volans-Carina Near association, \citealt{moranta22}).
    }
\end{deluxetable}

\subsubsection{Young Objects}\label{sec:youngcomments}
Twenty-five objects in the sample show signs of youth in their spectrum (23 are discussed in this section and an additional two are discussed in Section \ref{sec:reconfirms}). We first identify objects as potentially young by comparing to the low gravity NIR standards available through \texttt{SPLAT} (\citealt{splat} and references therein). Young objects, particularly late-M and L dwarfs, show enhanced FeH absorption leading to triangular-shaped H band continua \citep{cruz18_young}, and appear red compared to same-spectral type field standards when normalized in the J band \citep{kirkpatrick10}. After identifying objects with youth spectral signatures, we investigate secondary youth indicators such as spectral indices or young moving group memberships. 

For objects between spectral types M5 - L7, we compute gravity-sensitive spectral indices from \citet{Allersgrav} and ``score'' the object's gravity. In the \citet{Allersgrav} scoring scheme, an object's FeH$_z$, VO$_z$, KI$_J$, and H-cont indices are compared to field objects of the same spectral type. Each index is compared individually and assigned a score of 0 (equivalent to field objects), 1 (supporting low gravity, at least 1$\sigma$ away from field objects), or 2 (strong indication of low gravity,  even further from field objects). Then, the median score across the four indices yields the object's gravity classification: median scores $\leq 0.5$ are consistent with field gravity (FLD-G), median scores of 1 denote intermediate gravity (INT-G), and median scores $\geq1.5$ are consistent with very low gravity objects (VL-G). For the objects below, we report the four index scores as (FeH$_z$ VO$_z$ KI$_J$ H-cont). In cases where an index could not be measured or the uncertainty on the index is too large to be conclusive, we report it as `-' and do not include it in median calculations.

In cases with suspected/confirmed young moving group membership in associations with known ages, we estimate the object's mass by first estimating the object's temperature using temperature-spectral type relations for young objects from \citet{Sanghi23}. Then, using the Sonora Diamondback evolutionary models \citep{diamondback} and the age of its host YMG, we compute the object's mass and show its position against temperature versus age mass isochrones in Figure \ref{fig:youngmasses}. Mass estimates were made using the hybrid gravity, f$_\mathrm{sed}=2$ cloud parametrization, and solar metallicity track options.  Uncertainties in mass estimates were computed through Monte Carlo propagation of temperature and age uncertainties and integrating over the temperature-age parameter space, where evolutionary mass tracks are significantly more sensitive to temperature uncertainties than age uncertainties. Age uncertainties are on the order of tens to a couple hundred Myr depending on the moving group. 

\begin{figure}
        \centering
        \includegraphics[width=\columnwidth]{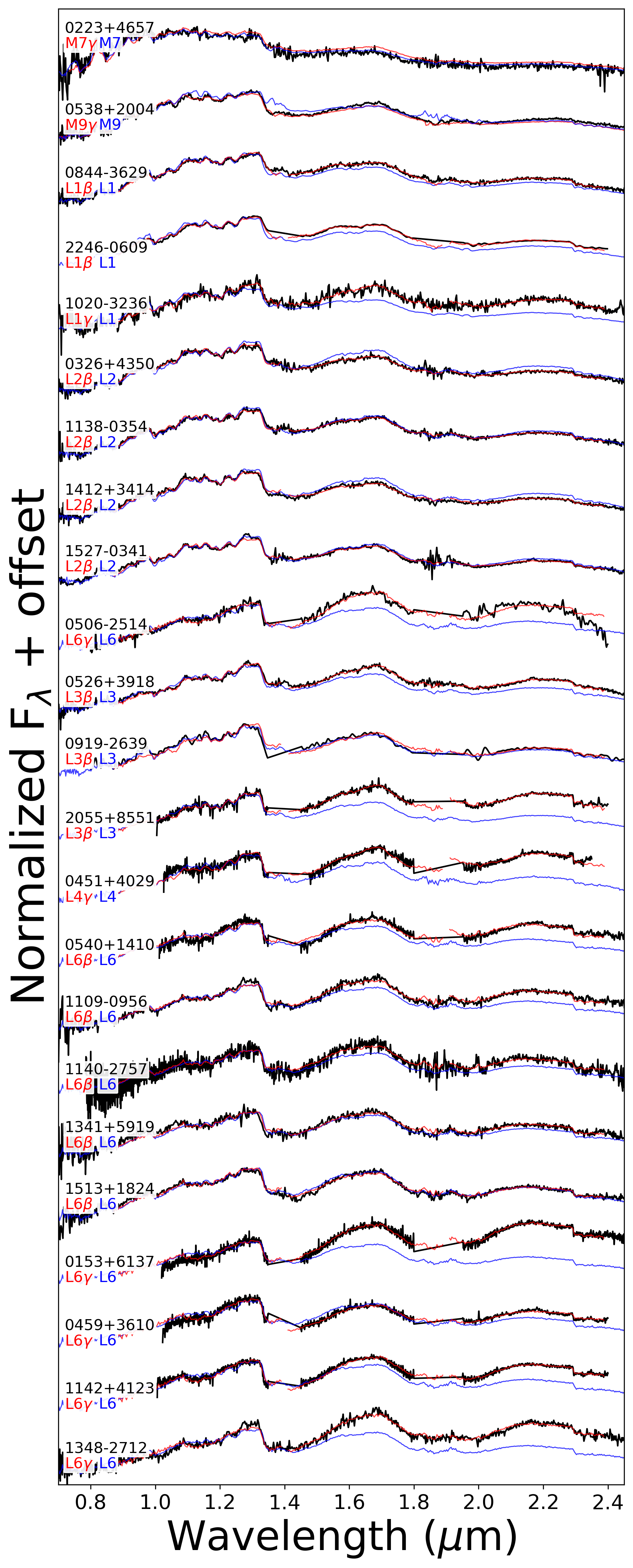}
        \caption{Normalized spectra of young objects discussed in Section \ref{sec:youngcomments}. For each object, the closest low-gravity standard is shown in red and the field standard is shown in blue. Objects are ordered by spectral type and by RA within each type.}
        \label{fig:youngspectra}
\end{figure}

\begin{figure}
    \centering
    \includegraphics[width=\columnwidth]{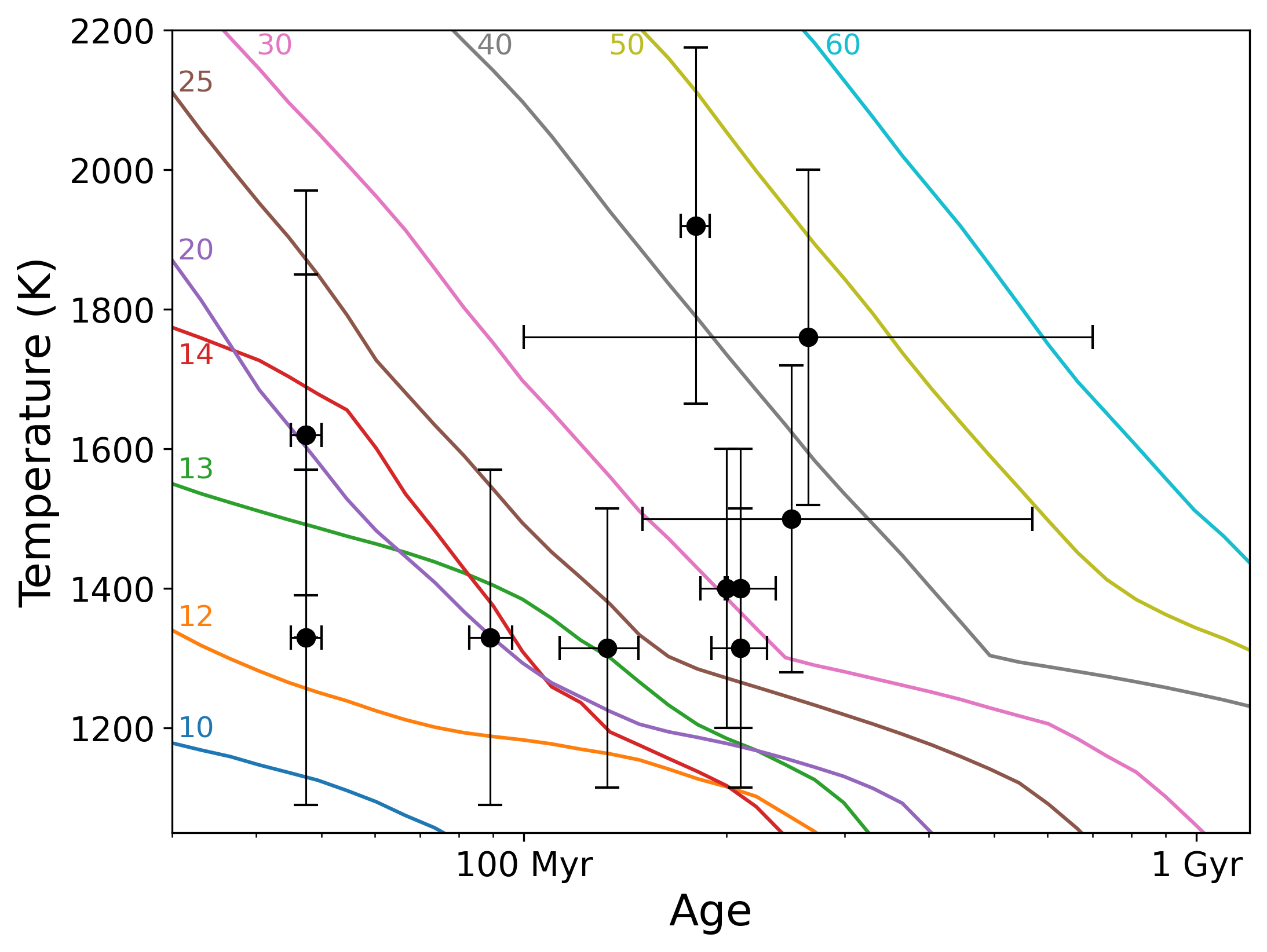}
    \caption{The 11 young objects with young moving group memberships and estimated masses are shown against Sonora Diamondback evolutionary model mass tracks. All mass tracks are in Jupiter masses and labeled along the left and upper axes. Note that two objects, $0526+3918$ and $0919-1629$, overlap at (47.5 Myr, 1620 K). Individual object ages, temperatures, and masses can be found in object descriptions in Sections \ref{sec:youngcomments}, \ref{sec:reconfirms}, and Table \ref{tab:youngobjs}.}
    \label{fig:youngmasses}
\end{figure}

Lastly, for objects without parallaxes, we estimate their distance using W2 absolute magnitude relationships for young objects from \citet{faherty16}. We select W2 instead of J band for distance estimates since the sample has more uniform W2 coverage. The spectra for objects discussed below are shown in Figure \ref{fig:youngspectra}. We summarize young objects and their youth-related properties in Table \ref{tab:youngobjs}. 

\begin{enumerate}
    \item $0153+6137$: This object was discovered by \citet{kirkpatrick21} and estimated to be a T0 dwarf at 19.23 pc from its W1$-$W2 color. However, this object's spectrum shows signatures of low gravity and is best matched by a L6$\gamma$ template. This is not the only object typed as a late L/early T dwarf from W1$-$W2 that is instead young and red compared to field standards. Based on J and W2 absolute magnitude relations for young objects in \citet{faherty16}, this object is at a distance of $33\pm11$ pc (W2). We computed gravity-sensitive indices and compared to field L6 dwarfs, this object scored (- - - 1), consistent with an INT-G classification. The object's proper motion and position do not combine to give a BANYAN~$\Sigma$ total probability of YMG membership above 90\%.
     
    \item $0223+4657$: A photometric candidate from \citet{sarro23}, this object is best matched by the M7$\gamma$ template. Compared to M7 field objects, $0223+4657$'s gravity scores are (1 - 2 1), consistent with an INT-G classification. This object is not associated with any known YMG. We note that M7$\gamma$ is the hottest youth spectral template we used, but additional flux in the object's Y and J bands, as well as Gaia DR3 distance ($\pi = 6.523\pm0.721$ mas, $d=153.30^{+19.05}_{-15.26}$ pc) are consistent with slightly hotter classifications.
    
    \item $0326+4350$: This object is a new discovery and is best fit by the L2$\beta$ standard. BANYAN~$\Sigma$ does not return probable YMG membership, but spectral indices score the object's gravity at (2 0 2 2) compared to field L2 dwarfs, consistent with a VL-G score. We estimate this object's distance to be $59\pm19$ pc (W2).
    
    \item $0451+4029$: An L4$\gamma$ object discovered in this work. Gravity-sensitive indices score this object as INT-G (0 0 2 2) compared to L4 field objects. While this object's Y band may suggest a later spectral type classification, the blue end of the spectrum has increased noise and the object is typed as an L4 object by \citet{Allersgrav} spectral index-based spectral typing. This object's youth is also supported by a 90\% overall likelihood of membership in the HSC 1347 open cluster (HSC1347; \citealt{hunt23_ymgs}). The membership probability is not split across multiple YMGs. HSC1347 has an estimated age of $250^{+320}_{-100}$ Myr \citep{hunt23_ymgs}. From \citet{Sanghi23}, an L4$\gamma$ object has an effective temperature of $1500\pm220$ K, which gives this object a mass of $35^{+15}_{-12}$ M$_{\rm Jup}$ ($0.033^{+0.014}_{-0.011}$ M$_\odot$), assuming an age of $250^{+320}_{-100}$ Myr.\footnote{HSC1347 is not well characterized beyond \citet{hunt23_ymgs} and tension exists in age estimates for the moving group. \citet{cavallo24} suggest an age of $700\pm300$ Myr instead. In this work, we assume the younger age, but using the older age estimate would increase $0451+4029$'s mass estimate to $48\pm13$ M$_{\textrm{Jup}}$ ($0.046\pm0.0.012$ M$_\odot$)} We estimate the object to be at $65\pm20$ pc (W2).
    
    \item $0459+3610$: A new discovery, this object best matches the L$6\gamma$ template and has a gravity score of (- - - 1), which equates to INT-G for L6 dwarfs. Based on W2 magnitudes, this object is at a distance of $60\pm20$ pc. BANYAN~$\Sigma$ gives this object a 96\% total likelihood of being in the AB Doradus moving group (ABDMG, \citealt{zuckerman04}), which has an age of $133^{+15}_{-20}$ Myr \citep{gagne18_abd_age}. Assuming a temperature of $1315\pm200$ K, this object has a mass of $20^{+7}_{-6}$ M$_{\rm Jup}$ ($0.019^{+0.007}_{-0.006}$ M$_\odot$).
    
    \item $0506-2514$: This object is a new discovery best fit by the L6$\gamma$ template. Its W2 magnitude gives a distance of $44\pm15$ pc. Gravity-sensitive indices score the object as (- - - 1), or INT-G for an L6 dwarf. This object does not have a total BANYAN~$\Sigma$ YMG membership probability above 90\%. 

    \item $0526+3918$: This object is also a new discovery and is best fit by the L3$\beta$ standard with a gravity score of (2 1 2 1), equivalent to VL-G. We estimate this object's distance to be $41\pm14$ pc. This object has a total YMG membership probability of 95\%, split across the Argus (ARG, $45-50$ Myr; \citealt{torres08_ymgs, zuckerman19_arg}) (80\%) and Columba (COL, $33.7^{+2.0}_{-1.9}$ Myr; \citealt{torres08_ymgs, luhman24_col})(15\%) associations.\footnote{For objects with likelihoods spread across multiple groups, the total probability is multiplied by each association's normalized probability to give representative membership probabilities for each association.} Assuming membership in the Argus association and a temperature of $1620\pm230$ K, this object would have a mass of $19^{+6}_{-5}$ M$_{\rm Jup}$ ($0.018^{+0.006}_{-0.005}$ M$_\odot$). We note that the Argus association historically has a high membership false-positive rate, particularly without full kinematics and should be interpreted with caution \citep{gagne18_banyan}.

    \item $0538+2004$: Originally discovered by \citet{reyle18_ucd}, this object was phototyped as M9.5. The spectrum shows a prominently peaky H-band and is best matched by the M9$\gamma$ standard. The object's Gaia DR3 parallax ($\pi=14.001\pm0.935$ mas) puts this object at $71.4^{+5.1}_{-4.5}$ pc. Gravity-sensitive indices score this object as (2 - 2 2), consistent with a VL-G gravity score. BANYAN~$\Sigma$ does not associate this source with a young moving group.

    \item $0540+1410$: A new discovery, this object is closest matched by the L6$\beta$ template, but we note it is likely a later spectral type with intermediate ($\beta$) gravity. The object is redder than the L6$\beta$ template, but bluer than the L6$\gamma$ template when normalized over the $0.9-1.4$ $\mu$m region. Additionally, the object's K-band morphology shows significant CIA H$_2$ absorption beyond $2.2$ $\mu$m. As such, we assign this object an uncertainty of 2 spectral types (L6$\beta\pm2$ compared to the standard $\pm1$). This object underscores the need for additional younger standards at later spectral types. Compared to field L6 dwarfs, this object's gravity score is INT-G (- - - 1). Based on its W2 apparent magnitude, this object is at a distance of $41\pm14$ pc (assuming L6). BANYAN~$\Sigma$ gives this object a 93\% probability of being in a YMG, distributed over ARG, COL, and the IC 2391 Corona (CIC2391, $57.7^{+0.5}_{-1.0}$ Myr; \citealt{meingast21_cic, galindoguil22}). Assuming membership in ARG and a temperature of $1330\pm240\pm238$ K, this object has a mass of $13^{+7}_{-4}$ M$_{\rm Jup}$ ($0.012^{+0.007}_{-0.004}$ M$_\odot$).

    \item $0844-3629$: This object is most closely matched by the L1$\beta$ template and was previously a photometric candidate from \citet{sarro23}. BANYAN~$\Sigma$ results for this object indicate it is most likely a field object unassociated with a YMG. Gravity-sensitive indices from \cite{Allersgrav} score the object's gravity as (2 1 2 1), or VL-G for L1. We type this object as L1$\beta$ and not L1$\gamma$ because the band shapes are better matched by the $\beta$ gravity standard. The object has a measured parallax of $\pi=18.626\pm0.797$ mas (Gaia DR3 5626165303859757696,\citealt{gaiadr3}), which puts it at a distance of $53.69^{+2.40}_{-2.20}$ pc. 

    \item $0919-1629$: A new discovery, we classify this object as L3$\beta \pm 2$. Individual band shapes and scaling suggest this object is between the L3 and L6 $\beta$ gravity standards, a gap without well-established standards for comparison. However, index-based classification from \citep{Allersgrav} suggests this is an earlier spectral type and significant absorption features in the J band appear similar to those of earlier L dwarfs.  Assuming L3$\beta$, the gravity score for this object is (1 1 1 1), consistent with INT-G classification. Based on the object's W2 magnitude, it is at a distance of $68\pm23$ pc. BANYAN~$\Sigma$ gives this object a 98\% chance of being in a YMG, distributed across ARG (40\%), the Carina-near moving group (CARN, 200 Myr; \citealt{zuckerman06_carn}) (24\%), the Crius162 moving group (CRIUS162 $100-700$ Myr; \citealt{moranta22}) (17\%), CIC2391 (9\%), and the Octans-near association (OCTN, $30-100$ Myr; \citealt{zuckerman13_octn}) (8\%). Assuming membership in ARG and a temperature of $1630^{+350}_{-290}$ K, this object would have a mass of $20^{+8}_{-6}$ M$_{\rm Jup}$ ($0.019^{+0.008}_{-0.006}$ M$_\odot$). Note that mass estimates are particularly sensitive to temperatures and an earlier spectral type for the same age results in a larger mass while a later classification would yield a smaller, more planetary mass.

    \item $1020-3236$: We type this object as L$1\gamma$ based on weaker FeH features in the H band compared to field L1 standards. Furthermore, this object's H and K bands are significantly redder than field standards. We note that compared to the L$1\gamma$ standard, this object's K band is overluminous despite a decent match in the H band. Gravity-sensitive indices suggest this object has FLD-G gravity for an L1 (0 1 1 0), but classification through both Cruz and Kirkpatrick spectral typing methods yields an L$1\gamma$ spectral type. BANYAN~$\Sigma$ gives the object a 92\% likelihood to be a member of the CRIUS197 association \citep{moranta22}. \citet{robbins23} used the rotation periods of 5 verified CRIUS197 members to derive an age estimate of $180\pm9$ Myr for the group, but noted several objects with significantly older ($\sim670$ Myr, 1 Gyr) ages that may also be part of the group. It is unclear if the $180\pm9$ Myr age fully encompasses CRIUS197's members since the group has a high contamination rate. Assuming the $180\pm9$ Myr age distribution and a temperature of $1920\pm255$ K, we estimate this object's mass to be $44^{+9}_{-8}$ M$_\mathrm{Jup}$ ($0.042^{+0.009}_{-0.008}$ M$_\odot$). Based on the object's W2 magnitude, we estimate its distance to be $92\pm31$ pc.
    
    \item $1109-0956$: A new discovery, we type this object as L$6\beta\pm2$ as it is best matched by the latest intermediate gravity standard but is redder and likely requires a slightly later spectral type for a complete match. As with 0540+1410, it is redder than the L$6\beta$ standard, but bluer than the L$6\gamma$ standard, suggesting it is an intermediate gravity object later than L6. Assuming an L6 spectral type, gravity-sensitive indices score this object as (- - - 1), INT-G. This object does not have YMG association membership likelihood above 90\% and is most likely a field object. With its apparent W2 magnitude, it is at a distance of $48\pm16$ pc (assuming L$6\beta$).
 
    \item $1138-0354$:  A new discovery, we type this object as L$2\beta$. We note that there is sufficient FeH absorption in the H band to consider a field classification, but this object appears significantly redder than the L2 field standard. Furthermore, gravity-sensitive indices score this object as INT-G (1 0 1 1). BANYAN~$\Sigma$ gives this object a 95\% chance of being associated with a YMG, divided across CRIUS162 (80\%) and OCTN (15\%). Assuming membership in CRIUS162 and a temperature of $1760\pm240$ K, this object has a mass of $46^{+18}_{-16}$ M$_{\rm Jup}$ ($0.044^{+0.017}_{-0.015}$ M$_\odot$). We estimate this object's distance to be $68\pm23$ pc.
   
    \item $1140-2757$: A new discovery we spectral type as L$6\beta\pm2$. Like 1109-0956 and 0540+1410, this object is likely later than L6 but still intermediate gravity. Classification by spectral indices from \citet{Allersgrav} suggests this object is closer to L7-L8, so we assign it a spectral uncertainty of 2 types. The gravity score for this object is FLD-G (- - - 0) compared to both L6 and L7 dwarfs, but the object appears red compared to both L6 and L7 field standards. We estimate this object's distance to be $62\pm21$ pc (assuming L$6\beta$). BANYAN~$\Sigma$ gives this object a 94\% likelihood to be associated with a YMG, split across the Volcans-Carina near association (VCAN, $89^{+7}_{-6}$ Myr; \citealt{moranta22, gagne26_moca}) (75\%) and CARN (15\%). Assuming membership in VCAN and a temperature of $1330\pm240$ K, we estimate this object's mass to be $19^{+7}_{-6}$ M$_{\rm Jup}$ ($0.018^{+0.007}_{-0.006}$ M$_\odot$).

    \item $1142+4123$: Discovered by \citet{gagne23_ocn} and originally typed as T0 based on its W1-W2 color, this object's spectrum is best matched by an L$6\gamma$ template. The spectrum shows clear youth signatures in its H band and is significantly redder than similar type field standards. We estimate this object to be at $48\pm16$ pc. This object's gravity score is (- - - 1), consistent with INT-G for L6. BANYAN~$\Sigma$ gives the object a 94\% likelihood to be associated with a YMG. That probability is distributed across the Crius 224 moving group (CRIUS224, $210\pm20$ Myr; \citealt{moranta22, barber25}) (55\%) and the Oceanus moving group (OCEMG, $500-700$ Myr; \citealt{gagne23_ocn}) (38\%). Assuming CRIUS224 membership and a temperature of $1315\pm200$ K, this object's mass is estimated at $25\pm8$ M$_{\rm Jup}$ ($0.024\pm0.008$ M$_\odot$).

    \item $1341+5919$: A new discovery, we type this object as $L6\beta\pm2$. Similar to a few objects already discussed, this object is likely a slightly later type than currently spanned by young spectral standards, underscoring the need to establish a more complete youth spectral standard series. For this particular object, while the H and K band morphologies match an L$6\beta$ standard, the J band is overluminous at 1.0 $\mu$m and suggests a later spectral type. Assuming an L6 spectral type, gravity-sensitive indices score this object as INT-G (- - - 1) and we estimate the object's distance to be $47\pm15$ pc. This object is not associated with a YMG by BANYAN~$\Sigma$ and may be a field object or part of an unknown young moving group. 

    \item $1348-2712$: A new discovery, we best match this object's spectrum to the L$6\gamma$ standard. Gravity-sensitive indices score this object as VL-G (- - - 2). We estimate the object to be at a distance of $48\pm16$ pc. BANYAN~$\Sigma$ gives this object a 94\% probability of being associated with a YMG, distributed across three associations: the Crius 209 moving group (CRIUS209; \citealt{moranta22}) (63\%), CARN (13\%), and ARG (9\%). The CRIUS209 association lacks an age estimate, so we do not estimate this object's mass. 

    \item $1412+3414$: Also a new discovery, we type this object as L$2\beta$, supported by INT-G gravity scores (1 1 1 0) compared to L2 objects. This object is not associated with a YMG by BANYAN~$\Sigma$. We estimate the object's distance to be $73\pm24$ pc. 

    \item $1513+1824$: A new discovery, this object's spectrum is most closely matched by the L$6\beta$ standard, but when normalized in the J band is blue compared to the L$6\beta$ standard. Currently, there are limited standards between L$3\beta$ - L$6\beta$. This object, like several others, may benefit from additional standards allowing more precise spectral typing around the L6 spectral types. Gravity-sensitive indices classify this object as INT-G (1 - 2 1) for L6. BANYAN~$\Sigma$ does not give this object a likelihood of YMG membership above 90\%.  We estimate this object's distance to be $57\pm19$ pc.

    \item $1527-0341$: A new discovery, we match this object's spectrum to the L$2\beta$ standard and estimate its distance to be $59\pm18$ pc. This object's gravity score is INT-G (1 1 1 1). BANYAN~$\Sigma$ does not give this object a cumulative probability of YMG membership above 90\%.

    \item $2055+8551$: A new discovery, we type this object as L$3\gamma\pm2$. While the band shapes are best matched by the L$3\gamma$ standard, we note that scaling between the bands implies a low-gravity object between L4$\gamma$ and L$6\gamma$. The J band is a particularly strong match to L$3\gamma$ and later spectral types cannot reproduce the $1.0-1.3$ $\mu$m portion of the spectrum. Instead, we suggest this is a very reddened L$3\gamma$. Classification by index using the \citet{Allersgrav} set types this object as an L3.5 with FLD gravity scores (0 0 0 1), but the H band shows a clear lack of FeH absorption and the object's spectrum is exceedingly red compared to L3 field standards. BANYAN~$\Sigma$ does not give this object a YMG membership probability over 90\%. We estimate this object's distance to be $60\pm20$ pc. 

    \item $2246-0609$: Previously a photometric candidate from \citet{DM26}, we type this object as L$1\beta$. The object's band morphologies are best matched by the L$1\beta$ standard and the spectrum is red compared to the L1 field standard. We cannot verify youth through secondary indicators: gravity-sensitive indices score the object's gravity as FLD (2 0 1 0) and BANYAN~$\Sigma$ does not give this object a YMG membership probability above 90\%. We classify this object as L$1\beta$ based on the shape of each spectral band as well as relative scaling compared to the L1 field standard. Based on the object's W2 magnitude, we estimate its distance to be $55\pm18$ pc. 

\end{enumerate}

\begin{deluxetable*}{c c c c c c c c c} 
    \tablecolumns{9} 
    \label{tab:youngobjs}
    \tablecaption{Young objects discussed individually in Sections \ref{sec:youngcomments} \& \ref{sec:reconfirms}}
        \tablehead{
        \colhead{Shortname} & \colhead{Spectral Type} & \colhead{Gravity Score} & \colhead{Distance} &\colhead{Method\tablenotemark{a}} & \colhead{Young Moving Group} & \colhead{Est. Age} & \colhead{Est. Temperature} & \colhead{Est. Mass} \\
        \colhead{} & \colhead{} & \colhead{} & \colhead{(pc)} & \colhead{} & \colhead{} & \colhead{(Myr)} & \colhead{(K)} & \colhead{(M$_\mathrm{Jup}$)}}
    \startdata
    $0153+6137$ & L$6\gamma\pm1$ & (- - - 1) & $33\pm11$ & W2 & \dots & \dots & \dots & \dots \\
    $0223+4657$ & M$7\gamma\pm2$ & (1 - 2 1)  & $153.30^{+19.05}_{-15.26}$ & Plx & \dots & \dots & \dots & \dots \\
    $0326+4350$ & L$2\beta\pm1$  & (2 0 2 2) & $59\pm19$ & W2 & \dots & \dots & \dots & \dots \\
    $0451+4029$ & L$4\gamma\pm1$ & (0 0 2 2) & $65\pm20$ & W2 & HSC 1347 & $250^{+320}_{-100}$ & $1500\pm220$ & $35^{+15}_{-12}$ \\
    $0459+3610$ & L$6\gamma\pm1$ & (- - - 1) & $60\pm20$ & W2 & AB Doradus (ABDMG) & $133^{+15}_{-20}$ & $1315\pm200$ & $20^{+7}_{-6}$ \\
    $0506-2514$ & L$6\gamma\pm1$ & (- - - 1) & $44\pm15$ & W2 & \dots & \dots & \dots & \dots \\
    $0526+3918$ & L$3\beta\pm1$  & (2 1 2 1) & $41\pm14$ & W2 & Argus (ARG) & $45-50$ & $1620\pm230$ & $19^{+6}_{-5}$ \\
    $0538+2004$ & M$9\gamma\pm1$ & (2 - 2 2) & $71.4^{+5.1}_{-4.5}$ & Plx & \dots & \dots & \dots & \dots \\
    $0540+1410$ & L$6\beta\pm2$  & (- - - 1) & $41\pm14$ & W2 & Argus (ARG) & $45-50$ & $1330\pm240$ & $13^{+7}_{-4}$ \\
    $0844-3629$ & L$1\beta\pm1$  & (2 1 2 1) & $53.69^{+2.40}_{-2.20}$ & Plx & \dots & \dots & \dots & \dots \\
    $0919-1629$ & L$3\beta\pm2$  & (1 1 1 1) & $68\pm23$ & W2 & Argus (ARG) & $45-50$ & $1620^{+350}_{-290}$ & $20^{+8}_{-6}$ \\
    $1020-3236$ & L$1\gamma\pm1$ & (0 1 1 0) & $92\pm31$ & W2 & CRIUS 197 & $180\pm9$ & $1920\pm255$ & $44^{+9}_{-8}$ \\
    $1109-0956$ & L$6\beta\pm2$  & (- - - 1) & $48\pm16$ & W2 & \dots & \dots & \dots & \dots \\
    $1138-0354$ & L$2\beta\pm1$  & (1 0 1 1) & $68\pm23$ & W2 & CRIUS 162 & $100-700$ & $1760+240$ & $46^{+18}_{-16}$ \\
    $1140-2757$ & L$6\beta\pm2$  & (- - - 0) & $62\pm21$ & W2 & Volans-Carina Near (VCAN) & $89^{+7}_{-6}$ & $1330\pm240$ & $19^{+7}_{-6}$ \\
    $1142+4123$ & L$6\gamma\pm1$ & (- - - 1) & $48\pm16$ & W2 & CRIUS 224 & $210\pm20$ & $1316\pm200$ & $25\pm8$ \\
    $1341+5919$ & L$6\beta\pm2$  & (- - - 1) & $47\pm15$ & W2 & \dots & \dots & \dots & \dots \\
    $1348-2712$ & L$6\gamma\pm2$ & (- - - 2) & $48\pm16$ & W2 & \dots & \dots & \dots & \dots \\
    $1412+3414$ & L$2\beta\pm2$  & (1 1 1 0) & $73\pm24$ & W2 & \dots & \dots & \dots & \dots \\
    $1513+1824$ & L$6\beta\pm1$  & (1 - 2 1) & $57\pm19$ & W2 & \dots & \dots & \dots & \dots \\
    $1527-0341$ & L$2\beta\pm1$  & (1 1 1 1) & $59\pm18$ & W2 & \dots & \dots & \dots & \dots \\
    $2055+8551$ & L$3\gamma\pm2$ & (0 0 0 1) & $60\pm20$ & W2 & \dots & \dots & \dots & \dots \\
    $2246-0609$ & L$1\beta\pm1$  & (2 0 1 0) & $55\pm18$ & W2 & \dots & \dots & \dots & \dots \\
    $0723-3309$ & L$4\gamma\pm2$ & (2 - 2 0) & $32.43^{+2.21}_{-1.95}$ & Plx & Carina-Near (CARN) & $200\pm40$ & $1400\pm200$ & $27^{+8}_{-9}$ \\
    $1734-4813$ & L$4\gamma\pm2$ & (0 - 1 1) & $26.39^{+2.19}_{-1.88}$ & Plx & MELANGE-5 (MEL5) & $210\pm27$ & $1400\pm200$ & $28^{+8}_{-9}$
    \enddata
    \tablenotetext{a}{Distances are determined by parallax (Plx) or by W2 absolute magnitude relations (W2) for young objects from \citet{faherty16} assuming the spectral type listed.}
    \tablecomments{Objects appear in RA order and by Section. Discussion for objects through $2246-0609$ can be found in Section \ref{sec:youngcomments} while $0723-3309$ and $1734-4813$ are in Section \ref{sec:reconfirms}. Objects with age, temperature, and mass estimates are plotted in Figure \ref{fig:youngmasses}.}
\end{deluxetable*}

\subsubsection{Low Metallicity Subdwarfs}\label{sec:subdwarfcomments}
Twenty-two objects show signs of low metallicity. Subdwarfs belong to an older, more metal-poor population of objects than can be found in the Milky Way's thin disk but often can be traced back to thick disk or halo origins \citep{zhang17_sd1}. This results in subdwarfs having higher kinematics than field objects and their classification can be aided by high tangential velocities \citep{faherty09, dupuy17}. \citet{faherty09} found that for a sample of field M, L, and T dwarfs within 20 pc of the Sun, median tangential velocities were $\mathrm{v}_{\mathrm{tan}}\leq35$ km/s. \citet{zhang18_sd4} found that for samples of L subdwarfs, their tangential velocities were generally greater than 50 km/s with a significant number of subdwarfs having tangential velocities above 100 km/s. While tangential velocities can be useful, subdwarf photometric distance estimations are less constrained than for field dwarf equivalents. In this work, we use absolute J and W2 magnitude relationships from \citet{gonzales18} to estimate distances for late-M through early-L subdwarfs and then new J and W2-based distance estimators from \citet{burgasser25_sdT} for T subdwarfs. \citet{zhang18_sd4} and \citet{zhang19_sd6} also provides J, H, K, W1, and W2-based distance estimators for L0-L7 subdwarfs. For L subdwarfs, we use estimate distances using \citet{gonzales18} and \cite{zhang19_sd6} W2 absolute magnitude relations and assume 25\% distance uncertainties. Few late-L subdwarfs are known and no current absolute magnitude relation exists for L/T transition subdwarfs.

Subdwarfs can also be identified in the infrared by their bluer colors compared to field objects through the suppression of the H and K bands from enhance CIA H$_2$ absorption. Their blue colors are also a product of low metallicity subdwarf atmospheres being significantly opacity-free, resulting in observations that reach far deeper into the photosphere than for normal field dwarfs. Furthermore, late-M to early-L subdwarfs show stronger FeH, TiO, and CaH as well as weakened VO features compared to field dwarfs. For a full review of M-L subdwarfs, see \citet{zhang17_sd1, zhang17_sd2, zhang18_sd3} and references therein. 

Similar to how young objects are divided by gravity classes, subdwarfs can be subdivided by metallicity classes. Such systems exist separately for each spectral class (\citealt{Gizis97} and \citealt{Lepine07} for M subdwarfs, \citealt{zhang17_sd1} for L subdwarfs, and \citealt{burgasser25_sdT} for T subdwarfs) but all share similar nomenclature; within a spectral class, objects showing low metallicity characteristics are denoted as ``sd\_'', objects showing extremely strong low metallicity signatures are ``esd\_'', and lastly, ultra-metal poor objects are known as ``usd\_''. There also exists a hybrid ``d/sd\_'' classification for objects showing more low metallicity features than standard dwarfs, but less than established subdwarfs. The d/sd, sd, esd, and usd classifications are tied to both spectral features and metallicity. For example, \citet{zhang17_sd1} established that for L dwarfs, the [Fe/H] metallicity of each class, from standard dwarfs (dL) to ultra subdwarfs (usdL) was: $\mathrm{dL}>-0.3$; $-0.3 \geq \mathrm{sdL}>-1.0$; $-1.0\geq\mathrm{esdL}>-1.7$; $\mathrm{usdL}\leq-1.7$.

At later spectral types, T subdwarfs are, in contrast, a more recent discovery given their intrinsic faintness. Such objects are most easily identified through highly suppressed K band flux (again from CIA H$_2$ absorption). Recently, \citet{burgasser25_sdT} established the first metallicity classification system for T subdwarfs, including several spectral indices that can be combined to estimate objects' [M/H] and [Fe/H] metallicity. To summarize briefly, \citet{burgasser25_sdT} selected T subdwarfs based on their $J-W2$ color and reduced proper motion. The reduced proper motion cut helped identify objects with large tangential velocities, supporting thick disk and halo memberships. In their analysis, they measured 10 spectral indices to separate low metallicity subdwarfs from other T dwarfs. From the 10 spectral indices, they derive four metallicity indices $\zeta_{T,1-4}$ that compare the [H2O-J], [H2O-H], [CH4-H], [K/H], and [H-dip] spectral indices to values measured on standard solar-metallicity dwarfs. The four metallicity indices can be combined into a single characteristic $\zeta_T$ that can be used to compute model-anchored [M/H] and [Fe/H] values. Explicitly, from Equations 17 and 18 in \citet{burgasser25_sdT}, the combined metallicity index can yield: $[\mathrm{M/H}]=1.03611\zeta_T-1.12491$ for $0.24\leq\zeta_T\leq1.2$ and $-1.34\leq[\mathrm{M/H}]\leq+0.43$ as well as $[\mathrm{Fe/H}]=0.99844\zeta_T -1.07333$ for $0.71\leq\zeta_T \leq 1.11$ and $-0.37\leq[\mathrm{Fe/H}]\leq+0.14$.  For a full discussion of T subdwarfs, see \citet{burgasser25_sdT}.

\begin{figure}
    \centering
    \includegraphics[width=\columnwidth]{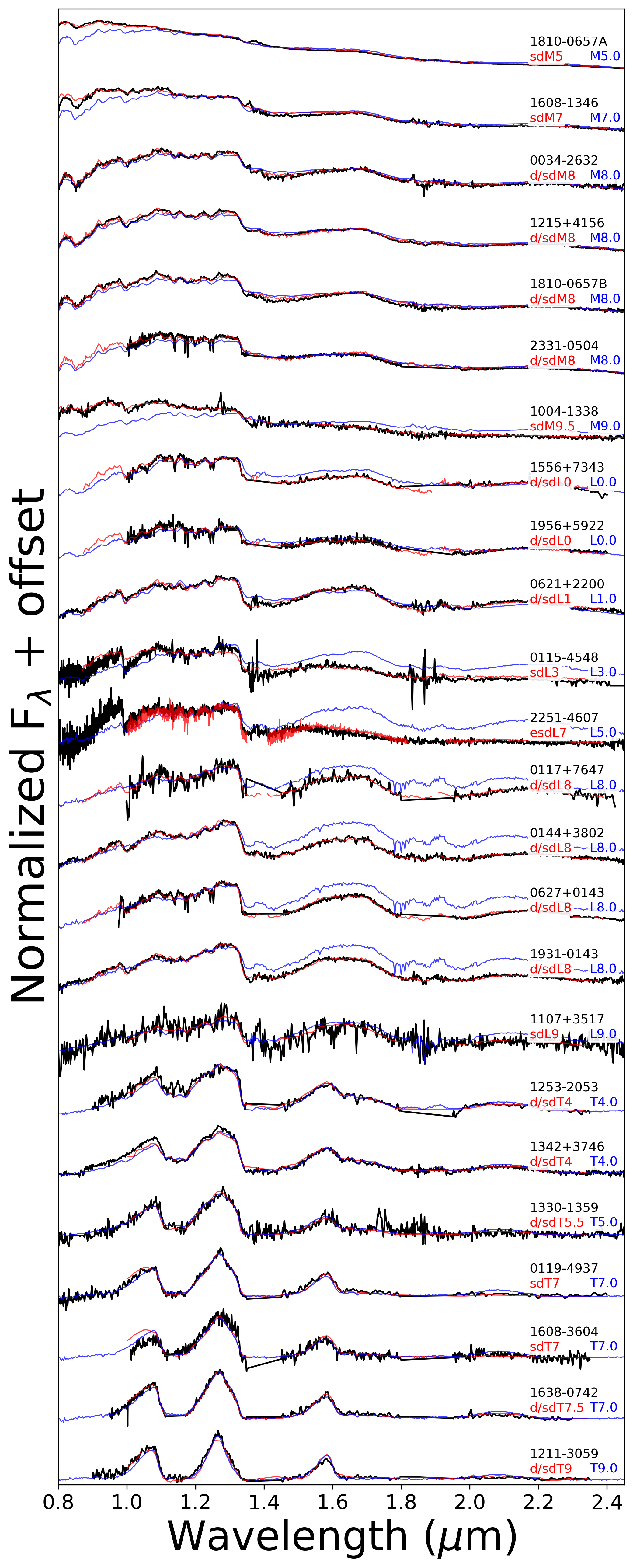}
    \caption{Normalized spectra of subdwarfs discussed in Section \ref{sec:subdwarfcomments}. For each object, the closest low metallicity standard is shown in red and the field standard is shown in blue. Objects are ordered by spectral type and by RA within each type.}
    \label{fig:subdwarfspectra}
\end{figure}

We employ several analysis tools, including the spectral and metallicity indices, from \citet{burgasser25_sdT} in our analysis of the T subdwarfs in our sample. We note that over the course of analysis for this project, the d/sdL7 standard 2MASS J11582077+0435014 was reclassified to d/sdL8 by \citet{burgasser25_sdT}; any objects that were originally classified as d/sdL7 were updated to d/sdL8 accordingly. In the following discussion of each object, we include two additional objects ($0119-4937$, $0144+3802$) that are not part of our original 200 object sample but were included in Section \ref{sec:romancolors} and showed spectral signatures meriting reclassification as T subdwarfs. The spectra for objects discussed below are shown in Figure \ref{fig:subdwarfspectra}. Subdwarf properties and estimated metallicites for T subdwarfs are also shown in Table \ref{tab:subdwarfs}.

\begin{enumerate}
    \item $0034-2632$: A new discovery, this object's spectrum is best matched by the d/sdM8 template and shows strong FeH absorption in its Y band, characteristic of low metallicity. The object was detected in Gaia as Gaia DR3 2346435264819600640 at a distance of $91.80^{+18.04}_{-12.95}$ pc ($\pi=10.895\pm1.790$ mas). The object has no measured radial velocity, but its total proper motion ($\mu_\mathrm{tot}=135.6\pm1.9$ mas/yr) and tangential velocity ($v_\mathrm{tan}=62\pm10$ km/s) reflect kinematics supporting thick disk membership and subdwarf classification. 

    \item 0115-4548: Discovered by \citet{karpov25} through combining proper motion selection with machine learning artifact rejection on the unTimely and unWISE catalog, \citet{karpov25} report a temperature of $2091\pm92$ K for this object after constructing an SED with optical and NIR photometry and fitting to BT-Settl models \citep{allard14_btsettl}. They also estimate a spectral type of L1-L2 based on mean colors and effective temperatures from \citet{pecaut13_colors}. However, the object's spectrum shows an extremely deep FeH feature at $1.0$ $\mu$m and a sharp drop from the J band to the $1.4$ $\mu$m H$_2$O band. Furthermore, the spectrum shows a flattened K band, very similar to subdwarfs with enhanced CIA H$_2$ absorption. The object is not well-matched by any of the subdwarf templates in \texttt{SPLAT}. Using \texttt{ucdmcmc} (see discussion of $2251-4607$ and Appendix \ref{app:cw2251} for a details on the Monte Carlo sampling code and model fitting) we best fit this object's spectrum to sdL3$\pm$1. The best fitting SAND models give this object effective temperature T$_\mathrm{eff}=2274.02^{+96.67}_{-118.74}$ K, surface gravity $\log g = 5.28^{+0.52}_{-0.59}$ dex, metallicity $[\mathrm{M/H}]=-1.00^{+0.33}_{-0.30}$ dex, $\alpha$-enrichment $[\alpha\mathrm{/Fe}]=0.28^{+0.10}_{-0.16}$ dex, and a distance of $d=109.16^{+8.91}_{-9.15}$ pc. We note that based on the metallicity scale from \citet{zhang17_sd1} (sdL$>-1.0$, esdL$\leq-1.0$), this object's SAND-based metallicity is at the border of sdL3 and esdL3, but the spectrum appears red compared to the esdL3 standard SDSS J$125637.16-022452.2$ \citep{Siva09}. Model fitting to the BT-Dusty suite yields a metallicity of $[\mathrm{M/H}]=-0.74^{+0.18}_{-0.16}$ dex and reinforces labeling this object as sdL3 instead of esdL3. 
    This object's total proper motion is the second highest in our sample at $\mu_\mathrm{tot}=983.7\pm3.0$ mas/yr. At a distance of 109 pc, its tangential velocity is exceptionally high at $v_\mathrm{tan}=508\pm43$ km/s. In Galactocentric UVW velocities, assuming radial velocities from $-300$ to $300$ km/s, these kinematics suggest halo origins, regardless of radial velocity, as shown in the lower panel of Figure \ref{fig:2251}.
    
    \item $0117+7647$: Previously a photometric candidate from \citet{karpov25}, we type this object as d/sdL8. The spectrum shows enhanced H$_2$O and FeH absorption compared to field L8 objects and both the H and K bands are suppressed, supporting a subdwarf classification.  Compared to the d/sdL8 standard, this object has more K band flux, suggesting the CIA H$_2$ absorption is not as strong as in lower metallicites, but the object shows significant CIA H$_2$ absorption compared to field L dwarfs. 

    \item $0119-4937$: This object was originally discovered by \citet{griffith12} and its spectrum was classified by \citet{kirkpatrick21} as a blue T7. With the new metallicity scheme for T subdwarfs from \citet{burgasser25_sdT} we find this object meets the criteria for a subdwarf classification and is best matched by the sdT7 standard. The K band flux is strongly suppressed from enhanced CIA H$_2$, a strong indication of low metallicity. The object shows weaker CH$_4$ H band absorption than in the d/sdT7.5 or d/sdT8 standards. Based on its J and W2 magnitudes, we estimate this object to be at a distance of $24\pm5$ pc based on J and W2 absolute magnitude relations in \citet{burgasser25_sdT}. The object's total proper motion ($\mu_\mathrm{tot}=793.7\pm30.2$ mas/yr) and subsequent tangential velocity ($v_\mathrm{tan}=90\pm19$ km/s) support thick disk membership. We compute the sdT spectral indices and find that the object is well separated from solar metallicity tracks in four of six index plots (see Fig. 16 in \citet{burgasser25_sdT}), only marginally within solar metallicity uncertainties in H$_2$O-H vs H$_2$O-J and Y$/$J vs H$_2$O-J$+$CH$_4$-J. This object's metallicity indices with Monte Carlo estimated uncertainties are: $\zeta_{T,1} =$ [Out Of Range], 
     $\zeta_{T,2} = 0.93\pm0.15$, $\zeta_{T,3}=0.51\pm0.68$, and $\zeta_{T,4}=0.44\pm0.07$, with an uncertainty-weighted mean of $\zeta_T=0.54\pm0.06$, excluding $\zeta_{T,3}$ due to large uncertainties. Using [M/H] and [Fe/H] relations for $\zeta_T$ from \citet{burgasser25_sdT}, we estimate that 0119-4937 has [M/H]$=-0.57\pm0.30$ dex, consistent with a low-metallicity classification. The characteristic $\zeta_T$ index is outside the range to calculate [Fe/H] ($0.71\leq \zeta_T \leq 1.11$). 
    
    \item $0144+3802$: This object was both discovered and spectrally classified in \citet{Kirkpatrick2024} as a blue L5.5 object. We suggest reclassifying this object as d/sdL8 based on its strong FeH absorption feature at 0.99 $\mu$m and blue color compared to field standards. This object is better fit by the d/sdL8 standard than dwarf standards.
    
    \item $0621+2200$: Discovered by \citet{karpov25}, this object was estimated to be between L2-L3 with $T=2000\pm100$ K at $53.2\pm6.6$ pc. The spectrum is in rough agreement with their photometric analysis, but shows signs of low metallicity. We type this object as d/sdL1 based on its strong FeH absorption at 0.99 $\mu$m and suppressed H and K bands compared to early L field standards. This object's total proper motion is $\mu_\mathrm{tot} =362.2\pm5.9$ mas/yr. Based on \citet{gonzales18} and \citet{zhang19_sd6}  W2 absolute magnitude relations, we estimate this object to be at $60\pm15$ pc, equating to a tangential velocity of $103\pm26$ km/s that supports thick disk membership.

    \item $0627+0143$: A new discovery, we type this object as d/sdL8.  This object's J band is an exceptional match to the d/sdL8 standard and is blue compared to field L8 dwarfs (when normalized across the J band), but we note that the spectrum's $1.6-1.7$ $\mu$m and K band are slightly overluminous compared to the d/sdL8 standard. This may reflect a metallicity slightly closer to solar or less CIA H$_2$ absorption.

    \item $1004-1338$: A previously known photometric candidate from \citet{karpov25}, this object's spectrum shows strong FeH absorption at 1 $\mu$m. Compared to field M9 or L0 standards, the Y band is overluminous and the H and K bands are significantly suppressed. We type this object as sdM9.5. The object has a measured Gaia parallax (Gaia DR3 3765309184573478528; $\pi=12.035\pm0.399$ mas) that puts it at a distance of $83.09^{+2.85}_{-2.67}$ pc. The object's total proper motion, $\mu_\mathrm{tot} = 402.6\pm0.4$ mas/yr, and tangential velocity, $v_\mathrm{tan}=158.9\pm5.2$ km/s, strongly support thick disk or halo membership.  

    \item $1107+3517$: A new discovery, this object's spectrum has a low signal-to-noise ratio but the J band shape roughly resembles that of the sdL9 standard J1338-0229 and the object is blue compared to field L9 objects.  The object has a high total proper motion, $\mu_\mathrm{tot}=396.9\pm5.2$ mas/yr, consistent with other subdwarfs in our sample. We note the object does not have a measured parallax to estimate distance and tangential velocity. This object would benefit from additional observations at higher SNR to confirm our classification. We do not include this object in our color analysis in Section \ref{sec:polyfits}. 

    \item $1211-3059$: This recently discovered and spectroscopically SPHEREx-confirmed brown dwarf by \citet{CAR26}, our ground-based spectrum shows the object is a late T dwarf with suppressed K band flux from CIA H$_2$ absorption. We best fit the object using the d/sdT9 template. However, we note the H band is still blue compared to the d/sdT9 standard. The Y and J bands are also overluminous while the $1.55-1.65$ $\mu$m region and portions of the K band are fainter than in the d/sdT9 standard. We also compared the object to sdT7.5, the latest sd-class standard available, and found better K band agreement but worse fitting to the H band and CH$_4$ absorption features. Using T subdwarf spectral indices, this object is well separated from solar metallicity tracks and computed the object's metallicity indices as: $\zeta_{T,1}$=[Out of Range], $\zeta_{T,2}=1.38\pm0.21$, $\zeta_{T,3}=0.39\pm0.57$, and $\zeta_{T,4}=0.38\pm0.07$. This object is out of the $\zeta_{T,1}$ range because its [CH4-H] spectral index ($0.13\pm0.003$) is outside of the [$0.55-1.00$] range that the metallicity index was calibrated for. Other valid ranges for each of the metallicity indices can be found in Table 12 of \citet{burgasser25_sdT}. We exclude $\zeta_{T,3}$ due to large uncertainty and compute the uncertainty-weighted mean from $\zeta_{T,2,4}$, $\zeta_T = 0.48\pm0.07$. This combined index corresponds to [M/H]$=-0.63\pm0.31$ dex and is outside the range to calculate [Fe/H]. Based on the object's J and W2 magnitudes, we estimate its distance to be $29\pm6$ pc. Its kinematics ($\mu_\mathrm{tot}=243.1\pm54.7$ mas/yr; $v_\mathrm{tan}=33\pm10$ km/s) are not elevated compared to local field samples.

    \item 1215+4156: A known photometric candidate from \citet{sarro23}, we type this object as d/sdM8. This object shows classical subdwarf indicators such as strong FeH features and suppression of the H and K bands compared to M8 field standards. The object has a measured parallax (Gaia DR3 1536624163321018752, $\pi=20.803\pm0.519$ mas) that places it at a distance of $48.07^{+1.23}_{-1.17}$ pc. The object's kinematics ($\mu_\mathrm{tot}=180.0\pm0.5$ mas/yr, $v_\mathrm{tan}=41.0\pm1.0$ km/s) are slightly elevated compared to field objects but not as high as other subdwarfs in our sample. 

    \item $1253-2053$: A new discovery, the spectrum shows a flattened K band from CIA H$_2$ compared to field T4 standards and we best fit this object to the d/sdT4 standard. Aside from the suppressed K band, many features in the T4 and d/sdT4 standards fit this object equally well, and we type it as d/sd based on its spectral indices. Based on this object's spectral indices from \citet{burgasser25_sdT}, the object is below solar metallicity. The object's metallicity indices are: $\zeta_{T,1} = 0.82$. $\zeta_{T,2}=1.16$, $\zeta_{T,3}=0.53$, $\zeta_{T,4}=0.81$. The unweighted resulting characteristic index is $\zeta_T=0.83$, which corresponds to [M/H]$=-0.26$ dex and [Fe/H]$=-0.24$ dex. We estimate this object's distance to be $32\pm7$ pc based on its J and W2 magnitudes. The object's total proper motion, $\mu_\mathrm{tot}=283.2\pm12.8$ mas/yr, yields a tangential velocity of $45\pm10$ km/s, slightly elevated compared to field dwarfs. 

    \item $1330-1359$: Previously a brown dwarf photometric candidate from \citet{karpov25}, this object's spectrum is best matched by both the d/sdT5.5 and sdT5.5 templates, but low SNR prohibits further distinction. Poor detection quality in the K band (the median SNR from $2-2.5$ $\mu$m is 0.68) makes drawing conclusions difficult, but the K band appears to be suppressed to the degree of sdT5.5. We do not use this object in our color analysis. The object's J-W2 color (2.18$\pm$0.05 mag) is slightly bluer than the sdT selection criteria in \citet{burgasser25_sdT} (J$-$W2$\geq2.25$ mag) but its spectral indices suggest it is below solar metallicity. The measured metallicity indices are: $\zeta_{T,1}=$[Out Of Range], $\zeta_{T,2}=1.42\pm1.56$, $\zeta_{T,3}=0.44\pm1.15$, and $\zeta_{T,4}=0.39\pm0.11$. Only the fourth index yields a value with small enough uncertainty to consider. We cannot compute an uncertainty weighted average with only one index and continue using only $\zeta_{T,4}$. We estimate the object's metallicity as [M/H]$=-0.72\pm0.31$ dex but note a second spectrum with higher SNR is needed to confirm this result. With this metallicity estimate and the K band suppression level, we label this object as sdT5.5 over d/sdT5.5, but note that this object would greatly benefit from additional spectroscopic observations. Based on its J and W2 magnitudes, we estimate this object to be at $36\pm8$ pc, and its kinematics ($\mu_\mathrm{tot}=484.3\pm28.8$; $v_\mathrm{tan}=83\pm19$ km/s) support thick disk membership and a subdwarf classification.
    
    \item $1342+3746$: A new discovery, we type this object as d/sdT4. The spectrum shows suppressed H and K bands compared to field T4 dwarfs, but the object appears to have solar metallicity in half of the spectral index combinations from \citet{burgasser25_sdT}. After computing the metallicity indices, we find this object has [M/H]$=-0.14\pm0.30$ and [Fe/H]$=-0.13\pm0.14$ dex. We estimate this object's distance to be $36\pm8$ pc. This objects total proper motion ($\mu_\mathrm{tot}=163.6\pm2.4$ mas/yr) and tangential velocity ($v_\mathrm{tan}=28\pm6$ km/s) are lower than other subdwarfs in our sample.

    \item $1556+7343$: A photometric candidate from \citet{sarro23}, we type this object as a d/sdL0$\pm2$. While the object is best matched by the d/sdL0 standard through both Kirkpatrick and Cruz spectral typing methods, we note that the object's K band is unexpectedly bright and assign it an uncertainty of 2 spectral types. The object has a measured parallax of $\pi=20.424\pm0.392$ ($d=48.96^{+0.96}_{-0.92}$ pc; \citealt{gaiadr3}) and its total proper motion and tangential velocity are $\mu_{\mathrm{tot}}=207.6\pm0.5$ mas/yr and $48.2\pm0.9$ km/s, respectively.   
    
    \item $1608-1346$: Discovered in \citet{reyle18_ucd} and phototyped as M7, this object's spectrum shows deeper FeH and VO features, a bluer J band, and suppressed H and K bands compared to the M7 standard. The FeH and VO band depths are best matched by the d/sdM7.0 standard, but the H and K bands are closest matched to the sdM7.0 standard. The object has a measured distance of $88.83^{+2.28}_{-2.17}$ pc (Gaia DR3 4341530380781180800, $\pi=11.258\pm0.282$ mas) and kinematics ($\mu_\mathrm{tot}=280.8\pm0.2$ mas/yr, $v_{\mathrm{tan}}=118.4\pm3.0$ km/s) that support thick disk or halo membership. The FeH and VO spectral features along with the object's likely thick disk membership support a subdwarf classification and we type this object as sdM7.

    \item $1608-3604$: Discovered by \citet{Kirkpatrick2024} and phototyped as T7.5, this spectrum's K band flux is suppressed and best matched by sdT7 standard. Spectral indices suggest the object has solar metallicity only in H$_2$O-H vs H$_2$O-J and is subsolar in all other combinations. We measure the four metallicity indices and find: $\zeta_{T,1}=$[Out Of Range], $\zeta_{T,2}=0.99\pm0.13$, $\zeta_{T,3}=0.72\pm0.66$, $\zeta_{T,4}=0.63\pm0.10$. Using the second and fourth indices, we compute the uncertainty-weighted mean index $\zeta_T=0.77\pm0.08$, corresponding to [M/H]$=-0.34\pm0.31$ and [Fe/H]$=-0.31\pm0.15$ dex, consistent with a subdwarf classification. Based on the object's J and W2 magnitudes, we estimate its distance to be $32\pm7$ pc, which gives this object a tangential velocity of $23\pm6$ km/s ($\mu_\mathrm{tot}=149.2\pm26.2$ mas/yr).
    
    \item $1638-0742$: A new discovery, we best fit this object to the d/sdT7.5 standard based on suppressed K band flux from enhanced CIA H$_2$ absorption. The object appears to have subsolar metallicity in most T subdwarf spectral index combinations aside from H$_2$O-H vs H$_2$O-J, where it is borderline solar. We compute the metallicity indices for this object to be  $\zeta_{T,1}=1.28\pm0.27$, $\zeta_{T,2}=0.91\pm0.19$, $\zeta_{T,3}=0.59\pm0.44$, $\zeta_{T,4}=0.52\pm0.10$, with an uncertainty-weighted mean of $\zeta_T=0.66\pm0.08$. These metallicity indices correspond to [M/H]$=-0.45\pm0.30$ and [Fe/H]$=-0.42\pm0.15$ dex. We estimate this object to be at a distance of $41\pm9$ pc. Its kinematics ($\mu_\mathrm{tot}=641.3\pm81.4$ mas/yr, $v_\mathrm{tan}=125\pm32$ km/s) support thick disk or halo membership.

    \item $1810-0657$A \& $1810-0657$B: This pair of objects is a new discovery of a comoving system where both components were spectroscopically observed. The primary, $1810-0657$A, also known as 2MASS J$18100903-0658009$, and secondary, $1810-0657$B, have a separation of 26\arcsec. The spectra were best matched by subdwarf templates sdM5 ($1810-0657$A) and d/sdM8 ($1810-0657$B). The primary has a Gaia parallax (Gaia DR3 4171102848680590080, $\pi=9.832\pm0.050$ mas) that places it at a distance of $101.71^{+0.52}_{-0.51}$ pc. While the secondary, $1810-0657$B does not have a Gaia parallax, the pair was determined to be comoving based on common proper motions (A: $\mu_\alpha^*=-307.158\pm0.059$ mas/yr, $\mu_\delta=-73.947\pm0.043$ mas/yr \citealt{gaiadr3}, B: $\mu_\alpha^*=-293.6\pm4.4$ mas/yr, $\mu_\delta=-62.8\pm4.4$ mas/yr \citealt{chambers_ps1, Schneider26}) and a photometric distance estimate for the secondary placed it at a similar distance to $1810-0657$A.  At a distance of $101.71$ pc, the system's angular separation of 26\arcsec translates to a physical separation of $2644\pm13$ AU. While wider very low mass comoving systems have been discovered \citep{rothermich24}, few exhibit subdwarf features as seen in this system, making $1810-0657$AB an important system to trace comoving (and likely co-evolutionary based on both components' subdwarf nature) system evolution. Kinematically, the system is moving quickly ($\mu_\mathrm{tot}=300.3\pm4.4$ mas/yr, $v_\mathrm{tan}=144.8\pm2.3$ km/s) and may have Galactic thick disk or halo origins that could be determined through radial velocity measurements. 

    \item $1931-0143$: A photometric candidate from \citet{karpov25}, we best fit this object's spectrum using the d/sdL8 standard. This object's spectrum shows enhanced FeH absorption in the J band while the H and K bands are significantly suppressed compared to field L8 dwarfs.  

    \item $1956+5922$: This object is a new discovery that shows signs of late-M to early-L type subdwarf signatures (deeper FeH and weaker VO absorption features compared to field objects) and we type it as d/sdL0, but the spectrum is not particularly well matched by any single d/sd or sd template near the M-L transition. While the J and H bands are best matched by the d/sdL0 standard, the K band is overluminous and has an unusual slope for early L dwarfs; we assign this object a spectral uncertainty of d/sdL0$\pm$2. Distance estimations for this object using \citet{gonzales18} and \citet{zhang19_sd6} J,H,K,W1, and W2 absolute magnitude relations do not converge. Based on its non-detection in Gaia, it is likely this object is beyond 100 pc. The object's proper motion ($\mu_\mathrm{tot}=264.8\pm3.3$ mas/yr) would thus be in line with a tangential velocity upwards of 125 km/s and thick disk or halo membership, but we cannot compute a reliable distance estimate for the system and follow-up studies to measure its parallax are necessary to confirm its kinematics.

    \item $2251-4607$ (hereafter CW2251, short for CWISE J$225146.07-460704.9$): A new discovery, this object's spectrum shows a very deep FeH absorption feature at 1 $\mu$m, a steep drop between the J and H bands, and a flat K band with few spectral features. The FeH feature depth plus remainder of the J band is similar to the extreme L7 subdwarf 2MASS J$05325346+8246465$ (hereafter 2M0532; \citealt{burgasser03,zhang17_sd2,burgasser25_sdT}).\footnote{Note that 2M0532 was reclassified as esdL8 in \citet{burgasser25_sdT}, but commentary in that work established that the spectral type is uncertain as few other comparisons for objects between esdL7 to esdT0 exist.} In Figure \ref{fig:2251}, we show CW2251 compared to a field (2MASSI J$0103320+193536$, hereafter 2M0103; \citealt{kirkpatrick00}), dwarf/subdwarf (2MASS J11582077+0435014, hereafter 2M1158; \citealt{kirkpatrick10}), and extreme subdwarf L7 (2M0532) standard, all normalized over $1.25-1.3$ $\mu$m. While the J band, particularly the dip and rise from $1.2 - 1.35$ $\mu$m, from 2M0532 matches CW2251 well, the H and K band for CW2251 are suppressed even in comparison to the esdL7 template. The J band features of later spectral type standards (esdT0) are similar to those of 2M0532 and CW2251, but the H and K band shapes do not match.  

    Using the Monte Carlo sampling code \texttt{ucdmcmc} \citep{ucdmcmc}, we fit this object's spectrum to the SAND \citep{sand} and LOWZ \citep{meisner18} model grids. Fitting details resulting parameter space corner plots are shown in Appendix \ref{app:cw2251}. The best fitting model for CW2251 was the SAND model grid with the following parameters and uncertainties reflecting the $16\%-84\%$ region of the marginalized parameter space:  T$_\mathrm{eff} = 1688^{+102}_{-147}$ K, $\log$ g$=5.59^{+0.29}_{-0.31}$ dex (cgs), [M/H] $=-1.65^{+0.21}_{-0.17}$ dex, [$\alpha$/H] $= +0.29^{+0.05}_{-0.10}$ dex, $d = 114^{+45}_{-20}$ pc, and $v_\mathrm{tan}=559^{+223}_{-93}$ km/s. 
    
    CW2251's distance was estimated by scaling the models' surface to CW2251's observed H and K band magnitudes assuming a radius of R$=0.80$ R$_J$. The tangential velocity was calculated using the measured total proper motion ($\mu_\mathrm{tot}=1033.5\pm8.1$ mas/yr, computed from NSC) and the marginalized distance estimate. Based on CW2251's temperature, absolute magnitude relations from \citet{gonzales18} and \citet{zhang19_sd6} suggest its spectral type is likely closer to L6 or perhaps even earlier. An earlier spectral type is supported by partial fits to the esdL3 standard within \texttt{SPLAT}, but discrepancies like the 1.4 $\mu$m H$_2$O band and the optical portions of the Y band better support a mid- to late-L classification. As such, we type this object as esdL5$\pm2$ with the uncertainty driven by the lack of comparison templates for extreme mid-L subdwarfs.

    Assuming the object's distance and tangential velocities are as estimated, we compute Galactocentric UVW velocities assuming radial velocities from $-300$ to $300$ km/s in steps of 50 km/s to determine if this object likely originated in the Milky Way's thin disk, thick disk, or halo. We show the resulting kinematics on a Toomre diagram in Figure \ref{fig:2251}, where within the solid line lies the thin disk, within the dotted line lies the thick disk, and objects beyond both are halo members. CW2251 is well separated from the thick disk and is a halo member regardless of the chosen radial velocity given its proper motion and estimated distance. Estimates of the local escape velocity for the Milky Way are varied and depend strongly on underlying assumptions (i.e. $521^{+46}_{-30}$ km/s, \citealt{Williams17}; $580\pm63$ km/s, \citealt{Monari18}; $497\pm8$ km/s, \citealt{Koppelman21}; $539^{+69}_{-34}$ km/s, \citealt{Roche24}), but generally agree on a value between $500-600$ km/s. CW2251's total velocity only approaches the Milky Way escape velocity if the radial velocity reaches the 300 km/s regime, which is unlikely. As such, we conclude the object is most likely of halo origins and still Galactically bound. CW2251's estimated metallicity and $\alpha$-enrichment are comparable to the Sequoia structure in the Milky Way's halo ($-2\leq\text{[Fe/H]}\leq-1.5$ dex, $+0.15\leq\text{[Mg/Fe]}\leq+0.3$ dex, \citealt{koppelman19_seq}). Measuring CW2251's radial velocity and obtaining its full 3D kinematics and Galactic orbit may trace its origin back to Sequoia or another halo structure.

    \begin{figure}[h!]
    \centering
        \includegraphics[width=\columnwidth]{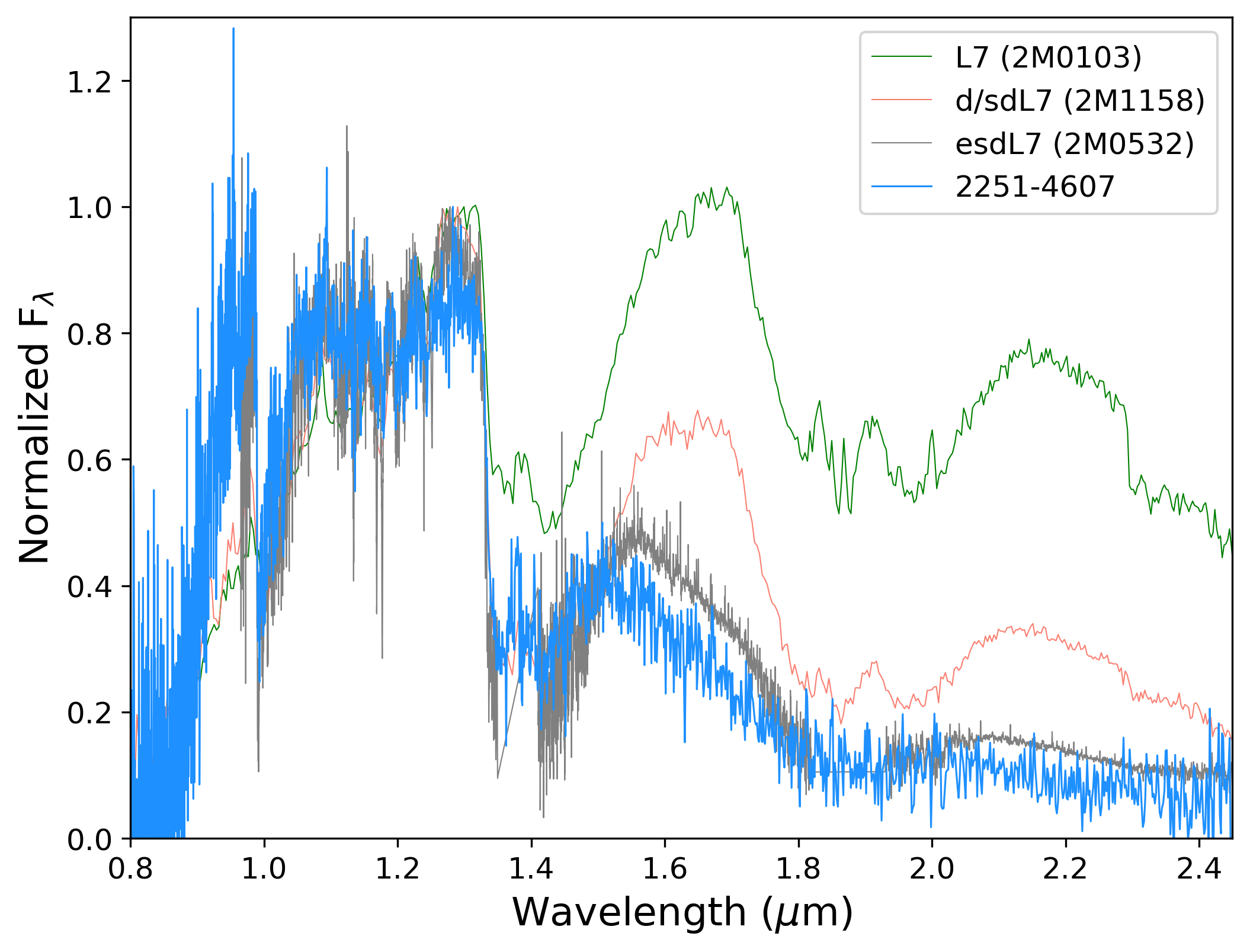}
        \includegraphics[width=\columnwidth]{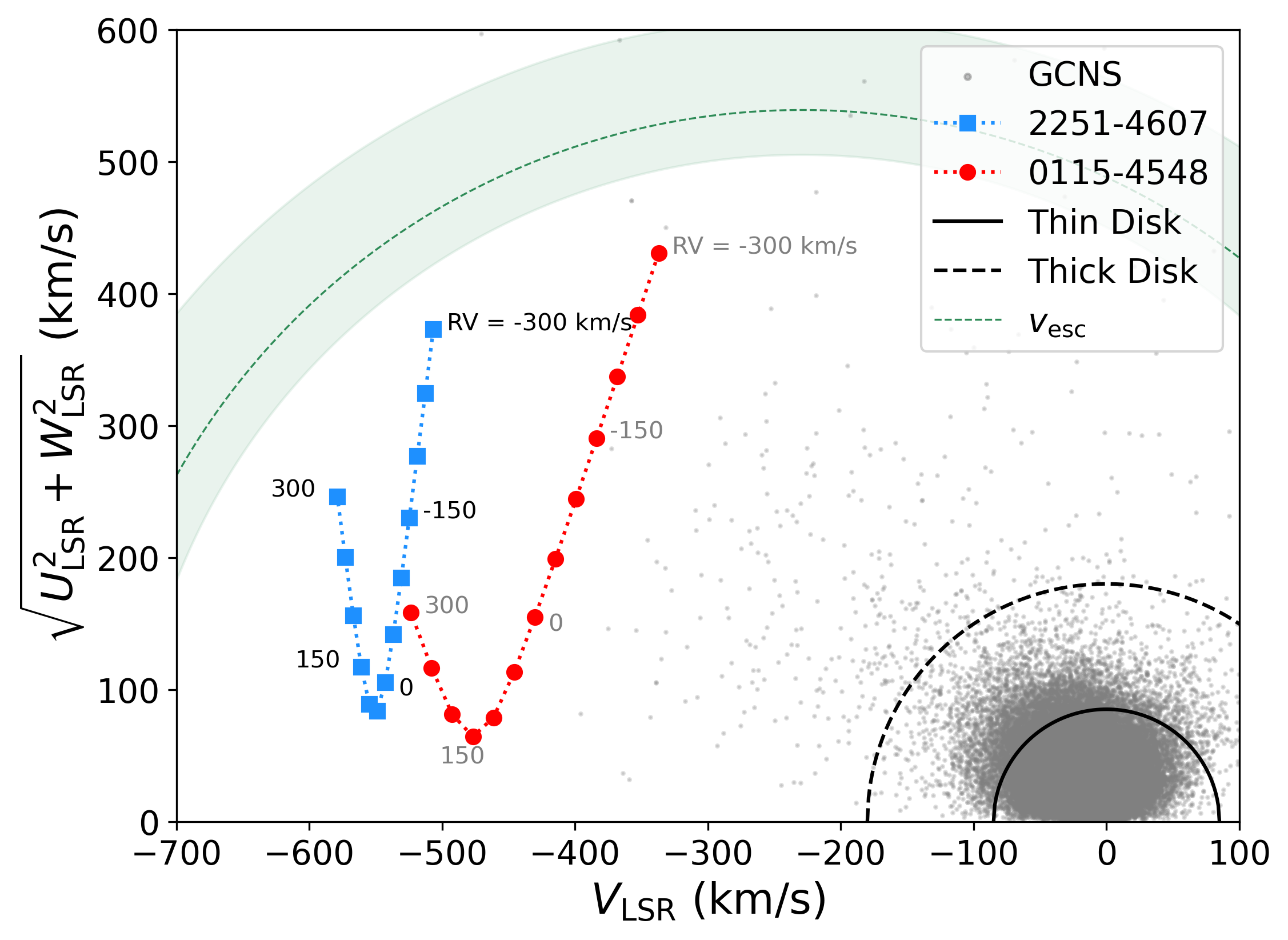}
        \caption{Upper panel: Spectral comparisons of $2251-4607$ (CW2251, shown in blue) to different metallicity L7 dwarfs. Compared to field (green) and dwarf/subdwarf (red) L7 standards, CW2251's H and K bands are completely suppressed and the FeH absorption feature at $1$ $\mu$m is incomparable. Compared to the extreme subdwarf L7 standard (gray), CW2251 J band is similar but there is extra suppression in the H and K bands. CW2251's model-based metallicity ([M/H]$=-1.65$ dex) is indeed lower than the esdL7 standard's ([M/H]$=-1.53$, \citealt{burgasser25_sdT}). Lower panel: Assuming a distance of 114 pc, we show CW2251's UVW position in blue on a Toomre diagram for a range of radial velocities based on its proper motions and estimated distance. In all cases, CW2251 is an extreme member of the Galactic halo and a strong outlier compared to GCNS comparison objects, Gaia objects within 100 pc, shown as gray points. $0115-4548$, an sdL3 also with an exceptionally high tangential velocity, is shown with red circles. Like CW2251, at all radial velocities, $0115-4548$ likely has halo origins. The local Galactic escape velocity ($v_\mathrm{esc}=539^{+69}_{-34}$ km/s, \citealt{Roche24}) is shown with the green dotted line and shaded region corrected to the local standard of rest (LSR).}
        \label{fig:2251}
    \end{figure}

    \item $2331-0504$: A previously known photometric candidate from \citet{sarro23}, we best match this object to the d/sdM8 standard. The spectrum shows suppressed H and K band flux compared to M8 field objects. Its Gaia-measured parallax (Gaia DR3 2633043792600560000, $\pi=15.729\pm0.447$) puts it at a distance of $63.58^{+1.86}_{-1.76}$ pc, which gives it a very high tangential velocity ($\mu_\mathrm{tot}=618.4\pm0.6$ mas/yr, $v_\mathrm{tan}=186.5\pm5.2$ km/s).

\end{enumerate}
\begin{deluxetable*}{c c c c c c c c c c c c c c} 
    \tabletypesize{\footnotesize}
    \tablecolumns{14} 
    \label{tab:subdwarfs}
    \tablecaption{Subdwarfs discussed individually in Section \ref{sec:subdwarfcomments}}
        \tablehead{
        \colhead{Shortname} & \colhead{Spectral Type} & \colhead{Distance} &\colhead{Method\tablenotemark{a}} & \colhead{$\mu_\mathrm{tot}$} & \colhead{$v_\mathrm{tan}$} & \colhead{$\zeta_{T,1}$} & \colhead{$\zeta_{T,2}$} & \colhead{$\zeta_{T,3}$} & \colhead{$\zeta_{T,4}$} &  \colhead{$\zeta_{T}$} & \colhead{[M/H]} & \colhead{[Fe/H]} \\
        \colhead{} & \colhead{} & \colhead{(pc)} &\colhead{} & \colhead{(mas/yr)} & \colhead{(km/s)} & \colhead{} & \colhead{} & \colhead{} & \colhead{} &  \colhead{} & \colhead{(dex)} & \colhead{(dex)}}
    \startdata
    $0034-2632$	 & d/sdM$8\pm1$  &	$91.80^{+18.04}_{-12.95}$ &	Plx &	$135.6\pm1.9$ &	$62\pm10$	 &\dots &	\dots &	\dots &	\dots &	\dots &	\dots &	\dots \\
    $0115-4548$	 & sdL$3\pm1$    &	$109.16^{+8.91}_{-9.15}$ &	ucdmcmc&	$983.7\pm3.0$&	$508\pm43$ &	\dots &	\dots &	\dots &	\dots &	\dots &	$-0.74^{+0.18}_{-0.16}$ &	\dots \\
    $0117+7647$	 & d/sdL$8\pm1$  &	\dots &	\dots &	$492.8\pm7.0$ &	\dots &	\dots &	\dots &	\dots &	\dots &	\dots &	\dots &	\dots \\
    $0119-4937$	 & sdT$7\pm1$    &	$24\pm5$ &	W2 &	$793.7\pm30.2$ &	$90\pm19$ &	\dots &	$0.93\pm0.15$ &	$0.51\pm0.68$ &	$0.44\pm0.07$ &	$0.54\pm0.06$ &	$-0.57\pm0.30$ &	\dots \\
    $0144+3802$	 & d/sdL$8\pm1$  &	\dots &	\dots &	$282.3\pm2.3$ &	\dots &	\dots &	\dots &	\dots &	\dots &	\dots &	\dots &	\dots \\
    $0621+2200$	 & d/sdL$1\pm2$  &	$60\pm15$ &	W2 &	$362.2\pm5.9$ &	$103\pm26$ &	\dots &	\dots &	\dots &	\dots &	\dots &	\dots &	\dots \\
    $0627+0143$	 & d/sdL$8\pm1$  &	\dots &	\dots &	$262.2\pm7.3$ &	\dots &	\dots &	\dots &	\dots &	\dots &	\dots &	\dots &	\dots \\
    $1004-1338$	 & sdM$9.5\pm1$  &	$83.09^{+2.85}_{-2.67}$ &	Plx &	$402.6\pm0.4$ &	$158.9\pm5.2$ &	\dots &	\dots &	\dots &	\dots &	\dots &	\dots &	\dots \\
    $1107+3517$	 & sdL$9\pm2$    &	\dots &	\dots &	$396.9\pm5.2$ &	\dots &	\dots &	\dots &	\dots &	\dots &	\dots &	\dots &	\dots \\
    $1211-3059$	 & d/sdT$9\pm2$  &	$29\pm6$ &	W2 &	$243.1\pm54.7$ &	$33\pm10$ &	\dots &	$1.38\pm0.21$ &	$0.39\pm0.57$ &	$0.38\pm0.07$ &	$0.48\pm0.07$ &	$-0.63\pm0.31$ &	\dots \\
    $1215+4156$	 & d/sdM$8\pm1$  &	$48.07^{+1.23}_{-1.17}$ &	Plx &	$180.0\pm0.5$ &	$41.0\pm1.0$ &	\dots &	\dots &	\dots &	\dots &	\dots &	\dots &	\dots \\
    $1253-2053$	 & d/sdT$4\pm1$  &	$32\pm7$ &	W2 &	$283.2\pm12.8$ &	$45\pm10$ &	$0.82$ &	$1.16$ &	$0.53$ &	$0.81$ &	$0.83$ &	$-0.26$ &	$-0.24$ \\
    $1330-1359$	 & sdT$5.5\pm1$  &	$36\pm8$ &	W2 &	$484.3\pm28.8$ &	$83\pm19$ &	\dots &	\dots &	\dots &	$0.39\pm0.11$ &	$0.39\pm0.11$ &	$-0.72\pm0.31$ &	\dots \\
    $1342+3746$	 & d/sdT$4\pm2$  &	$36\pm8$ &	W2 &	$163.6\pm2.4$ &	$28\pm6$	&	$1.08\pm0.17$&	$1.01\pm0.12$&	$0.91\pm0.69$&	$0.84\pm0.12$&	$0.96\pm0.08$&$-0.14\pm0.30 $&	$-0.13\pm0.14 $\\
    $1556+7343$	 & d/sdL$0\pm2$  &	$48.96^{+0.96}_{-0.92}$ &	Plx &	$207.6\pm0.5$ &	$48.2\pm0.9$ &	\dots &	\dots &	\dots &	\dots &	\dots &	\dots &	\dots \\
    $1608-1346$	 & sdM$7\pm2$    &	$88.83^{+2.28}_{-2.17}$ &	Plx &	$280.8\pm0.2$ &	$118.4\pm3.0$ &	\dots &	\dots &	\dots &	\dots &	\dots &	\dots &	\dots \\
    $1608-3604$	 & sdT$7\pm2$    &	$32\pm7$ &	W2 &	$149.2\pm26.2$ &	$23\pm6$ &	\dots &	$0.99\pm0.13$ &	$0.72\pm0.66$ & $0.63\pm0.10$	 & $0.77\pm0.08$ & $-0.34\pm0.31$ &	$-0.31\pm0.15$ \\
    $1638-0742$	 & d/sdT$7.5\pm1$&	$41\pm9$ &	W2 &	$641.3\pm81.4$ &	$125\pm32$ & $1.28\pm0.27$ & $0.91\pm0.19 $& $0.59\pm0.44$ & $0.52\pm0.10$ & $0.66\pm0.08$ & $-0.45\pm0.30$ & $-0.42\pm0.15$ \\
    $1810-0657$A & sdM$5\pm1$    &	$101.71^{+0.52}_{-0.51}$ &	Plx &	$315.9\pm0.06$ & $152.3\pm0.8$ & \dots & \dots & \dots & \dots & \dots & \dots & \dots \\
    $1810-0657$B & d/sdM$8\pm1$  &	$101.71^{+0.52}_{-0.51}$ &	Comoving & $300.3\pm4.4$ & $144.8\pm2.3$ &	\dots &	\dots &	\dots &	\dots &	\dots &	\dots &	\dots \\
    $1931-0143$	 & d/sdL$8\pm1$  &	\dots &	\dots &	$331.5\pm5.8$ & \dots & \dots &	\dots &	\dots &	\dots &	\dots &	\dots &	\dots \\
    $1956+5922$	 & d/sdL$0\pm2$  &	\dots &	\dots &	$264.8\pm3.3$ & \dots & \dots &	\dots &	\dots &	\dots &	\dots &	\dots &	\dots \\
    $2251-4607$	 & esdL$5\pm2$   &	$114^{+45}_{-20}$ &	ucdmcmc &	$1033.5\pm8.1$ &	$559^{+223}_{-93}$ &	\dots &	\dots &	\dots &	\dots &	\dots &	$-1.65^{+0.21}_{-0.17}$ &	\dots \\
    $2331-0504$	 & d/sdM$8\pm1$  &	$63.58^{+1.86}_{-1.76}$ & Plx &	$618.4\pm0.6$ &	$186.5\pm5.2$ &	\dots &	\dots &	\dots & \dots &	\dots &	\dots &	\dots
    \enddata
    \tablenotetext{a}{Distances are determined by parallax (Plx), comoving with an object (Comoving), or by photometric relationships (W2). For photometric relationships, we use J and W2 absolute magnitude relations from \citet{gonzales18} and \citet{zhang19_sd6} for early L subdwarfs and \citet{burgasser25_sdT} for T subdwarfs.}
    \tablecomments{See \citet{burgasser25_sdT} and the introduction of Section \ref{sec:subdwarfcomments} for a summary of the T subdwarf metallicity indices $\zeta_{T,1-4}$ shown above.}
\end{deluxetable*}

\subsubsection{Potential Spectral Binaries}\label{sec:binarycomments}
Five objects in our sample show spectral signatures that they may in fact be blended spectral light binaries.  \citet{BG14_binary} discusses signatures and diagnostic tools for blended L+T binaries for combinations of M7-L7 with T1-T8. To briefly summarize, blended spectral L+T binaries show primarily L dwarf features (since the L dwarf component has higher absolute flux contributions than the T dwarf component) but the emergence of methane features in the T dwarf spectrum leads to additional flux followed by a  dip at $1.63$ $\mu$m and at $2.2$ $\mu$m. \citet{BG14_binary} uses 12 diagnostic combinations of spectral indices and spectral type to identify blended binary candidates compared to normal field objects. In this scheme, an object is compared to select regions of each of the 12 diagnostic parameter spaces (i.e. spectral type vs the CH4-H spectral index) where known spectral binaries appear. Objects within the 4-8 selection regions are classified as WEAK binary candidates whereas objects falling in more than 8 regions are STRONG candidates. Index-based selection of STRONG candidates is expected to be quite reliable while WEAK candidates can sometimes be single, blue outlier early L dwarfs. 

The classification methods in \citet{bg18_binary} are specific to primaries from M7-L7 and secondaries from T1-T8. For possible binaries with later type primaries, we refer to spectral indices and metrics presented in \citet{burgasser10_binary}. The selection methods in \citet{burgasser10_binary} are similar to those in \citet{bg18_binary}, but only use 6 binary selection index combinations and STRONG candidates satisfied $3+$ criteria while WEAK candidates satisfied 2.  

\begin{figure*}
\includegraphics[width=\textwidth]{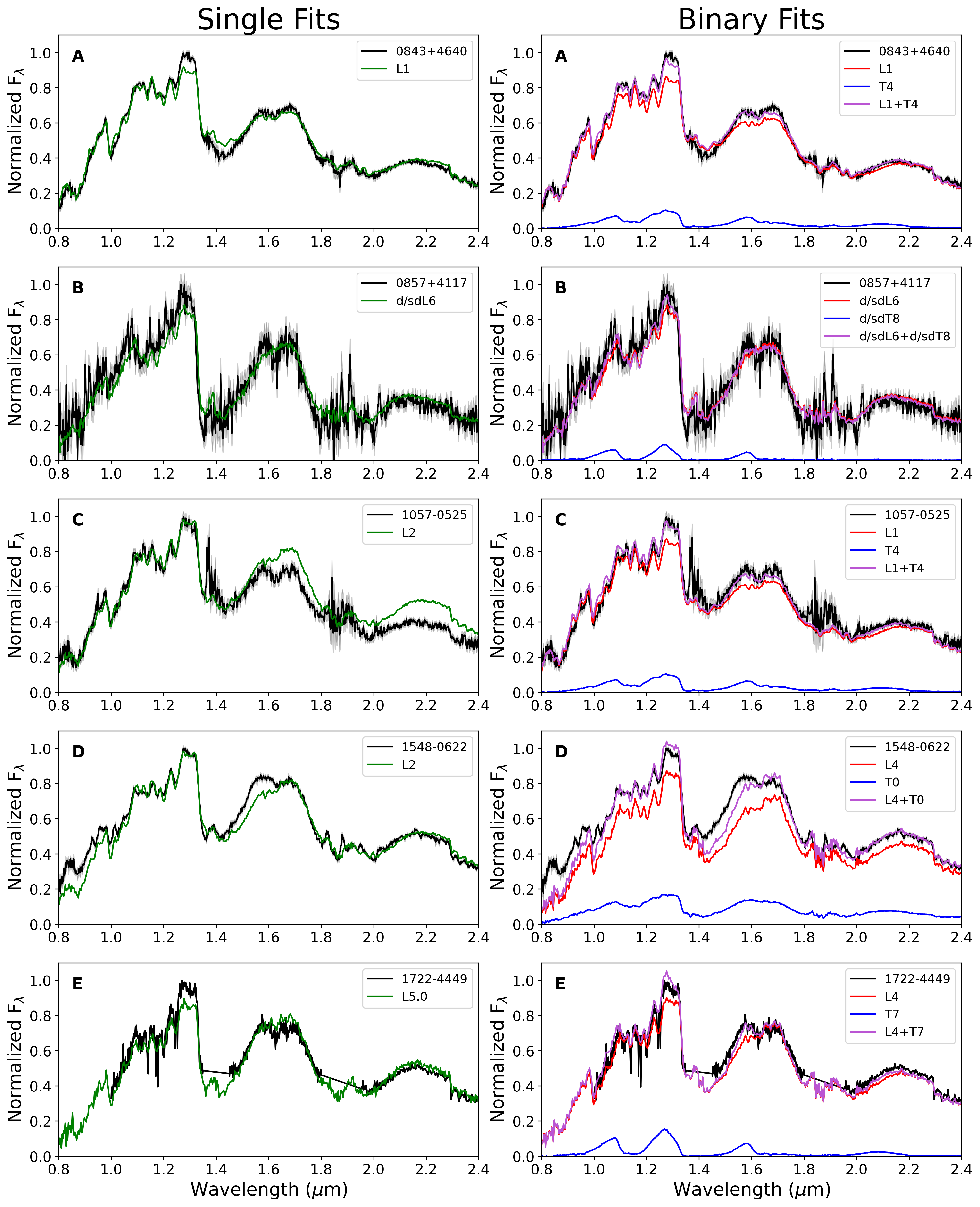}
    \caption{Single and binary fits for the five objects that show potential signatures of being spectral binaries. In the left panels, each object is shown with its best single object template and in the right panels against two scaled templates added together as a binary template. Each object is individually discussed in Section \ref{sec:binarycomments} and panel lettering A-E follows from the individual discussions.}
    \label{fig:binaries}
\end{figure*}

For each potential binary, we evaluated binary spectral indices and fit the spectrum to both single object and combined binary templates. Binary templates were constructed using absolute fluxes that were then scaled to fit the spectrum to retain appropriate flux contributions from both components. Each system is described below and both single and binary fits are shown in Figure \ref{fig:binaries}. 
\begin{enumerate}
    \item $0843+4640$: A new discovery, this object shows a minor $1.63$ $\mu$m dip but lacks a second bump at $\sim2.2$ $\mu$m. We compute spectral indices from \citet{BG14_binary} and this object is a WEAK (6) binary candidate. The object's best fitting single object template was between L1 and L2. Blue early L dwarfs are known spectral binary contaminants and can reproduce many of the spectral index diagnostics. However, compared to median 2MASS colors from \citet{faherty16}, this object is not a blue outlier for early L dwarfs.  The best fitting binary template is L1$+$T4 as shown in Figure \ref{fig:binaries} Panel A. 
    
    \item $0857+4117$: A previously known photometric candidate from \citet{karpov25}, we flagged this object as potentially binary due to a clear dip at $1.63$ $\mu$m. The object was originally fit by a single d/sdL6 standard fitting only the $0.9-1.3$ $\mu$m region, but classification by spectral indices suggested T0 instead. Using the \citet{BG14_binary} indices, the object is a WEAK (4) binary candidate. We fit the spectrum using a combined d/sdL6+d/sdT8 template. This combination better reproduces the observed spectrum's subdwarf-like J band but also the $1.63$ $\mu$m feature and K band shape. The object is shown in Figure \ref{fig:binaries} Panel B.

    \item $1057-0525$: A new discovery, this object's spectrum shows spectral binary characteristic signatures at $1.63$ and $2.2$ $\mu$m. The best single object fit is L2, and while the object is blue compared to the L2 standard, it is not an outlier from \citet{faherty16} 2MASS median colors. We best fit this object with an L1+T4 binary template, as shown in Figure \ref{fig:binaries} Panel C.

    \item \textbf{$1548-0622$:} This object was first discovered by AllWISE proper motion in \citet{Kirkpatrick16} as WISEA J$154840.52-062215.3$ (also known as 2MASS J$1584068-0622141$). The object was also detected by Gaia as Gaia DR3 4397352242526760704 at a distance of $41.04^{+2.11}_{-1.92}$ pc. From absolute magnitude-spectral type relations in \citet{filippazzo15}, both this object's absolute J and W2 magnitudes correspond to a spectral type of ~L1. Compared to the L1 standard, this object appears red. The best fitting single standard is L2, but there is substantial additional flux in the Y band from $0.8-0.9$ $\mu$m immediately before the H$_2$O feature. In the H band, the object has excess flux in the FeH absorption region from $1.5-1.625$ $\mu$m. No J band features suggest this object is FeH poor. Instead, the excess flux followed by a small dip before matching the L2 standard again, suggests this object may be a spectral binary. We measure the binary score indices and find this object is a STRONG binary candidate (8 positive indicators). We then attempted to fit binary templates to the object's spectrum following flux normalization procedures described in \citet{burgasser10_binary}. The combination that best minimized the $\chi^2$ fitting statistic was L1$\beta+$L5, but this combination fails to reproduce the enhanced $0.8-0.9$, $1.5-1.626$, and $2.2$ $\mu$m flux. It is extremely unlikely if not impossible to form a binary system with both an intermediate and field gravity component; while the STRONG binary index indicator is fairly reliable for selecting spectral binaries, cases with young spectral binaries are known to have degeneracies \citep{bg18_binary}. It is possible that this system is instead a young early-L dwarf blended with a young T dwarf, but few young T dwarfs are known and more are necessary to properly understand spectrally blended young L$+$T binaries. 

    \item $1722-4449$: This object was first discovered in \citet{Kirkpatrick2024} and has a Gaia parallax of $\pi=36.133\pm1.291$ mas (Gaia DR3 5952826016600852352, $27.68^{+1.03}_{-0.95}$ pc). As a single object, we best fit the spectrum to an L5 standard, but this object's spectrum shows a clear bump at $1.63$ $\mu$m. Binary spectral indices score this object as a STRONG (8) binary candidate. We then best fit this to a combined binary template of L4$+$T7, shown in Panel E of Figure \ref{fig:binaries}. 
    
\end{enumerate}

\subsubsection{Confirmations of previous observations}\label{sec:reconfirms}
Three of the objects in our sample are re-observations of objects with previously published spectroscopy and spectral types. In each cases, the new spectrum obtained agree with previous observations and supports the published spectral types.  
\begin{enumerate}
    \item $0723-3309$: A peculiar, slightly red L5 from \citet{Schneider17} was re-observed on 2019 March 15 with IRTF/SpeX. The new observations are in good agreement with earlier commentary. The spectrum shows signs of youth consistent with a low gravity object between L4 and L6 (between our low gravity templates). Compared to field L5 dwarfs, gravity-senstive indices give this object a VL-G score (2 - 2 0). The object is detected by Gaia as Gaia DR3 5592471388502461184 ($\pi=30.835\pm1.969$ mas, $d=32.43^{+2.21}_{-1.95}$ pc). Updated proper motion information combined with BANYAN~$\Sigma$ gives this object a 99.7\% chance to be in a YMG, split between CARN (90\%) and CRIUS209(9\%). Assuming CARN membership\footnote{The Carina-Near (CARN) moving group only has an age estimate of $\sim200$ Myr \citep{zuckerman06_carn}. We apply a 20\% error to the age distribution in our mass calculation such that the distribution becomes $200\pm40$ Myr.} and a temperature of $1400\pm200$ K, we estimate this object's mass to be $27^{+8}_{-9}$ M$_{\rm Jup}$ ($0.026^{+0.008}_{-0.009}$ M$_\odot$). This object is similar to 1734-4813, discussed below.

    \item $0826-6012$: This object was observed and published in \citet{Schneider17} as an L8 that did not show significant reddening. The object was re-observed on 2018 April 02 with CTIO/ARCoIRIS and the new spectrum agrees with the 2016 L8 classification. Updated proper motions and BANYAN~$\Sigma$ give this object only an 8\% chance of being associated with a YMG, suggesting this object is a field object. 

     \item $1734-4813$: Discovered by \citet{Schneider17}, this object was originally classified as L5 red and potentially young. This object was re-observed on 2020 February 13 with Magellan/FIRE, shows clear signs of youth in the H band, and is between available L4$\gamma$ and L6$\gamma$ low-gravity templates. Compared to L5 dwarfs, the gravity scores for the object are (0 - 1 1), consistent with INT-G classification. \citet{kirkpatrick21} computed a parallax for this object ($\pi=37.9\pm2.9$ mas) that puts it at $26.39^{+2.19}_{-1.88}$ pc. BANYAN~$\Sigma$ gives this object a 96\% cumulative probability of YMG membership, split between Melange-5 (MEL5, $210\pm27$ Myr; \citealt{thao24_mel5}) (79\%) and VCAN (11\%). Assuming MEL5 membership, and a temperature of $1400\pm200$ K (as a young L5), this object would have a mass of $28^{+8}_{-9}$ M$_{\rm Jup}$ ($0.027^{+0.008}_{-0.009}$ M$_\odot$). We estimate this object's distance to be $26\pm8$ pc.

\end{enumerate}

While reclassifying $0723-3309$ and $1734-4813$ as young L5s may be appropriate, without spectral L5$\gamma$ or L5$\beta$ standards we type these objects as L$4\gamma\pm2$ to remain consistent with our spectral typing practices in this work. For the mass estimates above, we assume spectral types from  \citet{Schneider17} of L$5\pm1$. Additional low gravity templates are necessary to better match these objects' spectra and confidently update the classifications from \citet{Schneider17}.

\subsection{Objects in Gaia DR3}
We cross-matched our sample with Gaia DR3 by propagating their CatWISE2020 positions and proper motions (see Table \ref{tab:catalog}) to epoch 2016.0 and queried in a $2\farcs5$ radius. Of the 200 objects in our sample, 66 returned matches, 56 of which had parallaxes. An additional four objects ($0809+7417$B, $1810-0657$AB, and $2052+0538$) are associated with Gaia sources through common motion and are included in Table \ref{tab:catalog} but without photometry as the object itself is too faint for Gaia.

\begin{figure}
    \centering
    \includegraphics[width=\columnwidth]{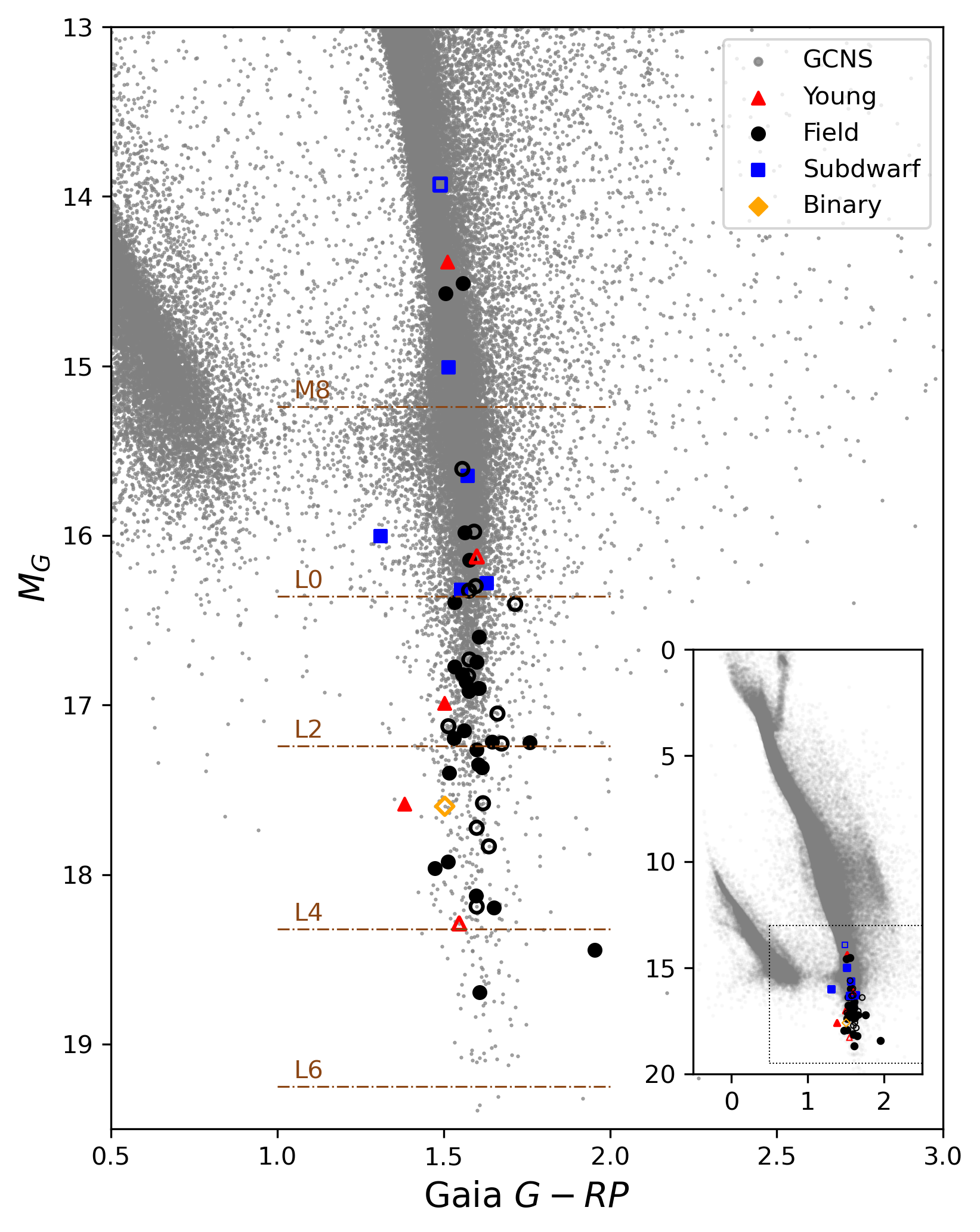}
    \caption{Objects with Gaia DR3 parallaxes and photometry shown on an absolute G vs G$-$RP color-magnitude diagram against the Gaia Catalog of Nearby Stars (gray points). The main panel shows the bottom of the main sequence while the pop-out in the lower right shows the entire Gaia color-magnitude diagram. Objects are color coded such that red triangles are young, blue squares are subdwarfs, black circles are field objects, and orange diamonds are blended spectral binaries; closed symbols denote the object is a new discovery whereas open symbols mean the object was previously discovered and its spectrum is presented in this work. Median absolute G magnitude lines from \citet{smart19_gaia2} are shown in brown for M8$-$L6 spectral types.}
    \label{fig:gaiacmd}
\end{figure}

In Figure \ref{fig:gaiacmd}, we compute absolute G magnitudes for the objects with Gaia parallaxes and show their position on an absolute color magnitude diagram with median absolute G magnitude lines for spectral types L0 - L6 from \citet{smart19_gaia2} overplotted. Our sample extends below the main sequence but no objects with spectral types later than L5 ($1548-0622$, $1722-4449$) have Gaia parallaxes and photometry.\footnote{$2052+0538$ (T1.5$\pm$2) technically has the latest spectral type of objects we include Gaia parallaxes for but it is not detected on its own and not included in Figure \ref{fig:gaiacmd}.} In Gaia DR3, The Gaia Catalog of Nearby Stars (GNCS, \citealt{GCNS}) is 95\% complete out to 100 pc for spectral types up to M8. In our sample, only $0223+4657$ (M7$\gamma$, 153.3 pc) and $1810-0657$A (sdM5, 101.7 pc) are beyond 100 pc. We note that $1810-0657$B (d/sdM8), which is assumed to also be at 101.7 pc is not detected and at the completeness threshold for the GCNS. 

The majority of L dwarfs in our sample with Gaia parallaxes are at distances within 60 pc and decreasing with spectral type. \citet{GCNS} also provide completeness estimates for L dwarfs as a function of distance (see Fig. 26 in \citealt{GCNS}), by simulating maximum observable distances at a limiting magnitude of G$=20.4$ mag. Completeness percentages drop quickly for L dwarfs, which we see reflected in our sample as very few of our L dwarfs have Gaia-measured parallaxes.

\startlongtable
\begin{deluxetable*}{c c c c c} 

    \tablecolumns{5} 
    \label{tab:gaiadr3}
    \tablecaption{Gaia DR3 matches}
        \tablehead{
        \colhead{Shortname} & \colhead{Gaia DR3} & \colhead{Parallax} & \colhead{G} &\colhead{RP} \\
        \colhead{} & \colhead{} & \colhead{mas} & \colhead{mag} & \colhead{mag}}
    \startdata
    $0012+5159$ & $395797630219580032$ & $31.145\pm0.300$ & $19.336\pm0.002$ & $17.788\pm0.011$ \\
    $0020-1535$ & $2368673192434630528$ & \dots & $20.962\pm0.017$ & $19.332\pm0.082$ \\
    $0025-1346$ & $2423078853137423488$ & $22.960\pm1.263$ & $20.546\pm0.011$ & $18.947\pm0.050$ \\
    $0029-3119$ & $2317478591015492480$ & $20.105\pm0.979$ & $20.515\pm0.006$ & $18.872\pm0.035$ \\
    $0326+4350$ & $241210345509245696$ & \dots & $20.962\pm0.036$ & $19.358\pm0.121$ \\
    $0034-2632$ & $2346435264819600640$ & $10.895\pm1.789$ & $20.811\pm0.011$ & $19.509\pm0.091$ \\
    $0103+2626$ & $307409432354133120$ & $29.054\pm1.274$ & $20.385\pm0.007$ & $18.809\pm0.051$ \\
    $0116-0916$ & $2471611983582375168$ & $12.748\pm1.023$ & $20.591\pm0.009$ & $19.038\pm0.049$ \\
    $0223+4657$ & $353968668844179968$ & $6.523\pm0.721$ & $20.294\pm0.006$ & $18.803\pm0.022$ \\
    $0252+5014$ & $440258066516067840$ & $31.449\pm1.195$ & $20.622\pm0.010$ & $19.038\pm0.035$ \\
    $0347-1814$ & $5107303911284277504$ & $32.295\pm0.853$ & $20.628\pm0.009$ & $19.043\pm0.050$ \\
    $0351-1751$ & $5107660526713822976$ & $26.326\pm1.163$ & $20.459\pm0.008$ & $18.859\pm0.044$ \\
    $0443-0838$ & $3185899129768025856$ & \dots & $20.986\pm0.012$ & $19.194\pm0.177$ \\
    $0538+2004$ & $3402513189707430528$ & $14.001\pm0.935$ & $20.373\pm0.007$ & $18.793\pm0.028$ \\
    $0703-2748$ & $5610424179998567680$ & $32.848\pm1.573$ & $20.849\pm0.026$ & $18.908\pm0.057$ \\
    $0723-3309$ & $5592471388502461184$ & $30.835\pm1.969$ & $20.830\pm0.011$ & $19.296\pm0.037$ \\
    $0809+7417$B\tablenotemark{$\dagger$} & \dots & $23.601\pm0.025$ & \dots & \dots \\
    $0843+4640$ & $1013688874008550784$ & \dots & $20.895\pm0.026$ & $19.214\pm0.094$ \\
    $0844-3629$ & $5626165303859757696$ & $18.626\pm0.797$ & $20.616\pm0.007$ & $19.133\pm0.040$ \\
    $0904+6106$ & $1039622745535019648$ & $25.375\pm0.741$ & $20.585\pm0.007$ & $19.031\pm0.039$ \\
    $0942-2551$ & $5658599213249509120$ & $20.006\pm1.151$ & $20.695\pm0.008$ & $19.065\pm0.056$ \\
    $1004-1338$ & $3765309184573478528$ & $12.035\pm0.399$ & $19.579\pm0.005$ & $18.090\pm0.022$ \\
    $1031-7323$ & $5229173470875537664$ & $53.955\pm0.100$ & $17.292\pm0.002$ & $15.726\pm0.004$ \\
    $1211+5234$ & $1548847257993339648$ & $19.976\pm1.150$ & $20.736\pm0.008$ & $19.160\pm0.045$ \\
    $1215+4156$ & $1536624163321018752$ & $20.803\pm0.519$ & $19.666\pm0.005$ & $18.062\pm0.019$ \\
    $1216-1356$ & $3570167792156567808$ & $13.544\pm1.754$ & $20.710\pm0.010$ & $19.202\pm0.098$ \\
    $1234-6419$ & $5861328335427219712$ & $38.708\pm0.225$ & $18.439\pm0.004$ & $16.750\pm0.008$ \\
    $1242-2335$ & $3501856955789014912$ & \dots & $20.929\pm0.014$ & $19.402\pm0.071$ \\
    $1309-5438$ & $6067637295632046464$ & $48.321\pm0.124$ & $17.904\pm0.001$ & $16.328\pm0.005$ \\
    $1334-6257$ & $5865271012355608704$ & $48.643\pm0.436$ & $17.172\pm0.001$ & $15.616\pm0.002$ \\
    $1346+5306$ & $1560938110622485632$ & $26.918\pm0.371$ & $19.724\pm0.004$ & $18.143\pm0.017$ \\
    $1437+6230$ & $1618897457331482368$ & $15.716\pm1.197$ & $20.768\pm0.012$ & $19.257\pm0.071$ \\
    $1437-1023$ & $6325193736909855744$ & $19.743\pm1.231$ & $20.692\pm0.011$ & $19.187\pm0.119$ \\
    $1457-1817$ & $6305375177258216576$ & $19.819\pm1.141$ & $20.734\pm0.016$ & $19.068\pm0.061$ \\
    $1514+3547$ & $1291186058168054016$ & $18.902\pm1.046$ & $20.728\pm0.008$ & $19.228\pm0.044$ \\
    $1523+4052$ & $1389261735157949440$ & $21.127\pm0.902$ & $20.768\pm0.009$ & $19.260\pm0.055$ \\
    $1527-0341$ & $4413712666309985152$ & \dots & $20.830\pm0.018$ & $19.270\pm0.089$ \\
    $1548-0622$ & $4397352242526760704$ & $24.365\pm1.193$ & $20.650\pm0.008$ & $19.160\pm0.061$ \\
    $1551-4611$ & $5987804672622562816$ & $20.270\pm0.464$ & $19.739\pm0.004$ & $18.168\pm0.016$ \\
    $1556+7343$ & $1702674745809625984$ & $20.424\pm0.392$ & $19.743\pm0.005$ & $18.216\pm0.021$ \\
    $1608-1346$ & $4341530380781180800$ & $11.258\pm0.282$ & $18.647\pm0.003$ & $17.183\pm0.009$ \\
    $1641-1719$ & $4132025994959215872$ & \dots & $21.148\pm0.035$ & $19.615\pm0.139$ \\
    $1649+2822$ & $1308039230665162240$ & $28.477\pm0.306$ & $19.619\pm0.003$ & $18.069\pm0.014$ \\
    $1656-1422$ & $4140281437496568576$ & $29.206\pm0.383$ & $19.549\pm0.003$ & $17.971\pm0.014$ \\
    $1716+0618$ & $4393696400725053056$ & $27.373\pm1.974$ & $20.716\pm0.008$ & $19.224\pm0.048$ \\
    $1722-4449$ & $5952826016600852352$ & $36.133\pm1.291$ & $20.488\pm0.010$ & \dots \\
    $1725+1058$ & $4492123887074829696$ & $17.364\pm0.606$ & $20.374\pm0.005$ & $18.794\pm0.027$ \\
    $1727-0111$ & $4373221192113292928$ & $41.857\pm1.105$ & $20.565\pm0.008$ & $18.978\pm0.044$ \\
    $1757+1142$ & $4495872916780771200$ & $24.452\pm0.689$ & $20.386\pm0.007$ & $18.805\pm0.032$ \\
    $1807-0048$ & $4275078779925214464$ & $10.385\pm0.445$ & $19.406\pm0.004$ & $17.874\pm0.016$ \\
    $1810-0657$A\tablenotemark{$\ddagger$} & $4171102848680590080$ & $9.832\pm0.050$ & $15.872\pm0.001$ & $14.710\pm0.002$ \\
    $1819+6600$ & $2257578507499901312$ & $28.338\pm0.692$ & $20.553\pm0.008$ & $18.935\pm0.090$ \\
    $1837+2103$ & $4525813198237220224$ & $22.072\pm0.824$ & $20.407\pm0.006$ & $18.868\pm0.029$ \\
    $1847+1144$ & $4504468280215133056$ & $20.379\pm0.334$ & $19.411\pm0.003$ & $17.874\pm0.010$ \\
    $1849-2359$ & $4075135240434830720$ & $31.270\pm0.121$ & $17.095\pm0.002$ & $15.588\pm0.007$ \\
    $1915-0600$ & $4211228666534181888$ & \dots & $20.945\pm0.023$ & \dots \\
    $1947+1035$ & $4302056981344913792$ & $22.243\pm0.684$ & $19.969\pm0.005$ & $18.418\pm0.024$ \\
    $1956+5922$ & $2235736571576574592$ & \dots & $21.084\pm0.021$ & $19.586\pm0.140$ \\
    $2024+0140$ & $4231079210798430976$ & $18.970\pm0.853$ & $20.407\pm0.006$ & $18.872\pm0.039$ \\
    $2034+4708$ & $2071546500199092992$ & $25.588\pm0.378$ & $19.679\pm0.005$ & $18.105\pm0.026$ \\
    $2052+0538$\tablenotemark{\#} & \dots &  $16.802\pm0.022$ & \dots & \dots \\
    $2053+3319$B & $1866111823527724416$ & $25.828\pm1.248$ & $20.708\pm0.009$ & $19.051\pm0.052$ \\
    $2116+1555$ & $1784557850631108864$ & $26.662\pm1.502$ & $20.833\pm0.009$ & $19.359\pm0.054$ \\
    $2119+2315$ & $1792185231513442688$ & $23.467\pm0.690$ & \dots & $18.611\pm0.039$ \\
    $2134+3838$ & $1953807805800935296$ & $34.477\pm0.744$ & $20.481\pm0.005$ & $18.856\pm0.037$ \\
    $2146-2408$ & $6816236798105972096$ & \dots & $21.354\pm0.029$ & $19.572\pm0.095$ \\
    $2202-2732$ & $6619286399823031808$ & $18.525\pm1.050$ & $20.507\pm0.006$ & $18.956\pm0.048$ \\
    $2246-0609$ & $2611515835965491968$ & $26.542\pm1.059$ & $20.450\pm0.010$ & $19.081\pm0.069$ \\
    $2331-0504$ & $2633043792600560000$ & $15.729\pm0.447$ & $19.638\pm0.004$ & $18.092\pm0.020$ 
    \enddata
    \tablenotetext{\dagger}{$0809+7417$B is comoving with Gaia DR3 1135498544570881664 (LP $17-276$; \citealt{rothermich24}) and shares the same parallax but has no individual designation or photometry.}
    \tablenotetext{\ddagger}{Comovers $1810-0657$AB share the same Gaia parallax, but B is not detected in Gaia DR3.}
    \tablenotetext{\#}{$2052+0538$ is comoving with Gaia DR3 1735726993055325824 (LSPM J2052+0539; \citealt{rothermich24}) and shares the same parallax but has no designation or photometry of its own.}
    \tablecomments{Reported G and RP magnitudes are apparent magnitudes. Magnitude uncertainties were calculated such that $\sigma_m = 1.086 \frac{\sigma \mathrm{flux}}{\mathrm{flux}}$.}
    
\end{deluxetable*}

\section{Roman Space Telescope Color-Spectral Type Relations}\label{sec:romancolors}
Distances are one of the most critical pieces of information in interpreting observations, but reliable trigonometric parallaxes require significantly long time baselines and are generally unavailable early in new surveys. Photometric distance estimates are a necessary stopgap that can greatly aid in the characterization of new discoveries until more precise parallaxes are available, but require estimating spectral types first. In the following subsections, we compute synthetic Roman Space Telescope magnitudes for our spectroscopic sample to create color-spectral type relations. These relations can be used to broadly spectral type candidates and, when combined with absolute magnitude-spectral polynomials, estimate photometric distances. 

\subsection{Adding Archival Spectroscopy}\label{sec:simple}
To obtain a more representative and uniform sample of objects, we supplemented our sample using an additional 51 previously published Backyard Worlds spectra and 92 NIR spectral typing templates described in Section \ref{sec:sptying}. We further augmented the sample by querying the SIMPLE archive \citep{simplearchive} for objects with ground-based NIR spectra. Our query returned approximately 400 NIR spectra and we retrieved spectroscopy and photometry for 279 field objects, 66 young objects, and 44 subdwarfs (5 d/sd, 27 sd, 10 esd, and 2 usd). There was some overlap between retrieved spectra and \texttt{SPLAT} spectral typing standards. In such cases, we deferred to the \texttt{SPLAT} spectra used for spectral typing. In total, our enhanced spectral sample includes the 200 discoveries and follow-ups already discussed, 51 previously published BYW spectra, 92 NIR spectral typing templates, and 324 objects from SIMPLE, yielding a total of 667 objects spanning M0-T9 and varying gravities and metallicities. To organize and manage the enhanced sample, we used the \texttt{AstroDB Toolkit} \citep{astrodbtoolkit} to create a database of the new discoveries' observable properties as well as the enhanced sample's computed synthetic colors. See Appendix \ref{app:astrodb} for further details on data organization and availability. 

\subsection{Synthetic Roman Photometry and Colors}
\begin{figure}
    \centering
    \includegraphics[width=\columnwidth]{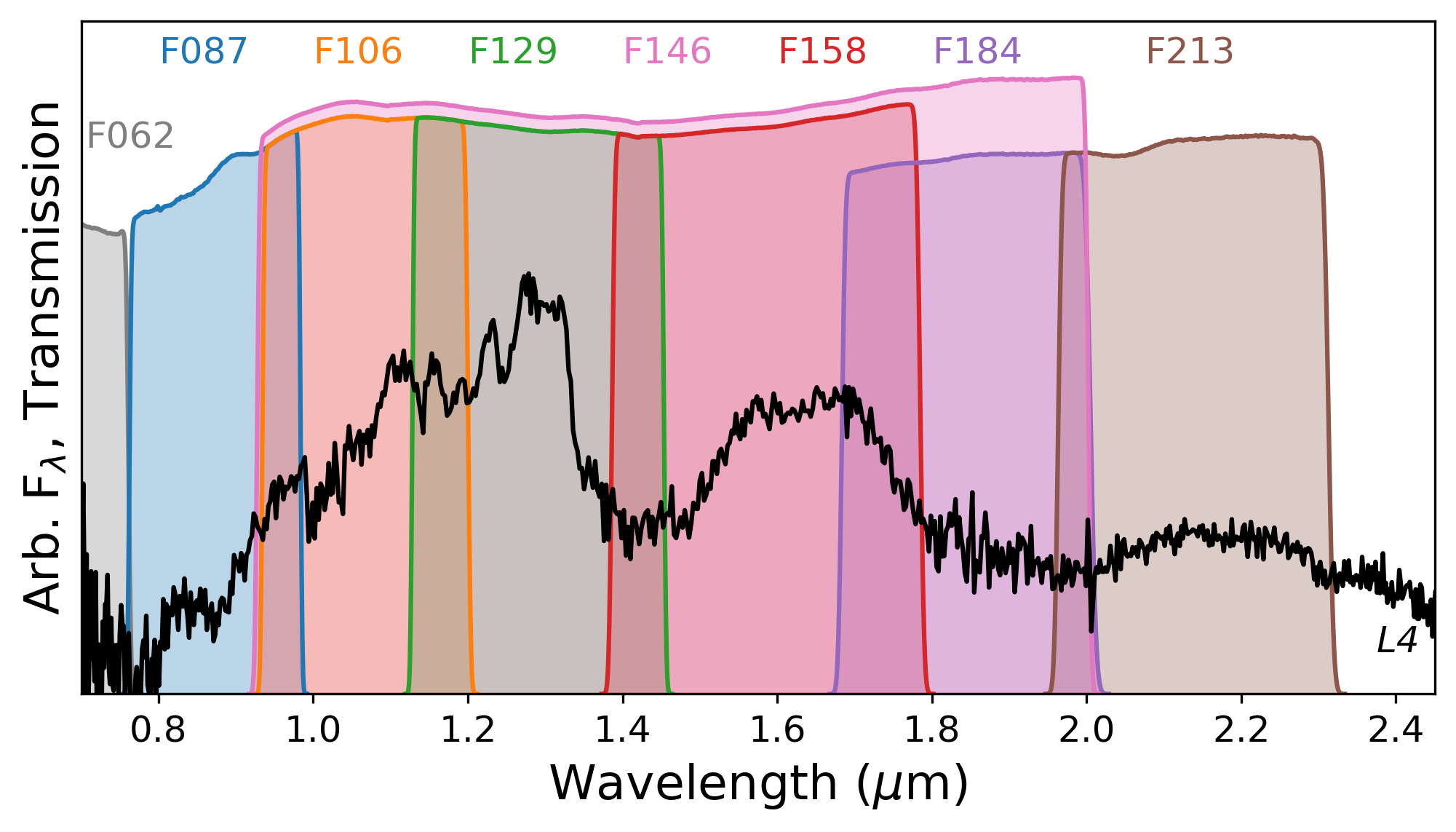}
    \caption{Roman's 8 WFI bandpasses are shown compared to an L4 dwarf (0029$-$3119). The bandpass transmission profiles are amplified to show overlap with different spectral features. We draw special attention to the F062 filter, which does not overlap standard NIR ground-based spectroscopy, the F184 filter, which primarily covers a region of strong ground-based telluric absorption, and the F146 filter, which is a wide filter covering multiple telluric regions. These three bandpasses probe wavelength regimes inaccessible from the ground cannot be predicted using our spectral sample.}
    \label{fig:romanbands}
\end{figure}

The Roman Space Telescope's Wide Field Instrument (WFI; \citealt{schlieder24_wfi}) is comprised of eight broadband filters ranging from 0.46 to 2.3 $\mu$m and two slitless spectroscopic elements. The eight filters and their ground-based analogs\footnote{\url{https://roman-docs.stsci.edu/roman-instruments/the-wide-field-instrument/observing-with-the-wfi/wfi-optical-elements}} are: F062 (R), F086 (z), F106 (Y), F129 (J), F146 (no equivalent), F158 (H), F184 (H/K), and F213 (Ks).  Filter transmission profiles were retrieved from the \texttt{stpsf}\footnote{\url{https://github.com/spacetelescope/stpsf}} package on 2026 May 05 and are shown against an L4 dwarf (0029-3119) in Figure \ref{fig:romanbands}.  

We compute synthetic photometry from our sample's spectra in the F106, F129, F158, and F213 filters; we do not compute synthetic magnitudes in F062/F086 because they do not adequately overlap with our spectra (the majority of spectra begin at $\sim$0.75 $\mu$m, but a significant portion begin at 1 $\mu$m) and F146/F184 because they both cover significant regions of telluric absorption and our ground-based spectroscopy cannot accurately predict space-based observations over the telluric regions. We note that the F062, F146, and F184 filters will immediately impact science cases, but they cannot be predicted with our dataset. F062 will also significantly overlap in wavelength coverage with the Rubin Observatory \citep{lsst_scibook} and can enhance synergies for brown dwarf studies across both Rubin and Roman.

For each object, we compute synthetic photometry in the F106, F129, F158, and F213 bandpasses in AB magnitudes if the spectrum and a given bandpass fully overlap. For spectra where telluric features were removed, we linearly interpolate over the removed region before computing synthetic photometry. Objects were flux calibrated using archival photometry, preferentially using J band, then H band, Y band, and lastly K band magnitudes. For objects with none of those measurements available, we normalized the spectrum over the $1.06 - 1.10$ $\mu$m region. 

The inherent calculated synthetic photometric uncertainties were below 1 millimag, which is lower than recommended WFI calibration levels \citep{williams25_calib}. To simulate more appropriate uncertainties and provide better weights for the polynomial fits (Section \ref{sec:polyfits}), we assign every spectrum an uncertainty based on an estimated flux precision level. For spectra from the Backyard Worlds collaboration that were used in their reduced form without additional smoothing, \texttt{SPLAT} spectral standards, and spectra retrieved from SIMPLE, we assume the best case scenario of 5\% flux uncertainties (equivalently $\sigma=0.05$ mag). For BYW objects that were smoothed or include removed telluric regions, we assume 10\% flux uncertainties ($\sigma=0.11$ mag). In the case where a spectrum included no flux uncertainties, we assume 15\% flux uncertainties ($\sigma=0.16$ mag).

We note that for some objects, available spectra begin at $\sim1$ $\mu$m, leaving a significant gap from the start of the Roman F106 bandpass. In such cases, we do not compute Roman F106 synthetic magnitudes. This is particularly relevant for many of the T subdwarf standards whose available spectra begin at $\sim1$ $\mu$m; the polynomial fits shown in Figure \ref{figure:RCCP1} use significantly fewer T subdwarfs than those in Figure \ref{figure:RCCP2}.

With synthetic photometry for the sample, we compute six Roman-based colors using the F106, F129, F158, and F213 filters and errors were computed by summing magnitude uncertainties in quadrature. Since validating our synthetic colors is not currently possible, we also computed synthetic 2MASS J, H, and Ks magnitudes (in Vega magnitudes) for the sample and computed three 2MASS colors. These colors serve as our control to show the measured synthetic magnitudes yield accurate colors and the Roman predictions are reasonable. 

\subsection{Polynomial Fitting}\label{sec:polyfits}
For each synthetic color, we fit polynomials to the young, field, and low metallicity objects separately. For the low metallicity subdwarfs, the various subdwarf classes span large ranges of metallicity, which have significant effects on the objects' colors. This physically motivates fitting different metallicity tracks separately: we fit the dwarf/subdwarf (d/sd) and subdwarf (sd) tracks together and do not fit the extreme subdwarf (esd) or ultra subdwarf (usd) tracks due to small number statistics.  For field objects, we include spectral type bins M0-M6 using spectral typing standards from \texttt{SPLAT} despite small bin numbers to ensure appropriate polynomial end behaviors but denote in Figures \ref{figure:2MASSCCP}-\ref{figure:RCCP2} the recommended ranges of application for each fit with solid fit lines against the dashed regions incorporating the entire fitting range. 

For each color, we determine the fitting polynomial's degree by computing a likelihood ratio for progressively higher degrees, stopping when we cannot reject the null hypothesis that the lower degree is better than the higher degree and there are no systematic trends visible in the residuals. This procedure is similar to statistical F-tests with visual oversight. The resulting fit coefficients, recommended spectral type range, and root mean square (RMS) values are shown in Table \ref{tab:polyfits}. 

\subsection{Discussion of Color-Spectral Type Functions} \label{sec:cst comments}
In this subsection, we present the color-spectral type fits for 2MASS and Roman colors and discuss key features that may be leveraged for the analysis of particular spectral types.

\begin{figure*}
\gridline{\fig{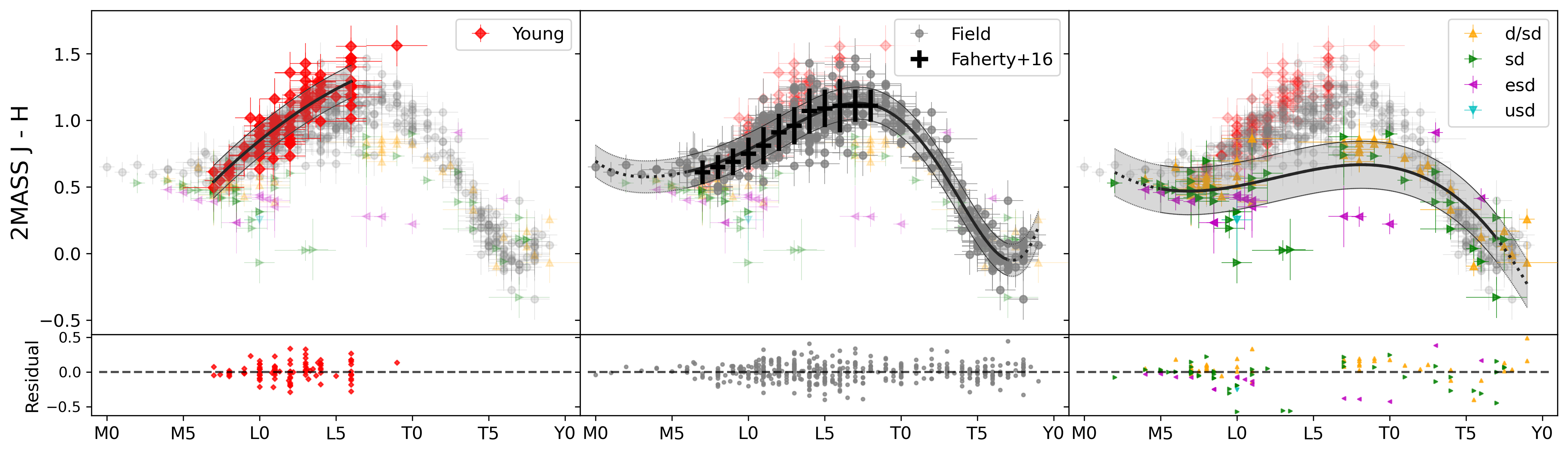}{\textwidth}{}}
\gridline{\fig{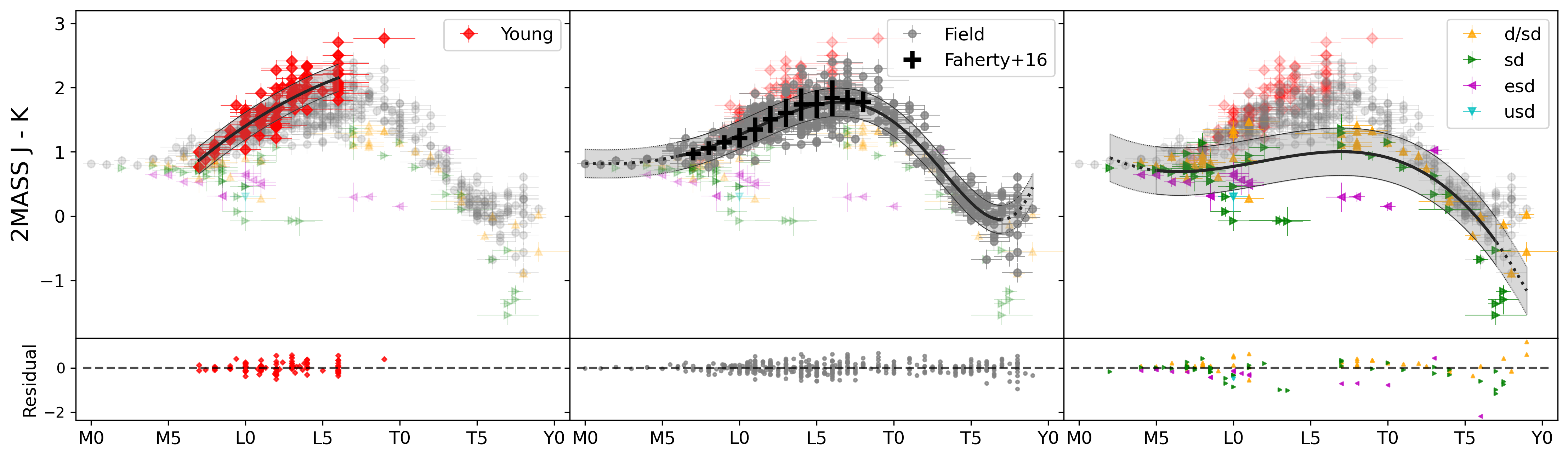}{\textwidth}{}}
\gridline{\fig{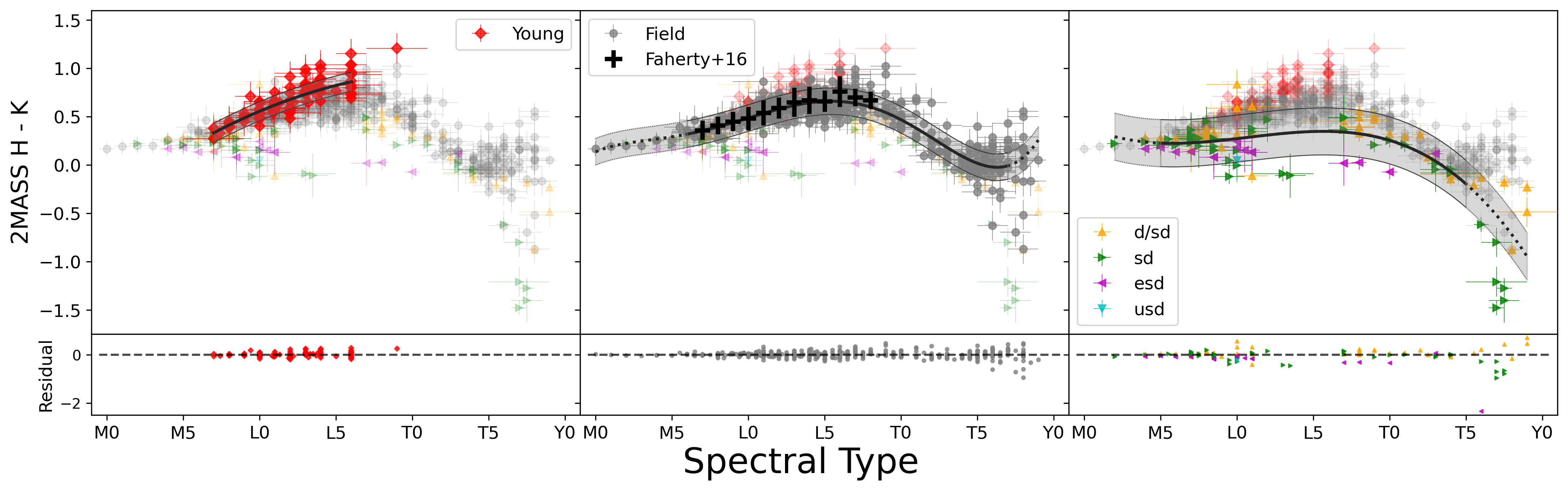}{\textwidth}{}}
\caption{2MASS color-spectral type plots with individual fits and residuals for young, field, and subdwarf objects. Polynomial fits are listed in Table \ref{tab:polyfits}. For field objects, we include median colors for M7-L8 dwarfs from \citet{faherty16} to show our synthetic photometry and fits agree with observations. Young objects are highlighted in red in the left panels, field objects in gray in the center panels, and subdwarfs are shown in multiple colors, coded by metallicity class in the right panels. For the subdwarf polynomials, we only fit to the d/sd and sd classes due to small number statistics for the esd and usd classes.}
\label{figure:2MASSCCP}
\end{figure*}

\begin{figure*}
\gridline{\fig{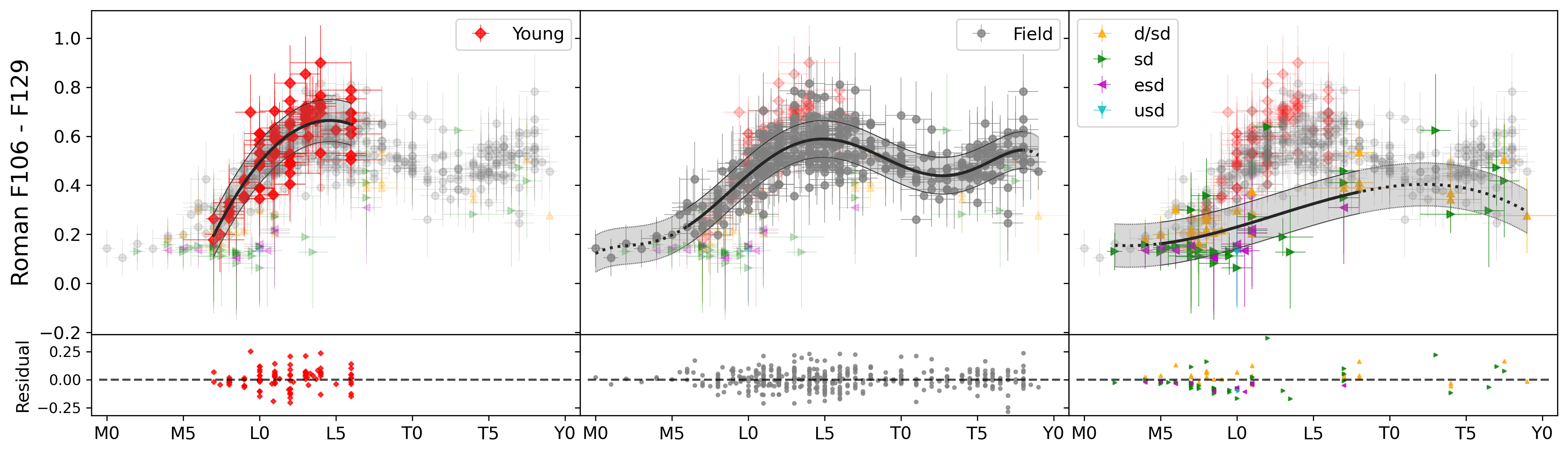}{\textwidth}{}}
\gridline{\fig{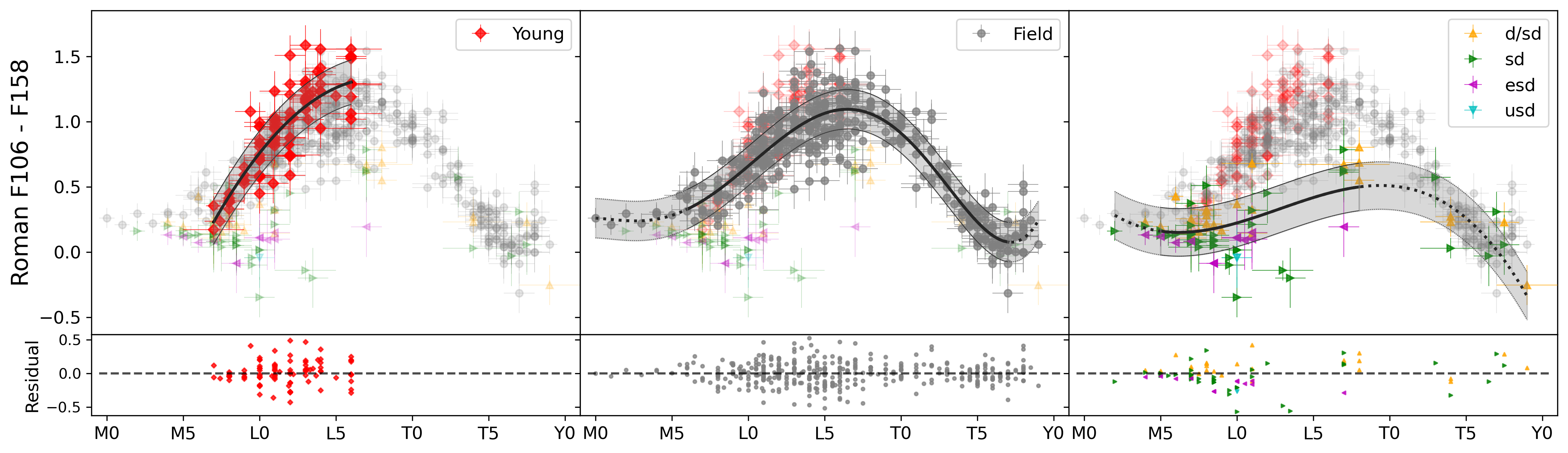}{\textwidth}{}}
\gridline{\fig{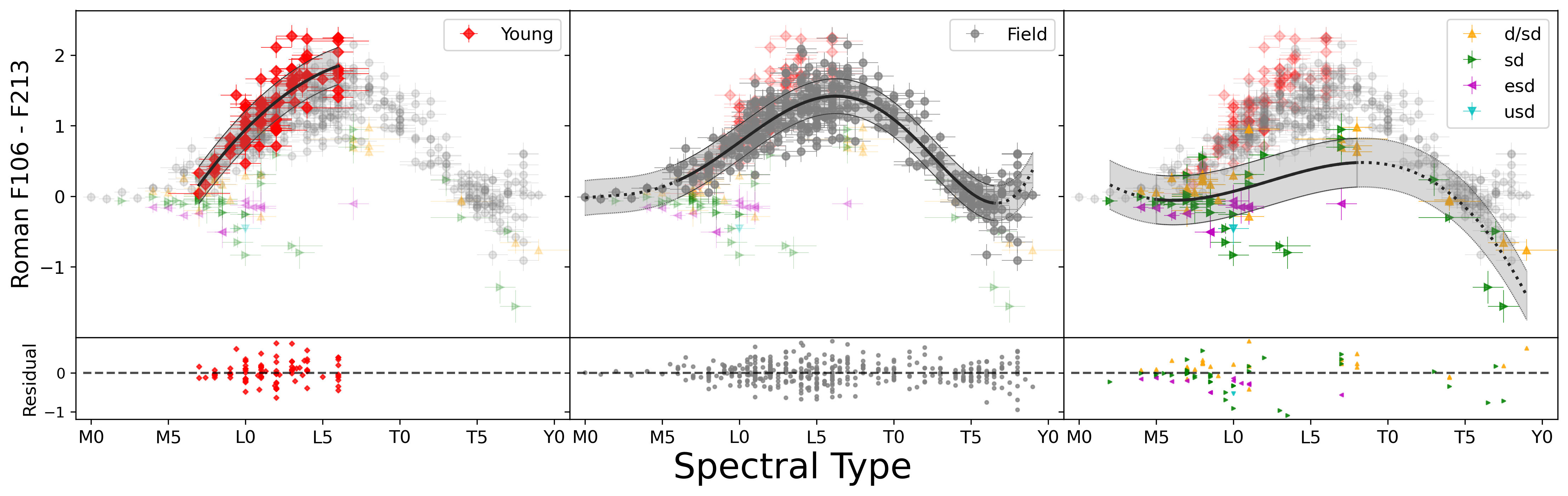}{\textwidth}{}}
\caption{Roman color-color plots with individual fits and residuals for young, field, and subdwarf objects. Polynomial fits are listed in Table \ref{tab:polyfits}. Fit regions with solid lines denote the valid ranges for the polynomial while dotted regions show the full range used for polynomial fitting. Object colorings follow from Figure \ref{figure:2MASSCCP}.}
\label{figure:RCCP1}
\end{figure*}

\begin{figure*}
\gridline{\fig{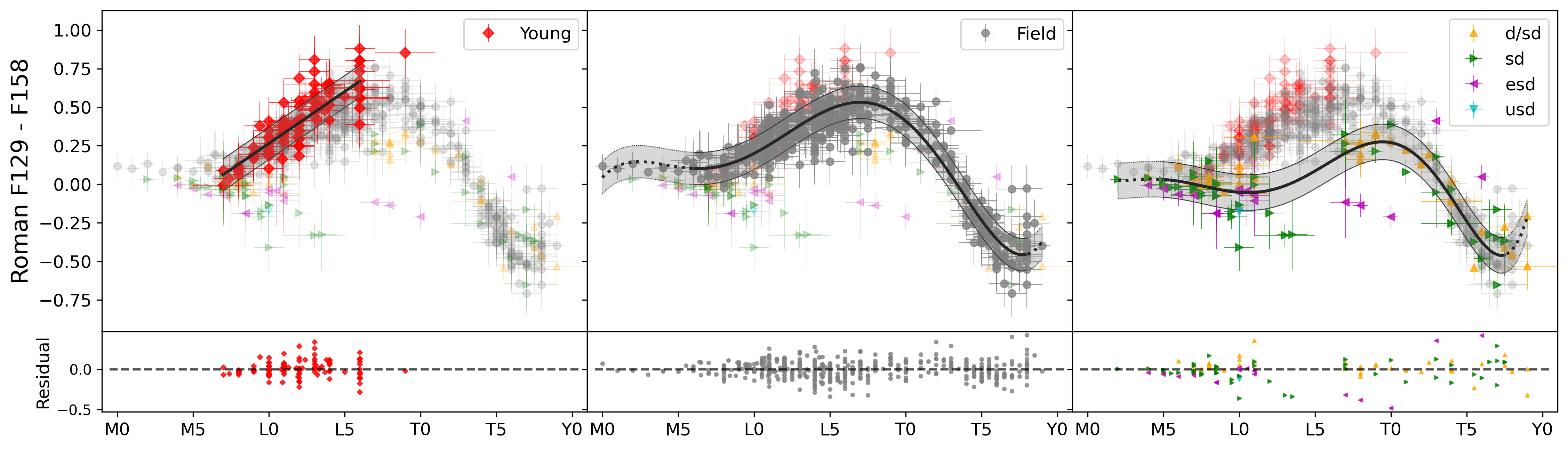}{\textwidth}{}}
\gridline{\fig{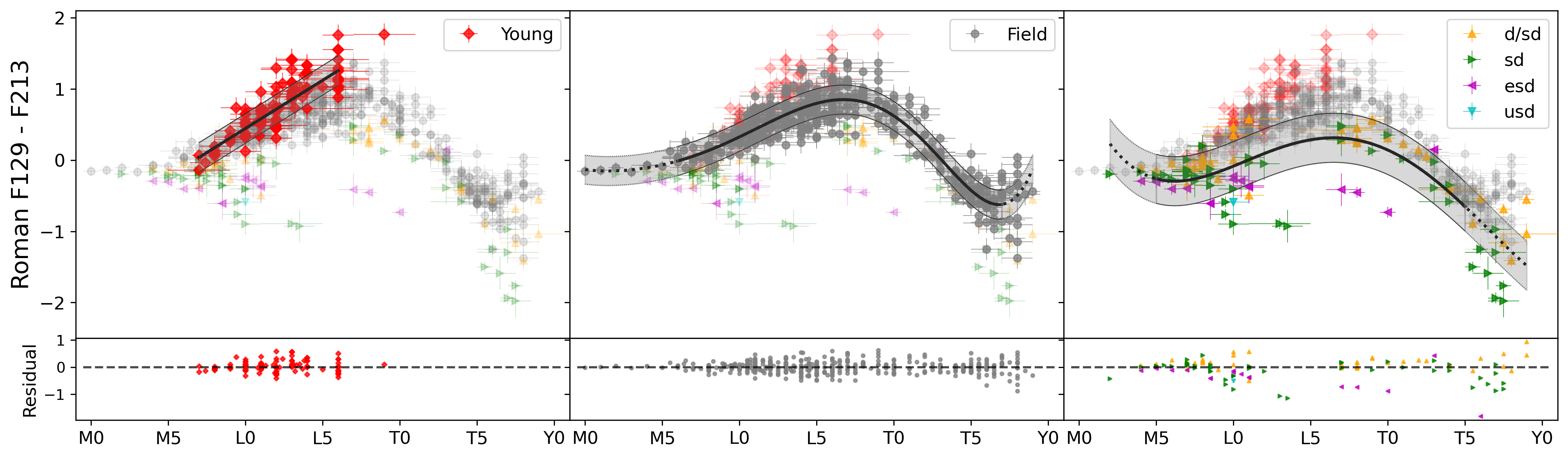}{\textwidth}{}}
\gridline{\fig{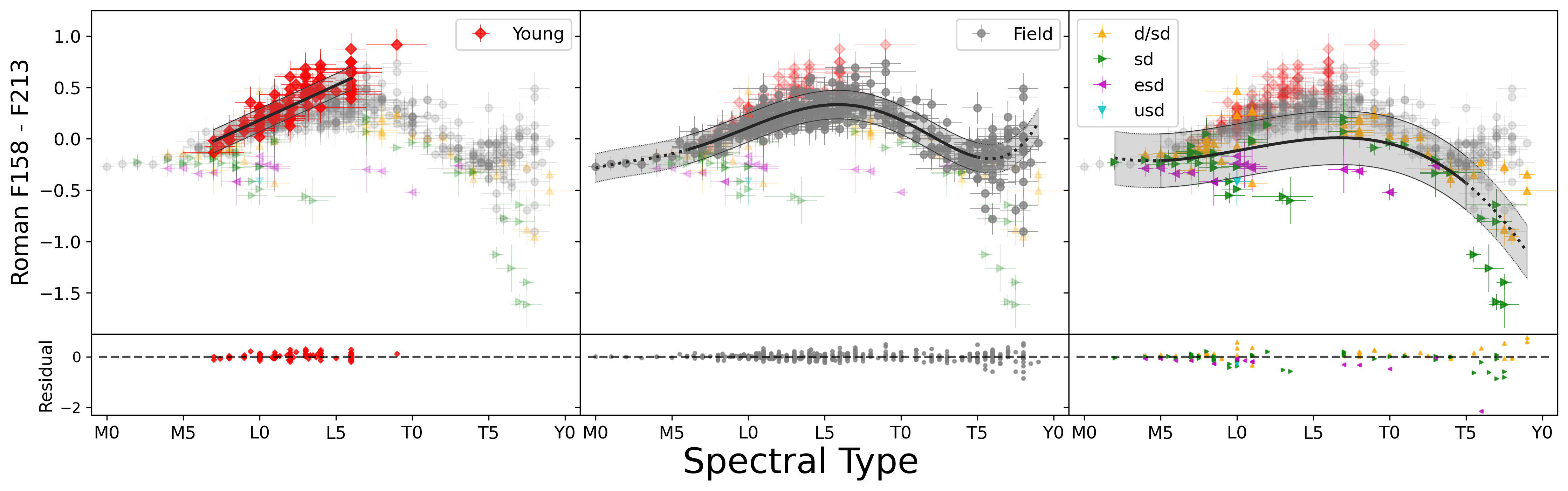}{\textwidth}{}}
\caption{Roman color-color plots with individual fits and residuals for young, field, and subdwarf objects. Polynomial fits are listed in Table \ref{tab:polyfits}. Object colorings again follow from Figures \ref{figure:2MASSCCP} \& \ref{figure:RCCP1}.}
\label{figure:RCCP2}
\end{figure*}

In Figure \ref{figure:2MASSCCP}, we show the 2MASS polynomial fits for young, field, and subdwarf objects in the left, center, and right panels, respectively. For field objects, we include median 2MASS colors for spectral types between M7 and L8 from \citet{faherty16}. Our synthetic photometry and subsequent polynomial fits are both in agreement with the observed median 2MASS colors in all three colors, validating our methodology. Color-spectral type relations using Roman-derived colors are shown in Figures \ref{figure:RCCP1} - \ref{figure:RCCP2} and discussed below.

In all color combinations, the colors of young objects from M7 to L6 can be fit by a linear or quadratic fit. While generally $\gamma$ objects are redder and sit above $\beta$ objects, there is significant overlap between the populations and we fit them both together. The sequence begins embedded in the field object tracks for mid-late M dwarfs before moving slightly redward and above the field sequences by mid-L types. However, at no point is the separation sufficient to suggest one could distinguish a young object from a dusty, red field outlier based on color-spectral type relations alone.

For field dwarfs, most colors show a reddening from late-M through late-L spectral types, reflecting the onset and development of optically thick clouds in L dwarfs atmospheres. Then, colors turn back to bluer colors at the L-T transition as the metal hydrides ``rain out’’ of the atmosphere and observations can reach deeper into the atmosphere \citep{SM08}. Finally, colors appear to turn back redwards at $\sim$T7, but colors disagree on if the trend continues redward towards the Y dwarfs or scatter. This scatter is most visible in colors using the F213 band, suggesting the spread may be from different spectral morphologies from $2.0-2.5$ $\mu$m from metallicity, surface gravity, or observational SNR constraints. At the latest T spectral types, objects' intrinsic faintness makes interpreting the reddening as a real physical shift or as a computational artifact difficult. 

While most Roman colors mimic the 2MASS colors and have a relatively simple shape, the F106$-$F129 (ground equivalent  Y$-$J) distinctly deviates from other colors. The transition for L dwarfs from redder to bluer colors begins nearly two spectral types earlier than in other colors (L5 instead of L7), but never totally reverses. The color shows a second reddening in the early-T dwarf sequence, which we attribute to the significant H$_2$O and CH$_4$ absorption features around 1.1 $\mu$m; the F106 and F129 bands are exceptionally well positioned to measure the two primary T dwarf peaks at $1.05$ and $1.25$ $\mu$m. These two filters are narrow and centered on important T dwarf features created by H$_2$O and CH$_4$ absorption features, making it the best color for T dwarf classification, but the T dwarf F106$-$F129 colors are still equivalent to those of mid-late L dwarfs and other colors (namely F129$-$F158) are necessary to first distinguish if an object is a T dwarf. Of the remaining colors, F129$-$F158 is the best at separating L and T dwarfs as the T dwarf sequence reaches significantly bluer than the earliest L dwarfs. Unfortunately, no color reproduces F106$-$F129’s T dwarf characterization capabilities for L dwarfs.

For subdwarfs, we only fit polynomials to dwarf/subdwarf and subdwarf classes; attempts to fit the extreme and ultra subdwarfs concurrently resulted in exceptionally poor fits skewed by numerically few outliers. The large spread of metallicities between the d/sd to usd classes reflects significantly different evolutionary tracks and physically motivates only fitting the more numerous d/sd and sd classes. Due to small statistics in some colors (see earlier discussion of F106 measurements on sdT objects), we fit as many objects as possible but include solid and dotted regions to denote regions of higher and lower confidence. In several colors, there may be divergence between the d/sd and sd objects through $\sim$L4 and after $\sim$L8, with a gap between them. This gap has physical implications and is believed to reflect evolutionary history in the Milky Way as the old, early-L dwarf objects are likely evolved stellar populations that have cooled sufficiently while the old, late-L objects are originally brown dwarfs (see \citet{zhang18_sd3} and references therein for a discussion on subdwarfs and their implications on Milky Way stellar ages). However, we only fit using one sequence because fitting the two regimes separately requires a clear boundary, which we do not currently have. In the color-spectral type relations, the d/sd objects follow the field trends most closely out of all subdwarfs, which is expected as they have the most solar metallicities. Similarly, the most metal-poor objects deviate from the field relations the most often; esd and usd M and L dwarfs roughly follow the field objects in most colors but beyond $\sim$L5 diverge with no clear trends. This result is likely due to small number statistics and underscores the need to further explore the cold, low-metallicity regime. In many colors, the differences between d/sd and sd types can be difficult to disentangle, but for T subdwarfs, where CIA H$_2$ absorption dominates the $2.0-2.5$ $\mu$m region, colors using F213 (e.g. F129$-$F213, F158$-$F213) show a clear separation between d/sd and bluer sd objects of the same spectral type. While it is unlikely that an object can be classified as a subdwarf from photometry alone, this separation suggests Roman colors can be used as an initial diagnostic to suggest an object may be metal-poor and an ideal candidate for follow-up spectroscopic and kinematic investigation.

\begin{longrotatetable}
\begin{deluxetable*}{c c  c c  c c c c c c c   c} 
    \tabletypesize{\footnotesize}
    \tablecolumns{11} 
    \label{tab:polyfits}
    \tablecaption{Polynomial Color-Spectral Type Polynomial Fits}
        \tablehead{
        \colhead{} & \colhead{Color} & \colhead{Class} &\colhead{Rec. Range\tablenotemark{a}} & \colhead{c$_0$}  & \colhead{c$_1$} & \colhead{c$_2$} & \colhead{c$_3$} & \colhead{c$_4$} & \colhead{c$_5$} & \colhead{c$_6$} &  \colhead{RMS\tablenotemark{b}}
    }
    \startdata
    \multirow{18}{*}{\rotatebox{90}{Roman Space Telescope}} 
        &   & young & [$7.0,16.0$] & $-1.0639$e$+00$ & $2.3664$e$-01$ & $-8.1008$e$-03$ & \dots & \dots & \dots & \dots &  $0.0859$ \\
        & F106 $-$ F129 & field & [$0.0,29.0$] & $1.2159$e$-01$ & $3.7047$e$-02$ & $-1.7091$e$-02$ & $3.8397$e$-03$ & $-3.0932$e$-04$ & $1.0362$e$-05$ & $-1.2391$e$-07$ &  $0.0749$ \\
        &   & subdwarf & [$2.0,29.0$] & $1.7209$e$-01$ & $-1.329$e$-02$ & $2.5938$e$-03$ & $-6.8698$e$-05$ & \dots & \dots & \dots &  $0.0876$ \\
        \cline{2-12}
        &   & young & [$7.0,16.0$] & $-1.6614$e$+00$ & $3.3644$e$-01$ & $-9.4534$e$-03$ & \dots & \dots & \dots & \dots &  $0.1698$ \\
        & F106 $-$ F158 & field & [$0.0,29.0$] & $2.5955$e$-01$ & $-6.4194$e$-03$ & $-5.2456$e$-03$ & $2.0748$e$-03$ & $-1.3171$e$-04$ & $2.2977$e$-06$ & \dots &  $0.1510$ \\
        &   & subdwarf & [$2.0,29.0$] & $4.6133$e$-01$ & $-1.125$e$-01$ & $1.1986$e$-02$ & $-3.1227$e$-04$ & \dots & \dots & \dots &  $0.1821$ \\
        \cline{2-12}
        &   & young & [$7.0,16.0$] & $-2.5264$e$+00$ & $4.6988$e$-01$ & $-1.2294$e$-02$ & \dots & \dots & \dots & \dots &  $0.2624$ \\
        & F106 $-$ F213 & field & [$0.0,29.0$] & $-2.4124$e$-02$ & $3.0600$e$-02$ & $-1.2764$e$-02$ & $3.6048$e$-03$ & $-2.2381$e$-04$ & $3.9307$e$-06$ & \dots &  $0.2458$ \\
        &   & subdwarf & [$2.0,29.0$] & $4.7213$e$-01$ & $-1.952$e$-01$ & $2.1268$e$-02$ & $-5.7838$e$-04$ & \dots & \dots & \dots &  $0.3458$ \\
        \cline{2-12}
        &   & young & [$7.0,16.0$] & $-4.0861$e$-01$ & $6.7305$e$-02$ & \dots & \dots & \dots & \dots & \dots &  $0.1037$ \\
        & F129 $-$ F158 & field & [$0.0,29.0$] & $4.4352$e$-02$ & $1.0590$e$-01$ & $-3.5525$e$-02$ & $4.334$e$-03$ & $-1.9815$e$-04$ & $2.9657$e$-06$ & \dots &  $0.1046$ \\
        &   & subdwarf & [$2.0,29.0$] & $8.3123$e$-02$ & $-7.9955$e$-02$ & $3.6964$e$-02$ & $-7.045$e$-03$ & $5.8801$e$-04$ & $-2.1481$e$-05$ & $2.8155$e$-07$ &  $0.1151$ \\
        \cline{2-12}
        &   & young & [$7.0,16.0$] & $-9.0769$e$-01$ & $1.3524$e$-01$ & \dots & \dots & \dots & \dots & \dots &  $0.207$ \\
        & F129 $-$ F213) & field & [$0.0,29.0$] & $-1.3364$e$-01$ & $-2.7788$e$-02$ & $1.1605$e$-02$ & $-1.2382$e$-03$ & $1.5147$e$-04$ & $-8.4785$e$-06$ & $1.4799$e$-07$ &  $0.203$ \\
        &   & subdwarf & [$2.0,29.0$] & $1.0259$e$+00$ & $-5.1788$e$-01$ & $6.5264$e$-02$ & $-2.8379$e$-03$ & $3.7943$e$-05$ & \dots & \dots &  $0.3437$ \\
        \cline{2-12}
        &   & young & [$7.0,16.0$] & $-4.9909$e$-01$ & $6.7932$e$-02$ & \dots & \dots & \dots & \dots & \dots &  $0.1121$ \\
        & F158 $-$ F213 & field & [$0.0,29.0$] & $-2.8611$e$-01$ & $4.0510$e$-02$ & $-8.4937$e$-03$ & $1.6353$e$-03$ & $-9.6747$e$-05$ & $1.7043$e$-06$ & \dots &  $0.1386$ \\
        &   & subdwarf & [$2.0,29.0$] & $-1.1065$e$-01$ & $-5.2121$e$-02$ & $7.5347$e$-03$ & $-2.3851$e$-04$ & \dots & \dots & \dots &  $0.2602$ \\
        \hline
        \hline
    \multirow{9}{*}{\rotatebox{90}{2MASS}} 
        &   & young & [$7.0,16.0$] & $-4.0161$e$-01$ & $1.5657$e$-01$ & $-3.1742$e$-03$ & \dots & \dots & \dots & \dots &  $0.1217$ \\
        & J $-$ H & field & [$0.0,29.0$] & $6.9366$e$-01$ & $-9.1236$e$-02$ & $2.4914$e$-02$ & $-3.2465$e$-03$ & $2.6987$e$-04$ & $-1.1078$e$-05$ & $1.6261$e$-07$ &  $0.1199$ \\
        &   & subdwarf & [$2.0,29.0$] & $7.7494$e$-01$ & $-1.0247$e$-01$ & $1.0291$e$-02$ & $-2.7413$e$-04$ & \dots & \dots & \dots &  $0.1768$ \\
        \cline{2-12}
        &   & young & [$7.0,16.0$] & $-7.9518$e$-01$ & $2.7930$e$-01$ & $-5.948$e$-03$ & \dots & \dots & \dots & \dots &  $0.2124$ \\
        & J $-$ K & field & [$0.0,29.0$] & $8.2225$e$-01$ & $-1.3403$e$-02$ & $5.9352$e$-03$ & $-5.9102$e$-04$ & $1.246$e$-04$ & $-8.2607$e$-06$ & $1.5257$e$-07$ &  $0.2197$ \\
        &   & subdwarf & [$2.0,29.0$] & $1.192$e$+00$ & $-1.7699$e$-01$ & $1.8901$e$-02$ & $-5.3782$e$-04$ & \dots & \dots & \dots &  $0.3693$ \\
        \cline{2-12}
        &   & young & [$7.0,16.0$] & $-3.7154$e$-01$ & $1.1873$e$-01$ & $-2.6101$e$-03$ & \dots & \dots & \dots & \dots &  $0.0987$ \\
        & H $-$ K & field & [$0.0,29.0$] & $1.3597$e$-01$ & $6.5859$e$-02$ & $-1.5153$e$-02$ & $2.1608$e$-03$ & $-1.1474$e$-04$ & $1.9214$e$-06$ & \dots &  $0.1373$ \\
        &   & subdwarf & [$2.0,29.0$] & $4.0205$e$-01$ & $-7.0364$e$-02$ & $8.3152$e$-03$ & $-2.5838$e$-04$ & \dots & \dots & \dots &  $0.2434$ \\
\enddata
\tablecomments{All polynomials take the form $y = \sum_{i=0}^N c_i x^i$ where $y$ is the Color (Column 1) and $x$ is the numerical spectral type (SptN: M0 = 0; L0 = 10; T0 = 20)}
\tablenotetext{a}{Recommended Range is given in numerical spectral types such that $[7,17]$ is $7\leq \text{SptN} \leq 17$ or equivalently M7 $\leq$ Spt $\leq$ L7.}
\tablenotetext{b}{In magnitudes (AB for Roman, Vega for 2MASS).}
\end{deluxetable*}
\end{longrotatetable}

\begin{figure}
    \centering
    \includegraphics[width=\columnwidth]{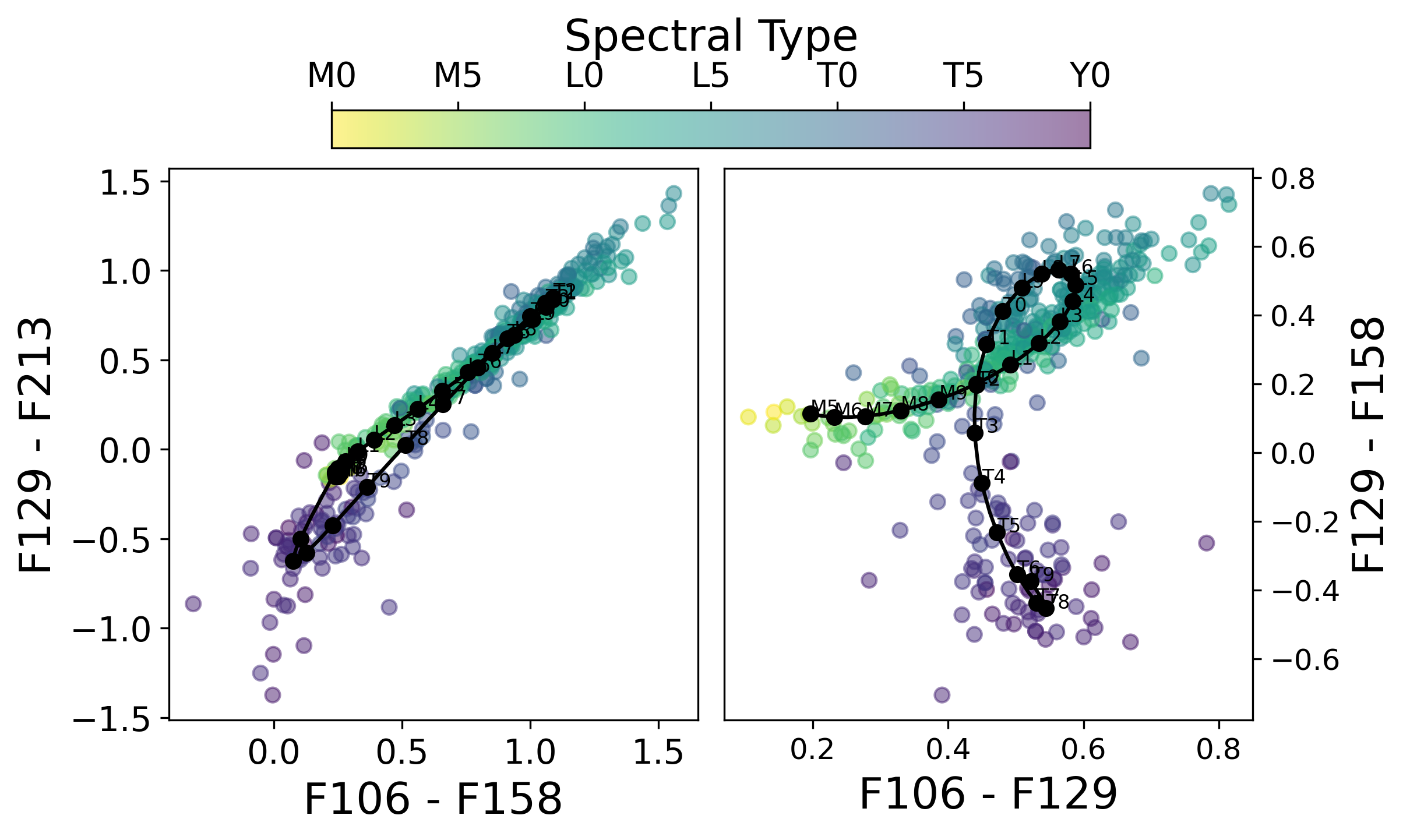}
    \caption{Two color-color plots showing field objects colored by spectral type with polynomial color-spectral type relations overplotted in black. Left: Roman F109$-$158 vs F129$-$F213 cannot be used to distinguish M,L, and T dwarfs from each other as the spectral sequence overlaps itself. Right: Roman F109$-$F129 vs F129$-$F158 can be used to distinguish mid- to late-T dwarfs from earlier spectral types.}
    \label{fig:colorcolor}
\end{figure}

\subsection{Color-Color Diagnostic Plots}
The majority of the color-spectral type relations presented in Section \ref{sec:polyfits} are degenerate between L dwarfs as they redden and T dwarfs as they return blueward. Few colors, like F129$-$F158, show enough separation to distinguish between L and T dwarfs with a color alone. This degeneracy can be broken using some color-color combinations. In color-color space, M and L dwarfs are largely indistinguishable, but certain color combinations do separate mid- to late-T dwarfs from earlier spectral types. The best color-color combinations show a clear track for M-L dwarfs before the early-T dwarfs double back on the late-L sequence and  mid- to late-T dwarfs diverge. Such color-color combinations can be used to distinguish mid- to late-T dwarfs from other brown dwarfs and evolutionary models or spectroscopic standards can be used to estimate spectral types from color-color position alone. No color-color combination from F106, F129, F158, and F213 can separate the late-L dwarfs from the earliest T dwarfs. 
\begin{table}[ht]
\centering
\caption{Color-color combinations that can and cannot distinguish mid- to late-T dwarfs from M-L dwarfs.}
\label{tab:colordiagnostics}
\begin{tabular}{c} 
\hline
\hline
Color-Color Combination \\
\hline
\hline
Can Distinguish \\
\hline
(F106$-$F129) vs (F106$-$F158) \\
(F106$-$F129) vs (F106$-$F213) \\
(F106$-$F129) vs (F129$-$F158) \\
(F106$-$F129) vs (F129$-$F213) \\
(F106$-$F158) vs (F129$-$F213) \\
(F106$-$F213) vs (F129$-$F158) \\
\hline
Cannot Distinguish \\
\hline
(F106$-$F158) vs (F106$-$F213) \\
(F106$-$F158) vs (F129$-$F213) \\
(F106$-$F158) vs (F158$-$F213) \\
(F106$-$F213) vs (F129$-$F213) \\
(F106$-$F213) vs (F158$-$F213) \\
(F129$-$F158) vs (F129$-$F213) \\
(F129$-$F158) vs (F158$-$F213) \\
(F129$-$F158) vs (F158$-$F213) \\
\hline
\end{tabular}
\end{table}

An example of a poor vs a good color-color separator is shown in Figure \ref{fig:colorcolor}. Of the 15 color-color combinations that can be created with F106, F129, F158, and F213, 7 show promise in separating mid- to late-T dwarfs from M-L dwarfs and 8 struggle to separate the spectral types. We tabulate the color combinations by those that can vs cannot distinguish M-L from T dwarfs in Table \ref{tab:colordiagnostics}. While the late T sequences in F129$-$F158 vs F129$-$F213 and F129$-$F158 vs F158$-$F213 are separable from those of M-L dwarfs, it is highly likely that the late-T dwarfs occupy the same color space as stars and would be difficult to identify. The best combinations employ colors that leverage the F106 and F129 band's capabilities to probe T dwarf features around 1.05 and 1.25 $\mu$m.

We note that the inclusion of additional Roman filters (F062, F086, F146, F184) may provide a color combination that can better separate brown dwarf spectral types and brown dwarfs from other astrophysical sources, but such predictions are beyond the scope of this work's ground-based spectra.

\section{Conclusions}\label{sec:conclusions}
In this work, we have presented the discovery and spectroscopic analysis of 81 new brown dwarf candidates alongside the follow-up spectroscopic analysis of 119 additional objects. In the sample, we identified 25 objects showing characteristic signs of youth and were able to, through the use of BANYAN~$\Sigma$, estimate masses ranging from $13-46$ M$_{\rm Jup}$ for 11 of them. The mass uncertainties were dominated by temperature estimates. Refined temperature estimates, or a more complete series of young spectral type standards, may help reduce these uncertainties and confidently determine the masses of young objects in our sample. A further 23 of the objects show spectral signatures of low metallicity and were spectral typed as dwarf/subdwarfs or subdwarfs. For the T subdwarfs, we leveraged recent metallicity indices to compute values between $-0.72 \leq \text{[M/H]} \leq-0.14$ dex for eight d/sdT or sdT objects. One subdwarf, CWISE J$225146.07-460704.9$ showed signs of extreme low metallicity with an exceptionally high total proper motion and tangential velocity, and, kinematically, is likely of Galactic halo origin. Model fits revealed the object is an extreme subdwarf ([M/H]$=-1.65^{+0.21}_{-0.17}$ dex) with a temperature (T$=1688^{+102}_{-147}$ K) that puts in unexplored extreme subdwarf parameter space, and we type it as esdL$5\pm2$.  We also commented briefly on five objects that showed signs of being blended spectral binaries. The remaining 148 objects were spectral typed as standard field dwarfs ranging from M7 to T8. For both the young and subdwarf objects, we found it difficult to type a number of objects due to gaps in the series of spectral type standards. We implore the community to seek out opportunities to fill in and extend these sets of standards to enable more nuanced characterization of objects. Specifically, we recommend using Roman's upcoming core community surveys to identify early- to mid-L objects to fill in key gaps in the L3$-$L6 $\beta$ and $\gamma$ spectral sequence and even extending the sequence beyond L6 to better understand the properties of young late-L and T dwarfs. Similarly, Roman's photometric depths will enable the discovery of large numbers of old, metal-poor populations in the galactic thick disk and halo, providing new samples of objects to fill in the mid-L and L/T transition subdwarf sequences.

After spectral typing and further analysis of each object in our sample, we retrieved an additional $\sim400$ NIR ground-based spectra from the SIMPLE archive to create a more robust, representative sample of brown dwarfs. We computed synthetic 2MASS (J, H, Ks) and Roman Space Telescope (F106, F129, F158, F213) photometry for the complete sample and created color-spectral type relations for the young, field, and subdwarf objects separately. We found good agreement between our synthetic 2MASS relations with median 2MASS colors reported in \citet{faherty16} and explored new relations with Roman-based colors. Most Roman colors cannot be used to distinguish between mid-L dwarfs and early-T dwarfs as their colors redden and then turn blueward again and overlap. However, colors using the shortest two bands considered in this work (F106, F129) showed promise at characterizing T dwarfs based on their spectral peaks at $1.05$ $\mu$m and $1.25$ $\mu$m alongside the H$_2$O and CH$_4$ absorption in between. Similarly, some color-color combinations leveraging the F106 and F129 filters can separate the mid- to late-T dwarfs from the M and L dwarfs. 

The discoveries, spectroscopic analysis, and subsequent synthetic Roman colors presented in this work form an important baseline for interpreting future discoveries. The color-spectral type relations and color-color parameter spaces discussed here are a critical first step in characterizing distant brown dwarfs until astrometry and follow-up spectroscopy can enable their robust classification. We anticipate the relations presented in this work will likely require minor adjustments to reflect Roman's in-flight performance, but the foundation will serve the community as an early stepping stone.

\facilities{WISE, NEOWISE, UKIRT, ESO:VISTA, PS1,
Blanco (ARCoIRIS), Magellan:Baade (FIRE), Keck:I (NIRES), Hale (TSpec), IRTF (SpeX), ARC (TSpec), Gaia, IRSA, MAST, Astro Data Archive, Astro Data Lab.}
\software{astropy \citep{2013A&A...558A..33A,2018AJ....156..123A,2022ApJ...935..167A}, AstroDB Toolkit \citep{astrodbtoolkit}, numpy \citep{numpy}, matplotlib \citep{matplotlib}, SPLAT \citep{splat}, ucdmcmc \citep{ucdmcmc}, BANYAN~$\Sigma$ \citep{gagne18_banyan}, WiseView \citep{caselden_wiseview}, Spextool \cite{cushing04_spextool}.}

\begin{acknowledgements}
We first thank all the efforts and hard work done by the volunteer citizen scientists from the Backyard Worlds: Planet 9 project; without their dedication and passion, this project could never happen or bring such a community together. 


E.J.H. thanks the many coauthors and colleagues at the University of Delaware, the American Museum of Natural History, Caltech/IPAC, and the rest of the BYW collaboration on Zoom for their contributions and discussions. E.J.H. is funded by the Delaware Space Grant College and Fellowship Program (NASA grant 80NSSC25M7071) and NASA EPSCoR R3 award 80NSSC24M0160. 
J.G. acknowledges the support of the Canadian Space Agency (CSA) [25JWGO4B10] and of the Natural Sciences and Engineering Research Council of Canada (NSERC), funding reference number RGPIN-2021-03121.
E.G. acknowledges support from the Heising-Simons Foundation.

This research was enabled in part by support provided by Universit\'e de Montr\'eal (\url{umontreal.ca}) and made use of the Montreal Open Clusters and Associations (MOCA) database, operated at the Montr\'eal Plan\'etarium \citep{2024PASP..136f3001G,gagne26_moca}.
The development of the AstroDB Toolkit was supported by a NASA High Priority Open Source Software grant, award number 80NSSC25K7547.

This publication makes use of data products from WISE, which is a joint project of the University of California, Los Angeles, and the Jet Propulsion Laboratory (JPL), California Institute of Technology (Caltech), funded by the National Aeronautics and Space Administration (NASA).

CatWISE is led by JPL/Caltech, with funding from NASA’s Astrophysics Data Analysis Program. 

Data presented herein were obtained at the W.M. Keck Observatory, which is operated as a scientific partnership among the California Institute of Technology, the University of California, and the National Aeronautics and Space Administration. The Observatory was made possible by the generous financial support of the W.M. Keck Foundation. The authors recognize and acknowledge the significant cultural role and reverence that the summit of Maunakea has with the indigenous Hawaiian community, and that the W. M. Keck Observatory stands on Crown and Government Lands that the State of Hawaii is obligated to protect and preserve for future generations of indigenous Hawaiians.  

This paper includes data gathered with the 6.5 m Magellan Telescopes located at Las Campanas Observatory, Chile. 

This work presents results from the European Space Agency (ESA) space mission Gaia. Gaia data are being processed by the Gaia Data Processing and Analysis Consortium (DPAC). Funding for the DPAC is provided by national institutions, in particular the institutions participating in the Gaia MultiLateral Agreement (MLA). The Gaia mission website is \url{https://www.cosmos.esa.int/gaia}. The Gaia archive website is \url{https://archives.esac.esa.int/gaia}.

This publication makes use of data products from the UKIRT Hemisphere Survey, which is a joint project of the United States Naval Observatory, the University of Hawaii Institute for Astronomy, the Cambridge University Cambridge Astronomy Survey Unit, and the University of Edinburgh Wide-Field Astronomy Unit (WFAU). The WFAU gratefully acknowledges support for this work from the Science and Technology Facilities Council (STFC) through ST/T002956/1 and previous grants.

This work is based in part on data obtained as part of the UKIRT Infrared Deep Sky Survey. The UKIDSS project is defined in \citet{lawrence_ukirt}. UKIDSS uses the UKIRT Wide Field Camera (WFCAM; \citealt{Casali07}) and a photometric system described in \citet{Hewett06}. The pipeline processing and science archive are described in \citet{Irwin04} and \citet{Hambly08}.

This work makes use of data products from the Pan-STARRS1 Surveys (PS1). PS1 and the PS1 public science archive have been made possible through contributions by the Institute for Astronomy, the University of Hawaii, the Pan-STARRS Project Office, the Max-Planck Society and its participating institutes, the Max Planck Institute for Astronomy, Heidelberg and the Max Planck Institute for Extraterrestrial Physics, Garching, The Johns Hopkins University, Durham University, the University of Edinburgh, the Queen's University Belfast, the Harvard-Smithsonian Center for Astrophysics, the Las Cumbres Observatory Global Telescope Network Incorporated, the National Central University of Taiwan, the Space Telescope Science Institute, the National Aeronautics and Space Administration under Grant No. NNX08AR22G issued through the Planetary Science Division of the NASA Science Mission Directorate, the National Science Foundation Grant No. AST–1238877, the University of Maryland, Eotvos Lorand University (ELTE), the Los Alamos National Laboratory, and the Gordon and Betty Moore Foundation.

This project used data obtained with the Dark Energy Camera (DECam), which was constructed by the Dark Energy Survey (DES) collaboration. Funding for the DES Projects has been provided by the US Department of Energy, the U.S. National Science Foundation, the Ministry of Science and Education of Spain, the Science and Technology Facilities Council of the United Kingdom, the Higher Education Funding Council for England, the National Center for Supercomputing Applications at the University of Illinois at Urbana-Champaign, the Kavli Institute for Cosmological Physics at the University of Chicago, Center for Cosmology and Astro-Particle Physics at the Ohio State University, the Mitchell Institute for Fundamental Physics and Astronomy at Texas A\&M University, Financiadora de Estudos e Projetos, Funda{\c c}{\~a}o Carlos Chagas Filho de Amparo {\'a} Pesquisa do Estado do Rio de Janeiro, Conselho Nacional de Desenvolvimento Cient{\'i}fico e Tecnol{\'o}gico and the Minist{\'e}rio da Ci{\^e}ncia, Tecnologia e Inova{\c c}{\~ a}o, the Deutsche Forschungsgemeinschaft and the Collaborating Institutions in the Dark Energy Survey.  The Collaborating Institutions are Argonne National Laboratory, the University of California at Santa Cruz, the University of Cambridge, Centro de Investigaciones En{\'e}rgeticas, Medioambientales y Tecnol{\'o}gicas–Madrid, the University of Chicago, University College London, the DES-Brazil Consortium, the University of Edinburgh, the Eidgen{\"e}ssische Technische Hochschule (ETH) Z{\"u}rich, Fermi National Accelerator Laboratory, the University of Illinois at Urbana-Champaign, the Institut de Ci{\'e}ncies de l’Espai (IEEC/CSIC), the Institut de F{\'i}sica d’Altes Energies, Lawrence Berkeley National Laboratory, the Ludwig-Maximilians Universit{\"a}t M{\"u}nchen and the associated Excellence Cluster Universe, the University of Michigan, NSF NOIRLab, the University of Nottingham, the Ohio State University, the OzDES Membership Consortium, the University of Pennsylvania, the University of Portsmouth, SLAC National Accelerator Laboratory, Stanford University, the University of Sussex, and Texas A\&M University.

This publication makes use of data products from the Two Micron All Sky Survey, which is a joint project of the University of Massachusetts and the Infrared Processing and Analysis Center/California Institute of Technology, funded by the National Aeronautics and Space Administration and the National Science Foundation.

This research uses services or data provided by the Astro Data Lab, which is part of the Community Science and Data Center (CSDC) Program of NSF NOIRLab. NOIRLab is operated by the Association of Universities for Research in Astronomy (AURA), Inc. under a cooperative agreement with the U.S. National Science Foundation.

This work makes use of the VISTA Hemisphere Survey band-merged multi-waveband catalogs (VHS) with data obtained from the ESO Science Archive Facility with DOI: \url{https://doi.org/10.18727/archive/57}.

This work has made use of the SIMPLE Archive of low-mass stars, brown dwarfs, and directly imaged exoplanets at DOI:\url{https://doi.org/10.5281/zenodo.13937301}.

This research has benefitted from the SpeX Prism Spectral Libraries, maintained by Adam Burgasser at \url{https://splat.physics.ucsd.edu/splat/}.

Backyard Worlds research was supported by NASA grant 2017-ADAP17-0067 and by the NSF under grants AST2007068, AST-2009177, and AST-2009136.

\end{acknowledgements}
\appendix
\section{Model fitting of CWISE J$225146.07-460704.9$}\label{app:cw2251}
As described in Section \ref{sec:subdwarfcomments}, CWISE J$225146.07-460704.9$ (CW2251) is an extreme subdwarf with a very high proper motion. The object's spectrum shows similarities to both the esdL3 and esdL7 templates, but neither provides a good fit, suggesting CW2251 may instead be an esd somewhere between L3 and L7, a very poorly explored region of parameter space. We employed $\texttt{ucdmcmc}$\footnote{\url{https://github.com/aburgasser/ucdmcmc}} \citep{ucdmcmc}, a Markov Chain Monte Carlo fitting algorithm for brown dwarf spectra, to determine the object's precise temperature, metallicity, and distance. We fit CW2251's spectrum to available model sets within $\texttt{ucdmcmc}$ and, unsurprisingly, the two best-fitting models grids were the LOWZ \citep{meisner21_lowz} and SAND \citep{sand} models, the only two grids with metallicities low enough to model the esd regime. The two models fit different parameters, but in both cases we fit for the object's effective temperature, metallicity ([M/H]), surface gravity ($\log$ g), and alpha enrichment ([$\alpha$/Fe]).  The LOWZ model grid MCMC walkers also explore C/O ratios and $K_{zz}$ vertical mixing. In both model cases, the object's distance was estimated by the scaling between the model surface fluxes scaled to CW2251's apparent H ($18.390\pm0.122$, VHS) and K ($18.292\pm0.226$, VHS) magnitudes, assuming a radius of $0.8$ $R_J$. The radius and distance estimates are co-dependent and larger radius assumptions result in higher distance estimates and subsequent $v_\mathrm{tan}$ based on CW2251's proper motion ($\mu_\mathrm{tot} = 1033.5\pm 8.1 $ mas/yr, NSC). 

\begin{figure}[h!]
    \centering
    \includegraphics[width=0.45\textwidth]{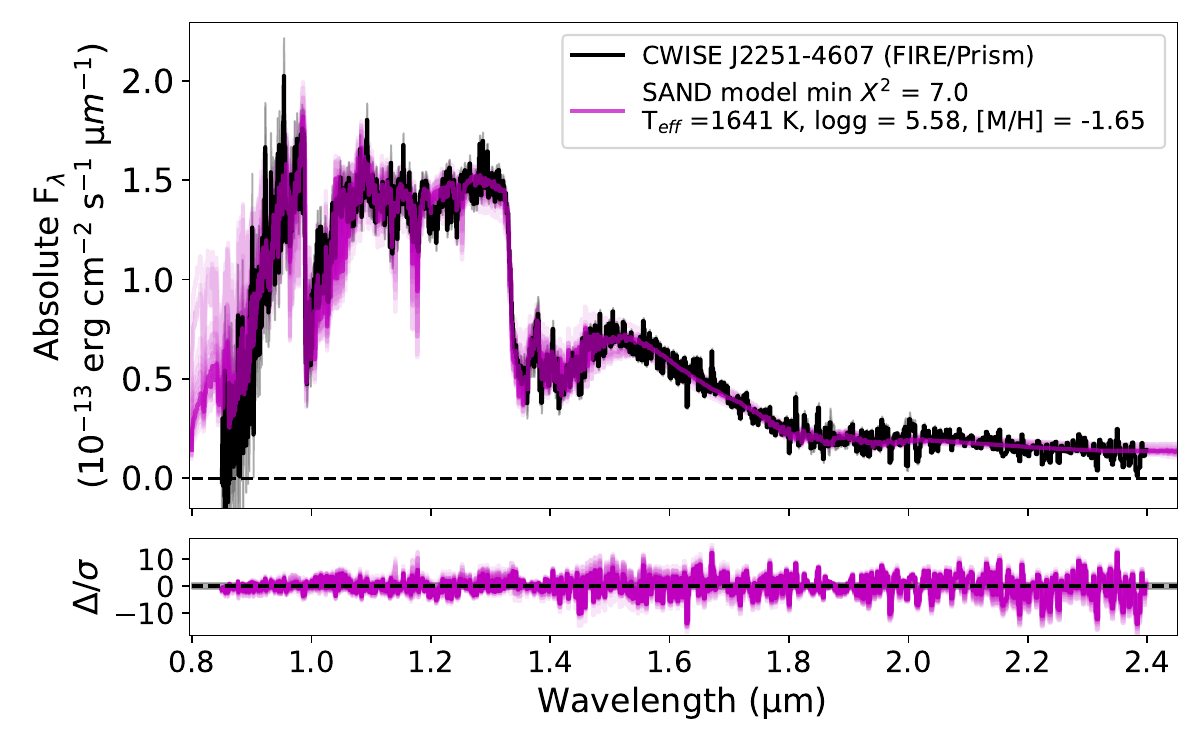}
    \includegraphics[width=0.45\textwidth]{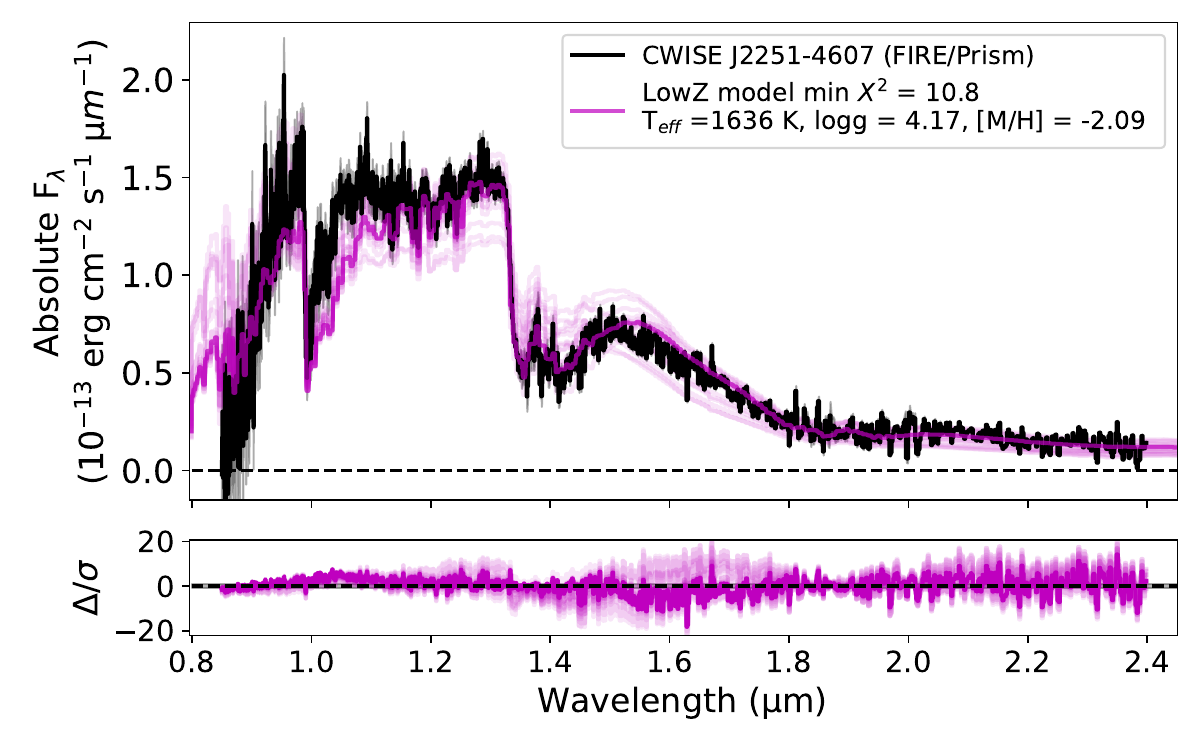}
    \includegraphics[width=0.45\textwidth]{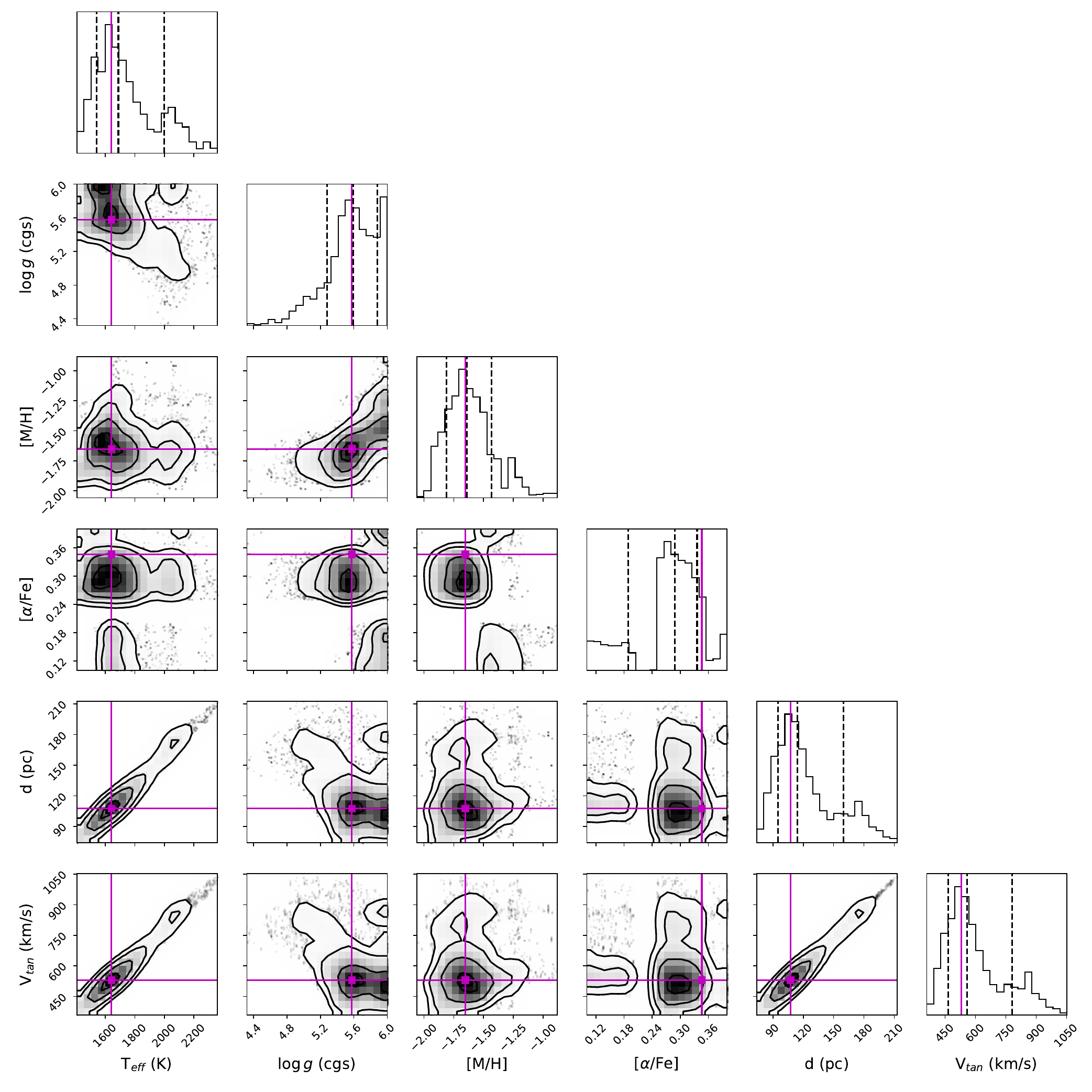}
    \includegraphics[width=0.45\textwidth]{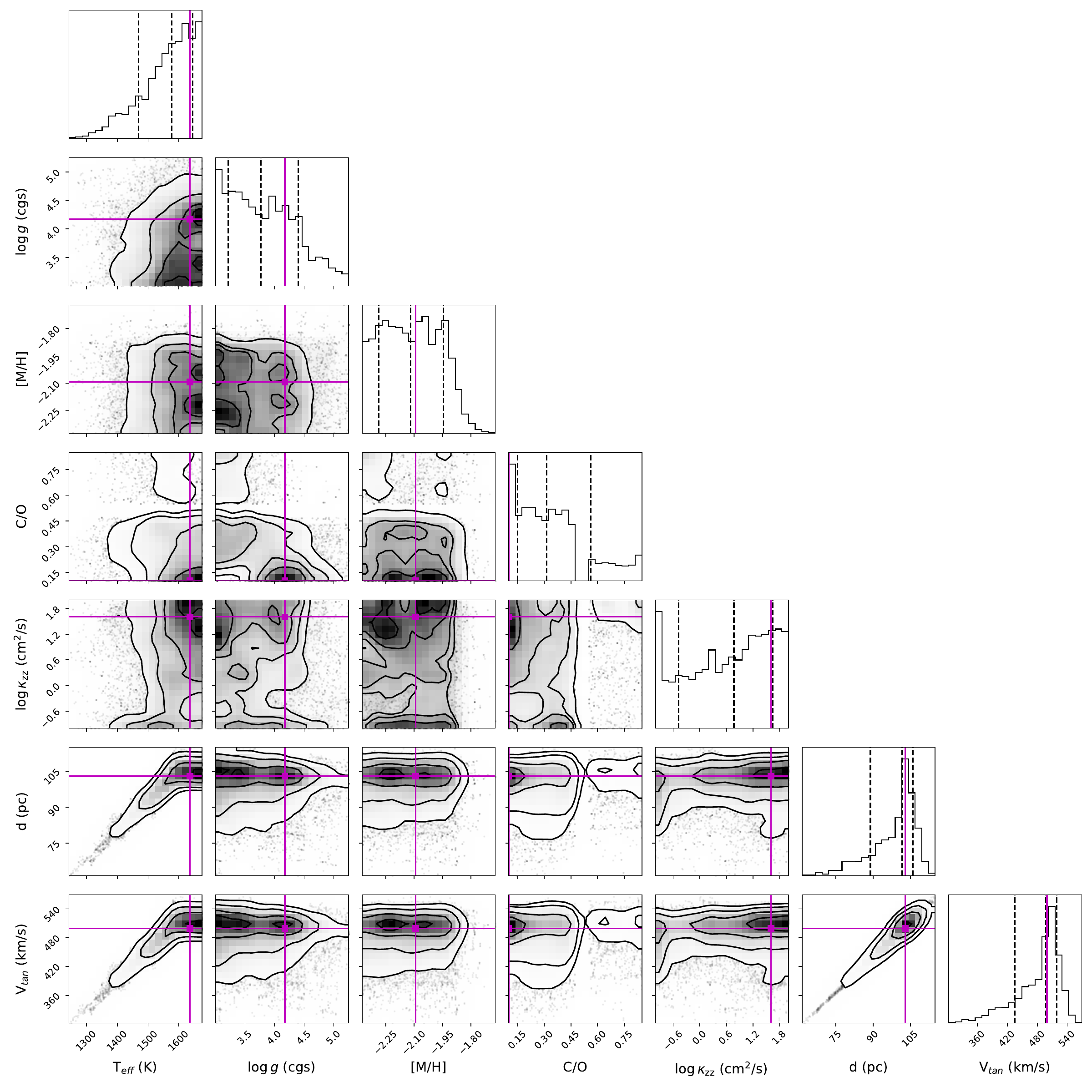}
    \caption{Resulting MCMC model fits for the SAND (left panels) and LOWZ (right panels) model grids are shown in magenta against CW2251's spectrum in black. The boldest magenta line denotes the best fitting model and is shown in magenta in each model's respective corner plots in the lower two panels. In each panel of the corner plots, the magenta line denotes the model parameters shown in bold in the upper panels. At the end of each row and column, the final values and 16\% to 84\% distribution values are shown with dotted black lines. The SAND models provide a better fit through reduced $\chi^2$ minimization. The resulting SAND-derived temperature and metallicity for CW2251 suggest a spectral type earlier than esdL7 and we type CW2251 as esdL5$\pm$2.}
    \label{fig:mcmcmodels}
\end{figure}

The best model fit was determined through a reduced $\chi^2$ process and final parameter uncertainties are the $16\%-84\%$ value range of the marginalized distributions. The SAND model fit best minimized $\chi^2$ ($\chi^2_{\text{SAND}}=7.0$; $\chi^2_{\text{LOWZ}}=10.8$). The resulting model fits and marginalized distributions of fit parameters are shown as a corner plots for both the SAND and LOWZ models in Figure \ref{fig:mcmcmodels}. 

The final fit parameters from the SAND models for CW2251 are: T$_{\text{eff}} = 1688^{+102}_{-147}$ K, $\log$ g$=5.59^{+0.29}_{-0.31}$ dex (cgs), [M/H] $=-1.65^{+0.21}_{-0.17}$ dex, [$\alpha$/H] $= +0.29^{+0.05}_{-0.10}$ dex, $d = 114^{+45}_{-20}$ pc, $v_\mathrm{tan}=559^{+223}_{-93}$ km/s. This model-derived temperature suggests a spectral type closer to L6 based on effective temperature-spectral type relations for subdwarfs from \citep{gonzales18}. The object's spectrum also shares some similarities with the esdL3 standard, but is likely later based on the optical Y band flux and the 1.4 $\mu$m water band. This puts CW2251 in a region of subdwarf parameter space with few comparisons and we type this as an esdL5$\pm$2.

\section{AstroDB Toolkit \& Data Availability}\label{app:astrodb}
To organize our original sample of 200 objects and later include the spectral typing standards and additional $\sim400$ spectra retrieved from the SIMPLE archive, we used the AstroDB Toolkit to create a custom database. In this database, we maintain the samples' names, positions, proper motions, parallaxes, photometry, spectral types, and synthetic Roman colors in addition to discovery and spectroscopic observation credits. For additional objects in the enhanced dataset, we only include the object name and synthetic Roman colors. To create the database, we used the AstroDB toolkit bot and Claude AI agent-based skills to populate the toolkit's template schema. We adapted the schema to fit our sample's data structure by removing irrelevant tables and adding new columns for user-added synthetic photometry and observer credits. The database itself was created from the base AstroDB template database\footnote{\url{https://github.com/astrodbtoolkit/astrodb-template-db}} and exists as a GitHub repository.\footnote{\url{https://github.com/easton-honaker/HONA26_BYW}} The repository includes json files for individual objects and tables within the schema, html files to visualize the database structure, and a sqlite file for users to directly interact with the data. Furthermore, the individual spectra files from the 200 objects in our sample are included in the database. Users are recommended to retrieve additional spectra from SIMPLE for the enhanced dataset as necessary. We also include a time-stamped Zenodo record of the repository at the time of publication.

\bibliography{bibs}{}
\bibliographystyle{aasjournalv7}

\end{document}